\documentclass{article}
\usepackage{a4wide}
\usepackage{dsfont}
\usepackage{amsmath}
\usepackage{amssymb}
\usepackage{amsthm}
\DeclareMathOperator{\tr}{tr}

\newtheorem{thm}{Theorem}
\newtheorem{prop}{Proposition}

\newtheorem{lemma}{Lemma}

\newcommand{\bbr}{{\mathbb R}}
\newcommand{\bbs}{{\mathbb S}}

\newcommand{\p}{\hat{p}}
\newcommand{\q}{\hat{q}}

\newcommand{\f}{\hat{f}}
\newcommand{\Q}{\hat{Q}}

\usepackage{authblk}

\title{Bianchi I solutions to the Einstein--Boltzmann system in a slowly expanding universe}

\author[1]{Ho Lee\footnote{holee@khu.ac.kr}}
\author[2]{Jiho Lee\footnote{leejiho72@khu.ac.kr }}
\author[3]{Ernesto Nungesser\footnote{em.nungesser@upm.es}}

\affil[1]{Department of Mathematics, College of Sciences, Kyung Hee University, Seoul 02447, Republic of Korea}
\affil[2]{Department of Mathematics, College of Sciences, Kyung Hee University, Seoul 02447, Republic of Korea}
\affil[3]{M2ASAI, Universidad Polit{\'e}cnica de Madrid, ETSI Navales, Avda. de la Memoria
4, 28040 Madrid, Spain}

\begin{document}

\maketitle

\begin{abstract}
In this paper, we study the Einstein--Boltzmann system with Bianchi I symmetry without a cosmological constant. The case of hard interactions is considered. Local and future global existence of solutions are obtained for scattering kernels of the form $\sigma = h^\gamma$, where $h$ is the relative momentum of the particles and $\gamma$ a constant such that $0 \leq \gamma <1$. Moreover, different key estimates concerning the metric and the matter terms are obtained which are used to show that the spacetime isotropizes and that the matter terms have a dust-like behavior at late times.
\end{abstract}


%
\section{Introduction}
One of the simplest models of the Universe is the minimal six-parameter $\Lambda$CDM model. It assumes that the Universe is spatially homogeneous and isotropic, and in its minimal form it further assumes spatial flatness, i.e., a Friedmann--Lema\^{i}tre--Robertson--Walker (hereafter FLRW) metric with $k=0$.  In addition, it includes a cosmological constant $\Lambda$. The matter content is described by two non-interacting perfect fluids with linear equations of state: a pressureless fluid ($P=0$), also called dust, which accounts for the baryons and the cold dark matter, and radiation ($P= \rho / 3 $), which accounts for photons and relativistic neutrinos. This model has been remarkably successful. In recent years, however, there have been indications that it may need to be modified, although it is not yet clear in which way \cite{DV}.

Isotropy is a strong assumption, and a natural generalization is to consider Bianchi I spacetimes \cite{Akarsu}, which are spatially homogeneous but anisotropic and contain the spatially flat ($k=0$) FLRW model as a special case. Moreover, the observed accelerated expansion of the Universe, usually attributed to a cosmological constant, might instead be driven by dark energy that evolves in time, so-called dynamical dark energy \cite{DV}. If $\Lambda$ is replaced by a time-dependent quantity, it is natural to first understand the case $\Lambda = 0$. When $\Lambda > 0$, the cosmological constant dominates the late-time dynamics, and the anisotropy decays exponentially more or less independently of the matter content, as shown by Wald under certain energy conditions \cite{Wald83}.

When $\Lambda = 0$, by contrast, the choice of matter model becomes decisive: the anisotropy, if it decays at all, typically does so only at a power-law rate that depends on the matter model. This makes the problem analytically more delicate, and more interesting. Bianchi I spacetimes are the simplest homogeneous but anisotropic spacetimes and play an important role in cosmology. The vacuum case is known as the Kasner solution \cite{Kasner} and is used to model the Universe close to the initial singularity. Bianchi I spacetimes have also been studied in combination with a perfect fluid \cite{Jacobs} and with several fluids \cite{BU, SU}. A kinetic description of matter may be more realistic than a perfect fluid in certain situations, and this is what we will consider here. For an introduction to relativistic kinetic theory, we refer to \cite{AGS, Andreasson, ark1,ark2, CIP, CK, DE, Ring, SZ, Stewart}. In kinetic theory, one describes the particles with a distribution function which, even in the homogeneous case, depends not only on time but also on the momenta of the particles. If one assumes that the particles do not collide, then one has to consider the Vlasov equation. The late asymptotics for solutions to the Einstein--Vlasov system with Bianchi I symmetry were considered in \cite{HU,EN}. 

However, if the particles collide, then one has to deal with the Boltzmann equation, which is mathematically much more difficult. In \cite{Rendall}, future geodesic completeness was shown for different Bianchi types for a variety of matter models such as perfect fluids, a mixture of non-interacting perfect fluids and collisionless matter. This relies on certain general properties of these matter models, which, however, do not hold in the Boltzmann case.  The different difficulties which may arise will depend on the choice of the scattering kernel. Several different types of scattering kernel have been found to be of interest. The first results concerning local existence were obtained in \cite{Bancel,BC} with strong assumptions on the scattering kernel and in an abstract setting. In physically relevant cases, one usually assumes an inverse power law and then classify scattering kernels into soft and hard interactions; see \cite{JS22, JSY21, LR13, Strain2010} and references therein for more background information. In the case of a cosmological constant/scalar field and soft interactions or so-called Israel particles, several results are available \cite{LL,LLN,LN1,LN3,LN4, LN24}. See also \cite{TT1} for the study of the inhomogeneous Boltzmann equation for Israel particles in a fixed Bianchi I background.

In this paper, we study the Einstein--Boltzmann system with Bianchi I symmetry without a cosmological constant for hard interactions with the aim of laying the mathematical foundations for models of this kind. The Bianchi I case was previously considered in \cite{LN} based on \cite{Lee2}, but with some technical assumptions  that are not physically well motivated. Solutions were constructed in an $ L^\infty $ framework using the pointwise bound for the distribution function $ f \lesssim \varepsilon e^{ - | p |^2 } $, which was motivated by the observation that the collision dynamics tends to the Newtonian case at late times. Since this bound does not exactly work in the same way at earlier times, some technical assumptions were imposed to deal with this issue. In this paper, we remove these technical assumptions and obtain global existence and isotropization for scattering kernels of the form $\sigma = h^\gamma$ with $0 \leq \gamma <1$, which fall into the class of hard interactions considered in \cite{DE}. The solutions are now constructed in an $ L^1 $ framework. We use a bootstrap argument and need to obtain an appropriate decay rate for the trace of the spatial part of the energy momentum tensor $ \tr S $. The main idea is to introduce a modified trace $ \pi $ of $ S $. Then, the required decay rate is easily obtained for the modified trace $ \pi $, which leads to the required decay rate for $ \tr S $, and this enables us to apply the bootstrap argument. This will be discussed in Section \ref{sec G}. 

In this paper, we study the coupled system of the Einstein and the Boltzmann equations. In \cite{LR13}, the single Boltzmann equation was studied in a fixed FLRW background, and this will be extended to the Einstein--Boltzmann case in the present paper. One of the main difficulties in studying the coupled Einstein--Boltzmann system is the non-trivial dependence of the post-collision momenta on the metric, which leads to complicated calculations for estimates involving $ p $ derivatives. In this paper, we use a recent result on the chain rule for the relativistic Boltzmann operator given in \cite{CL}. This enables us to avoid lengthy calculations involving $ p $ derivatives. This will be discussed in Section \ref{sec L}. For a different approach, we refer to \cite{LN24}, where an $ L^\infty $ framework was successfully applied with a carefully designed weight function. We also refer to \cite{NDT,NT} for other approaches and \cite{TT2} for the study of the inhomogeneous Boltzmann equation in a fixed Bianchi I background.

The paper is structured as follows. We introduce the main quantities in Section \ref{general} in order to be able to present the main result in Section \ref{sec main} for the benefit of the reader. In Section \ref{sec prelim}, we collect basic estimates for momentum variables and quantities related to a metric. In Section \ref{sec L}, we study local existence. First, we study the existence of solutions to the Boltzmann equation in Section \ref{sec LB}, and then consider the Einstein--Boltzmann system in Section \ref{sec LEB}. In Proposition \ref{prop EB}, we obtain local existence for large initial data and establish a continuation criterion. In Section \ref{sec G}, we prove our main result, which is Theorem \ref{thm}. The main idea will be introduced in this part. The idea will be first applied to the FLRW case in Section \ref{sec moment FLRW} and then applied to the Bianchi case in Section \ref{sec moment Bianchi}. In the Bianchi case, we will use a bootstrap argument and assume small initial data to obtain the desired results.

\subsection{Einstein--Boltzmann system}\label{general}
In this paper, we study the Einstein--Boltzmann system with Bianchi I symmetry. The metric can be written as
\begin{align}
^4 g = - d t ^ 2 + g_{ a b } d x^a d x^b ,
\end{align}
where $ g _{ a b } = g_ {a b } ( t ) $ is a $ 3 \times 3 $ symmetric positive-definite matrix, so that the Einstein equations reduce to equations for the metric $ g_{ a b } $ and the second fundamental form $ k_{ a b } $:
\begin{align}
\frac{ d g_{ a b } } { d t } & = 2 k_{ a b } , \label{Einstein1} \\
\frac{ d k_{ a b } }{ d t } & = 2 k ^ c _ a k _{ b c } - ( \tr k ) k_{ a b } + S_{ a b } + \frac12 ( \rho - \tr S ) g_{ a b } , \label{Einstein2}
\end{align}
with the constraint equation:
\begin{align}
- k_{ ab } k^{ a b} + ( \tr k )^2 = 2 \rho . \label{Einstein3}
\end{align}
The Boltzmann equation can be written as
\begin{align}
\frac{ \partial f }{ \partial t } & = Q(f,f), \label{Boltzmann} \\
Q(f,f)& = (\det g)^{-\frac{1}{2}} \int_{\mathbb{R}^3} \int_{\mathbb{S}^2} \frac{ h \sqrt{ s } }{ p^0 q^0 } \sigma (h, \omega ) ( f(p') f(q') - f(p)f(q) ) \, d \omega \, dq . \label{Q}
\end{align}
In this paper, we will consider the spatially homogeneous spacetimes, so that the distribution function $ f = f ( t , p ) $ will also be spatially homogeneous, where $ t \in \bbr $ and $ p \in \bbr^3 $ denote time and momentum of a particle, respectively. We will assume that all particles have the same unit mass. Then, the particle energies are given by
\begin{align}
p^0 & = \sqrt{ 1 + g^{ a b } p_a p_b } , \label{p^0} \\
q^0 & = \sqrt{ 1 + g^{ a b } q_a q_b } , \label{q^0}
\end{align}
and the relative momentum $ h $ and the total energy $ s $ are given by
\begin{align}
h &= \sqrt{ - ( p^0 - q^0 )^2 + g^{ a b } ( p_a - q_a ) ( p_b - q_b ) } , \label{h} \\
s &= ( p^0 +q^0 )^2 - g^{ a b } ( p_a + q_a ) ( p_b + q_b ) . \label{s}
\end{align}
Let us write
\begin{align}
n^\alpha = p^\alpha + q^\alpha .
\end{align}
Then, the post-collision momenta can be written as
\begin{align}
p'^0 &= \frac{n^0}{2} + \frac{h}{2} \frac{ n^a \omega_i {e^i}_a }{ \sqrt{ s } }, \label{p'^0} \\
q'^0 &= \frac{n^0}{2} - \frac{h}{2} \frac{ n^a \omega_i {e^i}_a }{ \sqrt{ s } }, \label{q'^0} \allowdisplaybreaks \\
p'_a &= \frac{n_a}{2} + \frac{h}{2} \left( \omega_i {e^i}_a + \frac{ n^b \omega_i {e^i}_b}{\sqrt{s}(n^0 + \sqrt{s})} n_a \right) , \label{p'} \\
q'_a &= \frac{n_a}{2} - \frac{h}{2} \left( \omega_i {e^i}_a + \frac{ n^b \omega_i {e^i}_b}{\sqrt{s}(n^0 + \sqrt{s})} n_a \right) , \label{q'}
\end{align}
where $ \omega = ( \omega_1 , \omega_2, \omega_3 ) \in \bbs^2 $ is a unit vector in the sense that
\begin{align}
\delta^{ i j } \omega_i \omega_j = 1 , 
\end{align}
where $ \delta^{ i j } $ is the Kronecker delta, and $ { e^i }_a $ denotes the components of an orthonormal frame $ e^i$ in the sense that
\begin{align}
g^{ a b } { e^i }_a { e^j }_b = \delta^{ i j } ,
\end{align}
(see Remark 1 of \cite{LN24} for more details). An explicit representation for $ { e^i }_a $ will be introduced in Section \ref{sec prelim2}. The quantity $ \sigma $ is the scattering kernel, which in general depends on the relative momentum $ h $ and the scattering angle $ \theta $, but in this paper we will assume that it is given by
\begin{align}
\sigma = h^\gamma, \qquad 0 \leq \gamma <1, \label{scattering}
\end{align}
where $\gamma$ is a constant and so that the scattering kernel depends only on $ h $. This corresponds to the case of hard interactions with angular cut-off. The matter terms $ S_{ ab  }$, $ \rho $ and $ \tr S $ in \eqref{Einstein2} are given by
\begin{align}
S_{ a b } & = T_{ a b } , \\
\rho & = T_{ 0 0 } , \\
\tr S & = g^{ a b } S_{ a b } ,
\end{align}
where the energy-momentum tensor $ T_{ \alpha \beta } $ is defined by
\begin{align}
T_{ \alpha \beta } = ( \det g )^{ -\frac12 } \int_{ \bbr^3 } \frac{ p_\alpha p_ \beta }{ p^0 } f \, d p .
\end{align}
The quantity $ \det g $ denotes the determinant of the $ 3 \times 3 $ matrix $ g $ with entries $ g_{ a b } $. See Section \ref{sec main} for more details on the notation of this paper.

\subsection{Main result} \label{sec main}
Let us first introduce some notations that will be used throughout the paper. The unknowns for the Einstein equations are $ 3 \times 3 $ symmetric matrices $ g_{ a b } $ and $ k_{ a b } $, where $ g_{ a b } $ is positive-definite as well. We will denote by $ S_3^+ ( \bbr ) $ and $ S_3 ( \bbr ) $ the space of $ 3 \times 3 $ symmetric positive-definite matrices and the space of $ 3 \times 3 $ symmetric matrices, respectively. In this paper, $ g $ and $ k $ will denote $ 3 \times 3 $ matrices with entries $ g_{ a b } $ and $ k_{ a b } $, respectively, and $ g^{ - 1 } $ and $ k^{ \sharp \sharp } $ will denote $ 3 \times 3 $ matrices with entries $ g^{ a b } $ and $ k^{ a b } $, respectively. To be precise, we have
\begin{align}
g = ( g_{ a b } ) , \qquad g^{ - 1 } = ( g^{ a b } ) , \qquad k = ( k_{ a b } ) , \qquad k^{ \sharp \sharp } = ( k^{ a b } ) = g^{ - 1 } k g^{ - 1 } . \label{g_k_notation}
\end{align}
For these matrix valued functions, we will consider the max norm, for instance
\begin{align}
\| g \| = \max_{ a , b = 1 , 2 , 3 } | g_{ a b } | ,
\end{align}
and this will also be used for the orthonormal frame $ e^{ - 1 } = ( { e^i }_k ) $ in \eqref{onf} below.

The unknown for the Boltzmann equation is the distribution function $ f = f ( t , p ) $, which is spatially homogeneous in our case. Let us introduce the function space $ L^1_r ( \bbr^3 ) $ with the norm:
\begin{align}
& \| f \|_{ r } = \int_{ \bbr^3 } | f ( p ) | ( p^0 )^r d p .
\end{align}
Note that the norm $ \| \cdot \|_{ r } $ depends on the metric $ g $ via $ p^0 $. If we need to specify the dependence on a specific metric, say $ g $, we will denote $ L^1_{ g , r } ( \bbr^3 ) $ with the norm $ \| \cdot \|_{ g , r } $. We also introduce the function space $ L^1_{ \langle r \rangle } ( \bbr^3 ) $ with the norm which is independent of a metric:
\begin{align}
\| f \|_{ \langle r \rangle } = \int_{ \bbr^3 } | f ( p ) | \langle p \rangle^r d p , \qquad \langle p \rangle = \sqrt{ 1 + \sum_{ a = 1 }^3 ( p_a )^2 } .
\end{align}
The norm that is independent of a metric can be useful in many calculations, but it is necessary to use the norm with $ p^0 $ if one wants to estimate the Boltzmann equation by using cancellation properties of the collision operator, for instance the energy conservation \eqref{conservation} for colliding particles or the Povzner inequality in Lemma \ref{lem Povzner}.

The following is the main result of this paper. We study the Cauchy problem for the Einstein--Boltzmann system \eqref{Einstein1}--\eqref{Q} with initial data given at $ t = t_0 $. Let us define the following quantities:
\begin{enumerate}
\item The Hubble variable $ H $:
\begin{align}
H = \frac13 \tr k = \frac13 g^{ a b } k_{ a b } . 
\end{align}
\item The shear tensor $ \sigma_{ a b } $:
\begin{align}
k_{ a b } = H g_{ a b } + \sigma_{ a b } .
\end{align}
\item The (Hubble) normalized shear variable $ F $:
\begin{align}
F = \frac{ \sigma_{ a b } \sigma^{ a b } }{ H^2 } .
\end{align}
\item The modified trace $ \pi $:
\begin{align}
\pi = ( \det g )^{ - \frac12 } \int_{ \bbr^3 } g^{ a b } p_a p_b f \, d p .
\end{align}
\item The moment $ m_r $ of order $ r $:
\begin{align}
m_r = \int_{ \bbr^3 } ( p^0 )^r f \, d p .
\end{align}
\end{enumerate}
We assume that initial data are small in the sense that the normalized shear variable $ F $, the modified trace $ \pi $ and the moment $ m_r $ are small. Then, we obtain global existence, asymptotic behavior and isotropization of small solutions to the Einstein--Boltzmann system.

\begin{thm} \label{thm}
Let $ g_0 $, $ k_0 $ and $ f_0 $ be initial data of the Einstein--Boltzmann system \eqref{Einstein1}--\eqref{Q} such that $ f_0 \geq 0 $ and $ f_0 , \partial_p f_0 \in L^1_r ( \bbr^3 ) $ with $ r > \gamma + 15 / 2 $. Then, there exists $ \varepsilon > 0 $ such that if initial data satisfy
\begin{align}
2 F ( t_0 ) < \varepsilon < 4 F ( t_0 ) , \qquad 2 \pi ( t_0 ) < \varepsilon , \qquad m_r ( t_0 ) < \varepsilon , \label{thm small}
\end{align}
then the Einstein--Boltzmann system admits a unique global solution $ g \in C^1 ( [ t_0 , \infty ) ; S_3^+ ( \bbr ) ) $, $ k \in C^1 ( [ t_0 , \infty ) ; S_3 ( \bbr ) ) $ and $ 0 \leq f \in C^1 ( [ t_0 , \infty ) ; L^1_r ( \bbr^3 ) ) $ satisfying the following estimates:
\begin{itemize}
\item[1.] The normalized shear variable $ F $ satisfies for all $ t \geq t_0 $,
\begin{align}
F < \varepsilon \left( \frac{ t }{ t_0 } \right)^{ - 2 } . \label{thm F}
\end{align}
\item[2.] The Hubble variable $ H $ satisfies for all $ t \geq t_0 $,
\begin{align}
\frac{ 2 }{ 3 t ( 1 + C \varepsilon t^{ - 1 } ) } \leq H \leq \frac{ 2 }{ 3 t } . \label{thm H}
\end{align}
\item[3.] The inverse metric $ g^{ a b } $ satisfies for all $ t \geq t_0 $,
\begin{align}
g^{ a b } = t^{ - \frac43 } \left( \mathcal{ G }^{ a b } + O ( \varepsilon^{ \frac12 } t^{ - 1 } ) \right) , \label{thm g}
\end{align}
for some constant $ 3 \times 3 $ matrix $ \mathcal{ G }^{ a b } $.
\item[4.] The moment is globally bounded:
\begin{align}
m_r \leq C m_r ( t_0 ) . \label{thm m}
\end{align}
\item[5.] The matter terms have dust-like behavior:
\begin{align}
\rho & \leq C \varepsilon t^{ - 2 } , \label{thm rho} \\
\pi & \leq C \varepsilon t^{ - \frac{ 10 }{ 3 } + \delta } , \label{thm pi} \\
\tr S & \leq C \varepsilon t^{ - \frac{ 10 }{ 3 } + \delta } , \label{thm S} \\
\frac{ \tr S }{ \rho } & \leq C t^{ - \frac{ 4 }{ 3 } + \delta } , \label{thm dust}
\end{align}
for some small $ \delta > 0 $ depending on $ \varepsilon $.
\end{itemize}
\end{thm}

\section{Preliminaries} \label{sec prelim}
In this part, we collect basic estimates. In Section \ref{sec prelim1}, we collect estimates concerning momentum variables, and in Section \ref{sec prelim2} we study estimates related to a metric.

\subsection{Basic estimates for momentum variables} \label{sec prelim1}
Let $ p^\alpha $ and $ q^\alpha $ be two momenta, and $ h $ and $ s $ be defined as in \eqref{h} and \eqref{s}, respectively. Then, the following inequalities are well-known in the literature:
\begin{gather}
h \leq \sqrt{s} \leq 2\sqrt{p^0 q^0} , \label{hs} \\
h^2 \leq g^{ab}(p_a - q_a) (p_b -q_b) \leq p^0 q^0 h^2 . \label{hpq}
\end{gather}
If we denote by $ p'^\alpha $ and $ q'^\alpha $ the post-collision momenta corresponding to the pre-collision momenta $ p^\alpha $ and $ q^\alpha $, then we have
\begin{align}
\frac{1}{p^0 q^0} d\omega \, dq \, dp = \frac{1}{p'^0 q'^0} d\omega \, dp' dq'. \label{dqdp}
\end{align}
We also have the energy conservation for colliding particles:
\begin{align}
p'^0 + q'^0 = p^0 + q^0 . \label{conservation}
\end{align}
In the following lemma, we have the relativistic Povzner inequality, which can be understood as a higher-order analogue of \eqref{conservation}. We refer to \cite{LR13, SY14} for more details.

\begin{lemma} \label{lem Povzner}
There exists a positive constant $C_r$ such that for $ r > 1 $,
\begin{align}
& \int_{\mathbb{S}^2} (p'^0)^r + (q'^0)^r - (p^0)^r - (q^0)^r d\omega \nonumber \\
& \leq - c_r ( (p^0)^r + (q^0)^r ) + C_r ( (p^0)^{r-1} q^0 + p^0 (q^0)^{r-1} ),
\end{align}
where $ c_r $ and $ C_r $ are positive constants depending on $ r $.
\end{lemma}
\begin{proof}
The result of this lemma is a special case of the Povzner inequality of \cite{SY14}. We present the proof for the reader's convenience. We first introduce an orthonormal frame such that $ p^0 $ and $ q^0 $ can be written as
\begin{align}
p^0 & = \sqrt{ 1 + | \hat{ p } |^2  } , \qquad q^0 = \sqrt{ 1 + | \hat{ q } |^2 } , \label{p^0 ortho}
\end{align}
where $ | \hat{ p } |^2 = \delta^{ ij } \hat{p}_i \hat{ p}_j $ and $ | \hat{ q} |^2 = \delta^{ ij } \hat{q}_i \hat{ q}_j $. We also have
\begin{align}
p'^0 &= \frac{n^0}{2} + \frac{h}{2} \frac{ ( \hat{ n } \cdot \omega )}{ \sqrt{ s } }, \label{p'^0 ortho}\\
q'^0 &= \frac{n^0}{2} - \frac{h}{2} \frac{ ( \hat{ n } \cdot \omega )}{ \sqrt{ s } } . \label{q'^0 ortho}
\end{align}
Now, by a direct calculation we obtain
\begin{align}
\int_{\mathbb{S}^2}  (p'^0)^r + ( q'^0 )^r d\omega & = \int_{ \bbs^2} \left( \frac{n^0}{2} + \frac{h}{2} \frac{ ( \hat{ n } \cdot \omega )}{ \sqrt{ s } } \right)^r + \left( \frac{n^0}{2} - \frac{h}{2} \frac{ ( \hat{ n } \cdot \omega )}{ \sqrt{ s } } \right)^r d \omega \nonumber \\
&= 2 \pi \left( \frac{n^0}{2} \right)^r \int_0^\pi \left( \left( 1 + \frac{h | \hat{n}| }{ \sqrt s n^0 } \cos \theta \right)^r + \left( 1 - \frac{h | \hat{n}| }{ \sqrt s n^0 } \cos \theta \right)^r \right) \sin \theta \, d \theta .
\end{align}
We notice that the function $ ( 1 + x )^r + ( 1 - x )^r $ with $ r \geq 1 $ is increasing for $ x \geq 0 $. We use \eqref{hs} to estimate
\begin{align}
\int_{\mathbb{S}^2}  (p'^0)^r + ( q'^0 )^r d\omega 
&\leq 4 \pi \left( \frac{n^0}{2} \right)^r \int_0^{ \frac{\pi}{ 2 }} ( ( 1 + \cos \theta )^r + ( 1 - \cos \theta )^r ) \sin \theta \, d \theta \nonumber \\
&= 4 \pi \left( \frac{n^0}{2} \right)^r \frac{ 2^{r + 1 } }{ r +1 } \nonumber \\
& = \frac{ 8 \pi }{ r + 1 } ( n^0 )^r .
\end{align}
Since we have for $ r > 1 $,
\begin{align}
( n^0 )^r \leq ( p^0 )^r + ( q^0 )^r + C_r ( ( p^0 )^{ r - 1 } q^0 + p^0 ( q^0 )^{ r - 1 } ) ,
\end{align}
for some $ C_r > 0 $, we obtain
\begin{align}
& \int_{ \bbs^2 } (p'^0)^r + (q'^0)^r - (p^0)^r - (q^0)^r d\omega \nonumber \\
& \leq \frac{ 8 \pi }{ r + 1 } ( ( p^0 )^r + ( q^0 )^r + C_r ( ( p^0 )^{ r - 1 } q^0 + p^0 ( q^0 )^{ r - 1 } ) ) - 4 \pi ( (p^0)^r + (q^0)^r ) \nonumber \\
& = - \frac{ 4 \pi ( r - 1 )}{ r + 1 } ( ( p^0 )^r + ( q^0 )^r ) + \frac{ 8\pi C_r}{ r + 1 } (( p^0 )^{ r - 1 } q^0 + p^0 ( q^0 )^{ r - 1 } ) ) ,
\end{align}
which is the desired result for some different $ C_r > 0 $.
\end{proof}

\begin{lemma} \label{lem symmetry}
For any measurable $k $, we have
\begin{align}
&\iiint \frac{k(h,s,\omega)}{p^0 q^0} ( f(p') f(q') - f(p) f(q) ) (p^0)^r d\omega \, dq \, dp \nonumber \\
& = \frac{1}{2} \iiint \frac{k(h,s,\omega)}{p^0 q^0} f ( p ) f ( q ) ( (p'^0)^r + (q'^0)^r - (p^0)^r - (q^0)^r ) \, d\omega \, dq \, dp .
\end{align}
\end{lemma}
\begin{proof}
This is well-known in the Newtonian or the special relativistic cases. In the case of general relativity we obtain the same result by considering an orthonormal frame. As in the proof of the previous lemma we introduce an orthonormal frame such that $ p^0 $, $ q^0 $, $ p'^0 $ and $ q'^0 $ can be written as in \eqref{p^0 ortho}--\eqref{q'^0 ortho}. The quantities $ h $ and $ s $ are understood as
\begin{align}
h = \sqrt{ - ( p^0 - q^0 )^2 + | \hat{ p } - \hat{ q } |^2 } , \qquad s = ( p^0 + q^0 )^2 - | \hat{ p } + \hat{ q } |^2 ,
\end{align}
and the post-collision momenta can be written as $ \hat{ p }'_j e^j = p'_a d x^a $ and $ \hat{ q }'_j e^j = q'_a d x^a $, where the components are written as
\begin{align}
\hat{ p }'_j &= \frac{\hat{n}_j}{2} + \frac{h}{2} \left( \omega_j + \frac{ \hat{n}^i \omega_i }{\sqrt{s}(n^0 + \sqrt{s})} \hat{n}_j \right) , \\
\hat{ q }'_j &= \frac{\hat{n}_j}{2} - \frac{h}{2} \left( \omega_j + \frac{ \hat{n}^i \omega_i }{\sqrt{s}(n^0 + \sqrt{s})} \hat{n}_j \right) .
\end{align}
We denote by $ \hat{ f } ( \hat{ p } ) = f ( p ) $ the distribution function in an orthonormal frame. Then, we obtain
\begin{align}
& ( \det g )^{ - 1 } \iiint \frac{k(h,s,\omega)}{p^0 q^0} ( f(p') f(q') - f(p) f(q) ) (p^0)^r d\omega \, dq \, dp \nonumber \\
& = \iiint \frac{k(h,s,\omega)}{p^0 q^0} ( \hat{f}(\hat{p}') \f(\q') - \f(\p) \f(\q) ) (p^0)^r d\omega \, d\q \, d\p \nonumber \\
& = \frac{1}{2} \iiint \frac{k(h,s,\omega)}{p^0 q^0} \f ( \p ) \f ( \q ) ( (p'^0)^r + (q'^0)^r - (p^0)^r - (q^0)^r ) \, d\omega \, d\q \, d\p \nonumber \\
& = \frac{( \det g )^{ - 1 } }{2} \iiint \frac{k(h,s,\omega)}{p^0 q^0} f ( p ) f ( q ) ( (p'^0)^r + (q'^0)^r - (p^0)^r - (q^0)^r ) \, d\omega \, dq \, dp,
\end{align}
where we used $ ( \det g )^{ - \frac12 } d p = d \p $ and $ ( \det g )^{ - \frac12 } d q = d \q $.
\end{proof}

\begin{lemma} \label{lem est p}
Suppose that there exists $ A > 0 $ such that
\begin{align}
\| g^{ - 1 } \| \leq A , \qquad \| k \| \leq A .
\end{align}
Then, the following estimate holds:
\begin{align}
| k^{ a b } p_a p_b | \leq A^2 ( ( p^0 )^2 - 1 ) .
\end{align}
\end{lemma}
\begin{proof}
Note that we have
\begin{align}
| k^{ a b } p_a p_b | & \leq ( k^{ c d } k_{ c d } )^{ \frac12 } ( g^{ a b } p_a p_b ) \leq ( k^{ c d } k_{ c d } )^{ \frac12 } ( ( p^0 )^2 - 1 ) .
\end{align}
Since $ k^{ c d } = g^{ a c } g^{ b d } k_{ a b } $, we obtain the desired result.
\end{proof}

\begin{lemma} \label{lem k positive}
Let $ k_{ a b } $ be given such that $ F \leq 1 $. Then, we have
\begin{align}
k^{ a b } p_a p_b \geq 0 ,
\end{align}
for any $ p \in \bbr^3 $.
\end{lemma}
\begin{proof}
By a direct calculation we obtain
\begin{align}
k^{ab}p_a p_b & = H g^{ a b } p_a p_b + \sigma^{ a b } p_a p_b \nonumber \\
& \geq H g^{ a b } p_a p_b - ( \sigma^{ c d } \sigma_{ c d } )^{ \frac12 } g^{ a b } p_a p_b \nonumber \\
& = H ( 1 - \sqrt{ F } ) g^{ a b } p_a p_b ,
\end{align}
where we used $ \sigma^{ab} \leq (\sigma^{cd} \sigma_{cd})^{\frac{1}{2}} g^{ab} $. Hence, $ k^{ a b } p_a p_b $ is non-negative.
\end{proof}

\subsection{Basic estimates for a metric} \label{sec prelim2}
In this paper, we will use an orthonormal frame $ e^i $ such that $ { e^i }_k { e^j }_l g^{ k l } = \delta^{ i j } $. We denote by $ \hat{ p }_i $ the $ i $-th component of a vector with respect to the orthonormal frame. Then, we have
\begin{align}
p_k = \hat{ p }_i { e^i }_k .
\end{align}
In this paper, we will use the following orthonormal frame:
\begin{align}
( { e^i }_k ) & = \left( \begin{array}{c} e^1 \\ e^2 \\ e^3 \end{array} \right) \nonumber \\
& = \left( \begin{array}{ccc} \frac{ 1 }{ \sqrt{ g^{ 1 1 } } } & 0 & 0 \\
\frac{ - g^{ 1 2 } }{ \sqrt{ g^{ 1 1 } ( g^{ 1 1 } g^{ 2 2 } - ( g^{ 1 2 } )^2 ) } } & \frac{ g^{ 1 1 } }{ \sqrt{ g^{ 1 1 } ( g^{ 1 1 } g^{ 2 2 } - ( g^{ 1 2 } )^2 ) } } & 0  \\
\frac{ g^{ 1 2 } g^{ 2 3 } - g^{ 1 3 } g^{ 2 2 } }{ \sqrt{ ( g^{ 1 1 } g^{ 2 2 } - ( g^{ 1 2 } )^2 ) ( \det g^{ - 1 } ) } } & \frac{ - g^{ 1 1 } g^{ 2 3 } + g^{ 1 2 } g^{ 1 3 } }{ \sqrt{ ( g^{ 1 1 } g^{ 2 2 } - ( g^{ 1 2 } )^2 ) ( \det g^{ - 1 } ) } } & \frac{ g^{ 1 1 } g^{ 2 2 } - ( g^{ 1 2 } )^2 }{ \sqrt{ ( g^{ 1 1 } g^{ 2 2 } - ( g^{ 1 2 } )^2 ) ( \det g^{ - 1 } ) } }
\end{array} \right) , \label{onf}
\end{align}
which was introduced in \cite{LNST1}. We will denote the above $ 3 \times 3 $ matrix by $ e^{ - 1 } $. We can observe that
\begin{align}
\det e^{ - 1 } = \frac{ 1 }{ \sqrt{ \det g^{ - 1 } } } = ( \det g )^{ \frac12 } ,
\end{align}
so that we have
\begin{align}
d p = \frac{ 1 }{ \sqrt{ \det g^{ - 1 } } } d \p = ( \det g )^\frac12 d \p .
\end{align}
We also have
\begin{align}
\frac{d}{dt} \det g = 6 H \det g , \label{ddgdt}
\end{align}
where $ H $ denotes the Hubble variable.

\begin{lemma} \label{lem e_bound}
Let $ { e^i }_k $ be given as above. Then, we have
\begin{align}
\| e^{ - 1 } \| \leq \frac{ C \| g^{ - 1 } \|^{ \frac52 } }{ \det g^{ - 1 } } , \qquad \left\| \frac{ \partial e^{ - 1 } }{ \partial g^{ k l } } \right\| \leq \frac{ C \| g^{ - 1 } \|^{ \frac{ 15 }{ 2 } } }{ ( \det g^{ - 1 } )^3 } ,
\end{align}
for all $ k , l = 1 , 2 , 3 $.
\end{lemma}
\begin{proof}
We refer to Lemma 2 of \cite{LNST1} for the proof.
\end{proof}

\begin{lemma} \label{lem F_alpha}
Let $ F = F ( g^{ a b } ) $ be a differentiable function with respect to $ g^{ a b } $ with $ a , b = 1 , 2 , 3 $. For given $ { g_j }^{ a b } $ and $ { g_{ j - 1 } }^{ a b } $, define
\begin{align}
{ g_{ j_\lambda } }^{ a b } = \lambda { g_j }^{ a b } + ( 1 - \lambda ) { g_{ j - 1 } }^{ a b } , \qquad 0 \leq \lambda \leq 1 .
\end{align}
Then, we have 
\begin{align}
| F ( { g_j }^{ a b } ) - F ( { g_{ j - 1 } }^{ a b } ) | \leq C \| g_j^{ - 1 } - g_{ j - 1 }^{ - 1 } \| \max_{ k , l = 1 , 2 , 3 } \sup_{ 0 \leq \lambda \leq 1 } \left| \frac{ \partial F }{ \partial g^{ k l } } ( { g_{ j_\lambda } }^{ a b } ) \right| .
\end{align}
\end{lemma}
\begin{proof}
The lemma is obtained by considering $ F ( { g_{ j_\lambda } }^{ a b } ) $ as a function of $ \lambda $ and using the mean value theorem.
\end{proof}

\begin{lemma} \label{lem det_lower}
Let $ A $ and $ B $ be $ n \times n $ symmetric positive-definite matrices. For $ 0 \leq \lambda \leq 1 $, we have
\begin{align}
\det ( \lambda A + ( 1 - \lambda ) B ) \geq ( \det A )^\lambda ( \det B )^{ 1 - \lambda } ,
\end{align}
where the equality holds, if and only if $ A = B $.
\end{lemma}
\begin{proof}
We refer to Corollary 7.6.8 of \cite{HJ} for the proof.
\end{proof}

We will use the metric $ { g_{ j_\lambda } }^{ a b } $ defined in Lemma \ref{lem F_alpha} to consider
\begin{align}
{ p_{ j_\lambda } }^0 = \sqrt{ 1 + { g_{ j_\lambda } }^{ a b } p_a p_b } .
\end{align}
Since
\begin{align}
1 + { g_{ j_\lambda } }^{ a b } p_a p_b = \lambda ( 1 + { g_j }^{ a b } p_a p_b ) + ( 1 - \lambda ) ( 1 + { g_{ j - 1 } }^{ a b } p_a p_b ) ,
\end{align}
we obtain
\begin{align}
\min \{ { p_j }^0 , { p_{ j - 1 } }^0 \} \leq { p_{ j_\lambda } }^0 \leq \max \{ { p_j }^0 , { p_{ j - 1 } }^0 \} .
\end{align}
The following will also be used frequently:
\begin{align}
& ( p^0 )^2 = 1 + g^{ a b } p_a p_b \leq C ( 1 + \| g^{ - 1 } \| ) \left( 1 + \sum_{ k = 1 }^3 ( p_k )^2 \right) \leq C ( 1 + \| g^{ - 1 } \| ) \langle p \rangle^2, \label{p_equiv1} \\
& \langle p \rangle^2 = 1 + \sum_{ k = 1 }^3 ( \hat{ p }_i { e^i }_k )^2 \leq C ( 1 + \| e^{ - 1 } \|^2 ) ( 1 + | \hat{ p } |^2 ) \leq C ( 1 + \| e^{ - 1 } \|^2 ) ( p^0 )^2 , \label{p_equiv2}
\end{align}
which imply that $ p^0 $ and $ \langle p \rangle $ are equivalent, provided that $ \| g^{ - 1 } \| $ and $ \| e^{ - 1 } \| $ are bounded. Then, we can conclude that
\begin{align}
\frac{ 1 }{ C } \max \{ { p_j }^0 , { p_{ j - 1 } }^0 \} \leq { p_{ j_\lambda } }^0 \leq C \min \{ { p_j }^0 , { p_{ j - 1 } }^0 \} , \label{p_equiv3}
\end{align}
for some constant $ C $, provided that $ \| g_{ j_\lambda }^{ - 1 } \| $ and $ \| e_{ j_\lambda }^{ - 1 } \| $ are bounded for all $ 0 \leq \lambda \leq 1 $.

In the following lemma we will use
\begin{align}
\frac{ \partial g^{ a b } }{ \partial g^{ k l } } = \frac{ 1 }{ 2^{ \delta_{ k l } } } ( \delta^a_k \delta^b_l + \delta^a_l \delta^b_k ) , \label{dgdg}
\end{align}
where $ \delta_{ k l } $, $ \delta^a_k $, $ \delta^b_l $, $ \delta^a_l $ and $ \delta^b_k $ are all Kronecker deltas, but repeated indices are not summed here.

\begin{lemma} \label{lem phs_dg}
The following estimates hold
\begin{align}
\left| \frac{ \partial p^0 }{ \partial g^{ k l } } \right| & \leq C \frac{ \| g^{ - 1 } \|^{ 5 } p^0 }{ ( \det g^{ - 1 } )^2 } , \\
\left| \frac{ \partial h }{ \partial g^{ k l } } \right| & \leq C \frac{ \| g^{ - 1 } \|^5 ( p^0 q^0 )^2 h }{ ( \det g^{ - 1 } )^2 } , \\
\left| \frac{ \partial \sqrt{ s } }{ \partial g^{ k l } } \right| & \leq C \frac{ \| g^{ - 1 } \|^5 ( p^0 q^0 )^2 h }{ ( \det g^{ - 1 } )^2 } ,
\end{align}
for all $ k , l = 1 , 2 , 3 $.
\end{lemma}
\begin{proof}
We recall that $ p^0 = \sqrt{ 1 + g^{ a b } p_a p_b } $ and use \eqref{dgdg} to obtain
\begin{align}
\frac{ \partial p^0 }{ \partial g^{ k l } } = \frac{ p_k p_l }{ 2^{ \delta_{ k l } } p^0 } .
\end{align}
Since $ p_k = \hat{ p }_k { e^i }_k $ and $ | \hat{ p } | \leq p^0 $, we obtain
\begin{align}
\left| \frac{ \partial p^0 }{ \partial g^{ k l } } \right| \leq C \| e^{ - 1 } \|^2 p^0 \leq C \frac{ \| g^{ - 1 } \|^{ 5 } p^0 }{ ( \det g^{ - 1 } )^2 } .
\end{align}
For the derivative of $ h $, we calculate as follows:
\begin{align}
\frac{ \partial h }{ \partial g^{ k l } } & = \frac{ 1 }{ 2 h } \left( - 2 ( p^0 - q^0 ) \left( \frac{ \partial p^0 }{ \partial g^{ k l } } - \frac{ \partial q^0 }{ \partial g^{ k l } } \right) + \frac{ 2 }{ 2^{ \delta_{ k l } } } ( p_k - q_k ) ( p_l - q_l ) \right) \nonumber \\
& = \frac{ 1 }{ 2^{ \delta_{ k l } } h } \left( - ( p^0 - q^0 ) \left( \frac{ p_k p_l }{ p^0 } - \frac{ q_k q_l }{ q^0 } \right) + ( p_k - q_k ) ( p_l - q_l ) \right) \nonumber \\
& = \frac{ 1 }{ 2^{ \delta_{ k l } } h } \left( \frac{ p_k }{ p^0 } - \frac{ q_k }{ q^0 } \right) \left( \frac{ p_l }{ p^0 } - \frac{ q_l }{ q^0 } \right) p^0 q^0 \nonumber \\
& = \frac{ 1 }{ 2^{ \delta_{ k l } } h } \left( \frac{ \hat{ p }_i }{ p^0 } - \frac{ \hat{ q }_i }{ q^0 } \right) \left( \frac{ \hat{ p }_j }{ p^0 } - \frac{ \hat{ q }_j }{ q^0 } \right) { e^i }_k { e^j }_l p^0 q^0 .
\end{align}
We use \eqref{hpq} and Lemma \ref{lem e_bound} to obtain
\begin{align}
\left| \frac{ \partial h }{ \partial g^{ k l } } \right| & \leq \frac{ C }{ h } | \hat{ p } - \hat{ q } |^2 \| e^{ - 1 } \|^2 p^0 q^0 \leq C \frac{ \| g^{ - 1 } \|^5 }{ ( \det g^{ - 1 } )^2 } ( p^0 q^0 )^2 h .
\end{align}
By a similar calculation, we obtain for $ \sqrt{ s } $,
\begin{align}
\frac{ \partial \sqrt{ s } }{ \partial g^{ k l } } & = \frac{ 1 }{ 2^{ \delta_{ k l } } \sqrt{ s } } \left( \frac{ \hat{ p }_i }{ p^0 } - \frac{ \hat{ q }_i }{ q^0 } \right) \left( \frac{ \hat{ p }_j }{ p^0 } - \frac{ \hat{ q }_j }{ q^0 } \right) { e^i }_k { e^j }_l p^0 q^0 ,
\end{align}
so that we have
\begin{align}
\left| \frac{ \partial \sqrt{ s } }{ \partial g^{ k l } } \right| \leq C \frac{ \| g^{ - 1 } \|^5 }{ ( \det g^{ - 1 } )^2 } ( p^0 q^0 )^2 h ,
\end{align}
since $ h \leq \sqrt{ s } $.
\end{proof}

\begin{lemma} \label{lem p'_dg}
Let $ p' $ and $ q' $ be post-collision momenta given by \eqref{p'}--\eqref{q'}. Then, we have
\begin{align}
\left| \frac{ \partial p' }{ \partial g^{ k l } } \right| \leq C_A ( p^0 q^0 )^2 h n^0 ,
\end{align}
for all $ k , l = 1 , 2 , 3 $. Here, $ C_A $ is a positive constant depending on $ \| g^{ - 1 } \| $ and $ ( \det g^{ - 1 } )^{ - 1 } $.
\end{lemma}
\begin{proof}
Recall that $ p'_a $ is given by
\begin{align}
p'_a &= \frac{n_a}{2} + \frac{h}{2} \left( \omega_i {e^i}_a + \frac{ n_c g^{ b c } \omega_i {e^i}_b}{\sqrt{s}(n^0 + \sqrt{s})} n_a \right) .
\end{align}
By a direct calculation, we have
\begin{align}
\frac{ \partial p'_a }{ \partial g^{ k l } } & = \frac{1}{2} \frac{ \partial h }{ \partial g^{ k l } } \left( \omega_i {e^i}_a + \frac{ n_c g^{ b c } \omega_i {e^i}_b}{\sqrt{s}(n^0 + \sqrt{s})} n_a \right) + \frac{h}{2} \left( \omega_i \frac{ \partial {e^i}_a }{ \partial g^{ k l } } \right) \nonumber \\
& \quad + \frac{ h }{ 2 } \left( \frac{ n_c \frac{ \partial g^{ b c } }{ \partial g^{ k l } } \omega_i {e^i}_b}{\sqrt{s}(n^0 + \sqrt{s})} + \frac{ n_c g^{ b c } \omega_i \frac{ \partial {e^i}_b }{ \partial g^{ k l } } }{\sqrt{s}(n^0 + \sqrt{s})} - \frac{ n_c g^{ b c } \omega_i {e^i}_b}{ s (n^0 + \sqrt{s})} \frac{ \partial \sqrt{ s } }{ \partial g^{ k l } } - \frac{ n_c g^{ b c } \omega_i {e^i}_b}{\sqrt{s}(n^0 + \sqrt{s})^2 } \frac{ \partial (n^0 + \sqrt{s}) }{ \partial g^{ k l } } \right) n_a .
\end{align}
We apply Lemmas \ref{lem e_bound} and \ref{lem phs_dg} to have
\begin{align}
\left| \frac{ \partial h }{ \partial g^{ k l } } \right| , \ \left| \frac{ \partial \sqrt{ s } }{ \partial g^{ k l } } \right| & \leq C \frac{ \| g^{ - 1 } \|^5 }{ ( \det g^{ - 1 } )^2 } ( p^0 q^0 )^2 h , \\
\| e^{ - 1 } \| & \leq C \frac{ \| g^{ - 1 } \|^{ \frac52 } }{ \det g^{ - 1 } } , \\
\left\| \frac{ \partial e^{ - 1 } }{ \partial g^{ k l } } \right\| & \leq C \frac{ \| g^{ - 1 } \|^{ \frac{ 15 }{ 2 } } }{ ( \det g^{ - 1 } )^3 } , \\
| n_a | & \leq C \| e^{ - 1 } \| n^0 , \\
\left| \frac{ \partial n^0 }{ \partial g^{ k l } } \right| & \leq C \frac{ \| g^{ - 1 } \|^{ 5 } }{ ( \det g^{ - 1 } )^2 } n^0 .
\end{align}
Since $ \sqrt{ s } \geq 1 $, we obtain
\begin{align}
\left| \frac{ \partial p'_a }{ \partial g^{ k l } } \right| & \leq C \frac{ \| g^{ - 1 } \|^5 }{ ( \det g^{ - 1 } )^2 } ( p^0 q^0 )^2 h \left( \frac{ \| g^{ - 1 } \|^{ \frac52 } }{ \det g^{ - 1 } } + \| e^{ - 1 } \|^3 \| g^{ - 1 } \| n^0 \right) + C h \frac{ \| g^{ - 1 } \|^{ \frac{ 15 }{ 2 } } }{ ( \det g^{ - 1 } )^3 } \nonumber \\
& \quad + C h \left( \| e^{ - 1 } \|^2 + \frac{ \| e^{ - 1 } \| \| g^{ - 1 } \|^{ \frac{ 17 }{ 2 } } }{ ( \det g^{ - 1 } )^3 } + \frac{ \| e^{ - 1 } \|^2 \| g^{ - 1 } \| }{ s } \frac{ \| g^{ - 1 } \|^5 }{ ( \det g^{ - 1 } )^2 } ( p^0 q^0 )^2 h \right) \| e^{ - 1 } \| n^0 \nonumber \\
& \quad + C h \left( \frac{ \| e^{ - 1 } \|^2 \| g^{ - 1 } \| }{\sqrt{s}(n^0 + \sqrt{s}) } \left( \frac{ \| g^{ - 1 } \|^{ 5 } }{ ( \det g^{ - 1 } )^2 } n^0 + \frac{ \| g^{ - 1 } \|^5 }{ ( \det g^{ - 1 } )^2 } ( p^0 q^0 )^2 h \right) \right) \| e^{ - 1 } \| n^0 \nonumber \\
& \leq C_A ( p^0 q^0 )^2 h n^0 ,
\end{align}
where $ C_A $ is a positive constant depending on a finite sum of terms of the form $ \| g^{ - 1 } \|^M / ( \det g^{ - 1 } )^N $ for some positive integers $ M $ and $ N $. This completes the proof of the lemma.
\end{proof}

\section{Local existence} \label{sec L}
In this section, we will show that the Einstein--Boltzmann system has local solutions. The local solutions will be obtained by iterating the Einstein evolution equations \eqref{Einstein1}--\eqref{Einstein2} and the Boltzmann equation \eqref{Boltzmann}--\eqref{Q}. In the case of massless particles, local existence was obtained in \cite{LNST1} in a different cosmological setting. In this section, we will extend the argument of \cite{LNST1} to the case of massive particles.

For technical reasons, we will consider the evolution equations for $ g^{ a b } $ with raised indices and $ k_{ a b } $ with lower indices. The metric $ g_{ a b } $ with lowered indices will be understood as the inverse of $ g^{ a b } $, and the second fundamental form $ k^{ a b } $ with raised indices will be understood as in \eqref{g_k_notation}. The Einstein--Boltzmann system is now written as follows:
\begin{align}
\frac{d g^{ a b } }{dt} &= - 2 { g }^{ a c } { g }^{ b d } {k}_{c d }, \label{LEinstein1} \\
\frac{d k_{ a b } }{dt} &= 2 { k }_{ a c } { k }_{ b d } { g }^{ c d } - ( { g }^{ c d } { k }_{ c d } ) { k }_{ a b } + { S }_{ a b } + \frac12 ( \rho - { g }^{ c d } { S }_{ c d } ) { g }_{ a b } . \label{LEinstein2}
\end{align}
The energy-momentum tensor $ T_{ \alpha \beta } $ will be understood as
\begin{align}
T_{ \alpha \beta } = ( \det g^{ - 1 } )^{ \frac12 } \int_{ \bbr^3 } \frac{ p_\alpha p_ \beta }{ p^0 } f \, d p ,
\end{align}
rather than $ ( \det g )^{ -\frac12 } \int \cdots \, d p $, and similarly the Boltzmann equation will be written as
\begin{align}
\frac{ \partial f }{ \partial t } & = Q(f,f), \label{LBoltzmann} \\
Q(f,f) & = (\det g^{ - 1 } )^{\frac{1}{2}} \int_{\mathbb{R}^3} \int_{\mathbb{S}^2} \frac{ h^{ 1 + \gamma } \sqrt{ s } }{ p^0 q^0 } ( f(p') f(q') - f(p)f(q) ) \, d \omega \, dq . \label{LQ}
\end{align}
Notice that the quantities $ h $, $ s $, $ p^0 $, $ q^0 $ and $ e^{ - 1 } $ depend only on $ g^{ - 1 } $.

In Section \ref{sec LB}, we study the Boltzmann equation with $ g^{ a b } $ and $ k_{ a b } $ given on a time interval $ [ t_0 , T ] $ and obtain existence on the time interval $ [ t_0 , T ] $. In Section \ref{sec LEB}, we study the coupled Einstein--Boltzmann system and obtain local existence.

\subsection{Existence for the Boltzmann equation} \label{sec LB}
In this part, we assume that a metric $ g^{ a b } $ with indices raised and the second fundamental form $ k_{ a b } $ are given on a time interval $ [ t_0 , T ] $. We assume that there exists $ A > 0 $ such that
\begin{align}
\sup_{ t_0 \leq t \leq T } \| g^{ - 1 } ( t ) \| \leq A , \qquad \sup_{ t_0 \leq t \leq T } \| k ( t ) \| \leq A . \label{assum g}
\end{align}
The existence for the Boltzmann equation can be obtained by the same arguments as in \cite{LR13, SY14}. We first consider the Boltzmann equation with truncation:
\begin{align}
\frac{ \partial f }{ \partial t } & = Q_m(f,f), \label{tBoltz} \\
Q_m(f,f) & = (\det g^{ - 1 } )^{\frac{1}{2}} \int_{\mathbb{R}^2} \int_{\mathbb{S}^2} v_{\phi,m} (h_m)^\gamma ( f(p') f(q') - f(p) f(q) ) \, d\omega \, dq, \label{tQ}
\end{align}
where $ v_{ \phi , m } $ and $ h_m $ are truncated quantities defined by
\begin{align}
v_{\phi,m}:= \frac{\min \{ h \sqrt{s}, m \}}{p^0 q^0} , \qquad h_m := \min \{ h,m \} .
\end{align}
Then, we obtain
\begin{align}
\Vert Q_m(f,f) \Vert_{0} & \leq C m^\gamma ( \det g^{ - 1 } )^{ \frac12 } \Vert f \Vert_{0}^2 , \\
\Vert Q_m(f,f) - Q_m(g,g) \Vert_{0} & \leq C m^\gamma ( \det g^{ - 1 } )^{ \frac12 } \Vert f-g \Vert_{0}  \Vert f +g \Vert_{0} ,
\end{align}
which shows that the truncated equation has a local solution $ f_m $ in $ L^1 $. We can show that the local solution is non-negative by the standard argument, so that we obtain the existence on the time interval $ [ t_0 , T ] $:

\begin{lemma} \label{lem tBoltz}
Let $ m \geq 0 $ be given, and suppose that $ g^{ - 1 } $ and $ k $ satisfy \eqref{assum g} on a time interval $ [ t_0 , T ] $. For any non-negative initial datum $ f_0 \in L^1 ( \bbr^3 ) $, the truncated equation \eqref{tBoltz} with \eqref{tQ} has a unique non-negative solution $ f_m \in C^1 ( [ t_0 , T ] ; L^1 ( \bbr^3 ) ) $. If, in addition, $ f_0 \in L^1_r ( \bbr^3 ) $ with $ r \geq 1 $, then we have
\begin{align}
\sup_{ m \geq 0 } \sup_{ t_0 \leq t \leq T } \| f_m ( t ) \|_r \leq C ,
\end{align}
where $ C > 0 $ depends on $ T $ and $ r $.
\end{lemma}
\begin{proof}
By a direct calculation, we obtain for any $ r \geq 1 $,
\begin{align}
\frac{d}{dt} \Vert f_m \Vert_{r} &= \frac{d}{dt} \int_{\mathbb{R}^3} f_m(p) (p^0)^r dp \nonumber \\
&= \int_{\mathbb{R}^3} Q_m(f,f) (p^0)^r dp -r \int_{\mathbb{R}^3} f_m(p) (p^0)^{r-2}k^{ab} p_a p_b \, dp \nonumber \\
&=: I + J.
\end{align}
We use Lemma \ref{lem est p} to estimate $ J $ as
\begin{align}
| J | \leq C_A \| f_m \|_{ r } , \label{est J}
\end{align}
where $ C_A > 0 $ depends on $ A $ and $ r $. Since $ I $ vanishes for $ r = 1 $, we obtain
\begin{align}
\frac{ d }{ d t } \| f_m \|_{ 1 } \leq C_A \| f_m \|_{ 1 } ,
\end{align}
which implies that $ \| f_m \|_{ 1 } $ is bounded on $ [ t_0 , T ] $. Now, for $ r > 1 $, we use Lemmas \ref{lem Povzner} and \ref{lem symmetry} to estimate $ I $ as follows:
\begin{align}
I &=(\det g^{ - 1 } )^{\frac{1}{2}} \iiint v_{\phi,m} (h_m)^\gamma ( f_m(p')f_m(q') -f_m(p)f_m(q) ) (p^0)^r d\omega \, dq \, dp \nonumber \\
&=\frac{1}{2}(\det g^{ - 1 } )^{\frac{1}{2}} \iiint v_{\phi,m} (h_m)^\gamma f_m(p)f_m(q) ( (p'^0)^r + (q'^0)^r - (p^0)^r - (q^0)^r )\,  d\omega \, dq \, dp \nonumber \\
&\leq C_r (\det g^{ - 1 } )^{\frac{1}{2}} \iint v_{\phi,m} (h_m)^\gamma f_m(p)f_m(q) ( (p^0)^{r-1}q^0 + p^0 (q^0)^{r-1} ) \, dq \, dp \nonumber \\
& \quad - c_r(\det g^{ - 1 })^{\frac{1}{2}} \iint v_{\phi,m} (h_m)^\gamma f_m(p)f_m(q) ( (p^0)^r +(q^0)^r ) \, dq \, dp \nonumber \\
&=: I_1 - I_2 .
\end{align}
Note that there exist constants $D_r$ and $d_r$ such that
\begin{align}
I_1 &\leq D_r (\det g^{ - 1 } )^{\frac{1}{2}} \iint v_{\phi,m} (h_m)^\gamma f_m(p)f_m(q) (p^0)^{r-1}q^0  dq \, dp , \\
I_2 &\geq d_r (\det g^{ - 1 } )^{\frac{1}{2}} \iint v_{\phi,m} (h_m)^\gamma f_m(p)f_m(q) (p^0)^r dq \, dp ,
\end{align}
and divide $\mathbb{R}^3 \times \mathbb{R}^3$ into $R_1 \cup R_2 $, where
\begin{align}
R_1 &= \{ (p,q) \in \mathbb{R}^3 \times \mathbb{R}^3 : D_r(p^0)^{r-1} \geq d_r(q^0)^{r-1} \} , \\
R_2 &= \{ (p,q) \in \mathbb{R}^3 \times \mathbb{R}^3 : D_r(p^0)^{r-1} \leq d_r(q^0)^{r-1} \}.
\end{align}
Then, we obtain
\begin{align}
I_1 &\leq D_r (\det g^{ - 1 } )^{\frac{1}{2}} \iint_{ R_1 } v_{\phi,m} (h_m)^\gamma f_m(p)f_m(q) (p^0)^{r-1}q^0  dq \, dp \nonumber \\
& \quad + D_r (\det g^{ - 1 })^{\frac{1}{2}} \iint_{ R_2 } v_{\phi,m} (h_m)^\gamma f_m(p)f_m(q) (p^0)^{r-1}q^0  dq \, dp \nonumber \\
&\leq D_r (\det g^{ - 1 } )^{\frac{1}{2}} \iint_{ R_1 } v_{\phi,m} (h_m)^\gamma f_m(p)f_m(q) (p^0)^{r-1}q^0 dq \, dp \nonumber \\
& \quad + d_r (\det g^{ - 1 })^{\frac{1}{2}} \iint_{ R_2 } v_{\phi,m} (h_m)^\gamma f_m(p)f_m(q) (q^0)^r dq \, dp \nonumber \\
& \leq D_r (\det g^{ - 1 } )^{\frac{1}{2}} \iint_{ R_1 } v_{\phi,m} (h_m)^\gamma f_m(p)f_m(q) (p^0)^{r-1}q^0 dq \, dp + I_2.
\end{align}
This shows that $ I $ can be estimated as
\begin{align}
I &\leq I_1 - I_2 \nonumber \\
&\leq  D_r (\det g^{ - 1 } )^{\frac{1}{2}} \iint_{ R_1 } v_{\phi,m} (h_m)^\gamma f_m(p)f_m(q) (p^0)^{r-1}q^0 dq \, dp \nonumber \\
&\leq  C \iint f_m(p)f_m(q) (p^0)^{r-1 + \gamma } q^0 dq \, dp \nonumber \\
&\leq C \Vert f_m \Vert_{ r-1+ \gamma } \Vert f_m \Vert_{ 1 } \nonumber \\
&\leq C \Vert f_m \Vert_{r} ,
\end{align}
where we used $ 0 \leq \gamma < 1 $ and the estimate for $ r = 1 $. Together with the estimate \eqref{est J} for $ J $ we obtain
\begin{align}
\frac{d}{dt} \Vert f_m \Vert_{r} \leq C \Vert f_m \Vert_{r} ,
\end{align}
and conclude that $ \| f_m \|_r $ is bounded on $ [ t_0 , T ] $ for any $ r \geq 1 $.
\end{proof}

\begin{prop} \label{prop Boltz}
Suppose that $ g^{ -1 } $ and $ k $ satisfy \eqref{assum g} on a time interval $ [ t_0 , T ] $. Let $ f_0 \in L^1_{ \nu } ( \bbr^3 ) $ with $ \nu > 1 + \gamma / 2 $ be a non-negative initial datum of the Boltzmann equation \eqref{LBoltzmann}--\eqref{LQ}. Then, there exists a unique non-negative solution $ f \in C^1 ( [ t_0 , T ] , L^1_1 ( \bbr^3 ) ) $. If, in addition, $ f_0 \in L^1_r ( \bbr^3 ) $ with $ r \geq 1 $, then
\begin{align}
\sup_{ t_0 \leq t \leq T } \| f ( t ) \|_r \leq C , \label{prop Boltz-1}
\end{align}
where $ C > 0 $ depends on $ T $ and $ r $.
\end{prop}
\begin{proof}
For $ k < m $, we compute
\begin{align}
& \frac{d}{dt} \Vert f_k - f_m \Vert_{1} \nonumber \\
&= \int_{\mathbb{R}^3} \text{sgn}  (f_k - f_m ) \left( Q_k(f_k,f_k) - Q_m(f_m,f_m)  \right) p^0 dp - \int_{\mathbb{R}^3} \vert f_k - f_m \vert \frac{k^{ab}p_a p_b}{p^0} \, dp \nonumber \\
&\leq \int_{\mathbb{R}^3} \text{sgn}  (f_k - f_m) \left( Q_k(f_k,f_k) - Q_k(f_m,f_m)  \right) p^0 dp \nonumber \\
&\quad + \int_{\mathbb{R}^3} \text{sgn}  (f_k - f_m) \left( Q_k(f_m,f_m) - Q_m(f_m,f_m)  \right) p^0 dp + A^2 \int | f_k - f_m | \frac{ ( p^0 )^2 - 1 }{ p^0 } \, d p \nonumber \\
&= :I + J + C_A \| f_k - f_m \|_1 ,
\end{align}
where we used Lemma \ref{lem est p}. We first estimate $ I $ as follows. Note that
\begin{align}
& Q_k(f_k,f_k) - Q_k(f_m,f_m) \nonumber \\
&= (\det g^{ - 1 } )^{\frac{1}{2}} \iiint v_{\phi,k} (h_k)^\gamma ( f_k(p')f_k(q') - f_k(p)f_k(q) -f_m(p')f_m(q') + f_m(p)f_m(q) ) \, d\omega \, dq \, dp .
\end{align}
Then, $ I $ can be written as
\begin{align}
I&= \frac{(\det g^{ - 1 } )^{\frac{1}{2}}}{2} \iiint \text{sgn}  (f_k- f_m) v_{\phi,k} (h_k)^\gamma (f_k(p')-f_m(p')) (f_k(q')+f_m(q')) p^0 d\omega \, dq \, dp \nonumber \\
&\quad + \frac{(\det g^{ - 1 } )^{\frac{1}{2}}}{2} \iiint \text{sgn}  (f_k- f_m) v_{\phi,k} (h_k)^\gamma (f_k(p')+f_m(p')) (f_k(q')-f_m(q')) p^0 d\omega \, dq \, dp \nonumber \\
&\quad - \frac{(\det g^{ - 1 } )^{\frac{1}{2}}}{2} \iiint \text{sgn}  (f_k- f_m) v_{\phi,k} (h_k)^\gamma (f_k(p)-f_m(p)) (f_k(q)+f_m(q)) p^0 d\omega \, dq \, dp \nonumber \\
&\quad - \frac{(\det g^{ - 1 } )^{\frac{1}{2}}}{2} \iiint \text{sgn}  (f_k- f_m) v_{\phi,k} (h_k)^\gamma (f_k(p)+f_m(p)) (f_k(q)-f_m(q)) p^0 d\omega \, dq \, dp \nonumber \\
&= : I_1 + I_2 + I_3 + I_4 ,
\end{align}
each of which can be estimated as follows:
\begin{align}
| I_1 | & \leq \frac{(\det g^{ - 1 } )^{\frac{1}{2}} }{ 2 } \iiint v_{\phi,k} (h_k)^\gamma \vert f_k(p)-f_m(p) \vert (f_k(q)+f_m(q))  p'^0 d\omega \, dq \, dp, \\
| I_2 | & \leq \frac{(\det g^{ - 1 } )^{\frac{1}{2}} }{2} \iiint v_{\phi,k} (h_k)^\gamma \vert f_k(p)-f_m(p) \vert (f_k(q) +f_m(q))  q'^0 d\omega \, dq \, dp , \\
I_3 &= - \frac{(\det g^{ - 1 } )^{\frac{1}{2}} }{ 2 } \iiint v_{\phi,k} (h_k)^\gamma \vert f_k(p)-f_m(p) \vert (f_k(q)+f_m(q)) p^0 d\omega \, dq \, dp , \\
| I_4 | &\leq \frac{(\det g^{ - 1 } )^{\frac{1}{2}} }{ 2 }\iiint v_{\phi,k} (h_k)^\gamma \vert f_k(p)-f_m(p)\vert (f_k(q)+f_m(q))  q^0 d\omega \, dq \, dp .
\end{align}
Hence, we obtain
\begin{align}
I &\leq C_A \iiint v_{\phi,k} (h_k)^\gamma \vert f_k(p)-f_m(p) \vert (f_k(q)+f_m(q)) q^0  d\omega \, dq \, dp \nonumber \\
&\leq C \Vert f_k - f_m \Vert_{\frac{\gamma }{2}} \Vert f_k + f_m \Vert_{1+\frac{\gamma }{2}} \nonumber \\
&\leq C \Vert f_k - f_m \Vert_{1},
\end{align}
where we used Lemma \ref{lem tBoltz} for the boundedness of $ \| f_k \|_{ 1 + \frac{ \gamma }{ 2 } } $. Next, for $ J $, we notice that
\begin{align}
& Q_k(f_m,f_m) - Q_m(f_m,f_m) \nonumber \\
& = ( \det g^{ - 1 } )^{\frac{1}{2}} \iiint ( v_{\phi,k} -v_{\phi,m} ) (h_k)^\gamma ( f_m(p')f_m(q') - f_m(p)f_m(q) ) p^0 d\omega \, dq \, dp \nonumber \\
& \quad + ( \det g^{ - 1 } )^{\frac{1}{2}} \iiint v_{\phi,m} ( (h_k)^\gamma - (h_m)^\gamma ) ( f_m(p')f_m(q') - f_m(p)f_m(q) ) p^0 d\omega \, dq \, dp ,
\end{align}
where we have
\begin{align}
\vert v_{\phi,k} -v_{\phi,m} \vert &\leq {\mathds 1}_{\{ h\sqrt{s} \geq k \}} v_{\phi,m} , \\
\vert (h_k)^\gamma - (h_m)^\gamma \vert &\leq {\mathds 1}_{ \{h\geq k \}} (h_m)^\gamma .
\end{align}
Then, $ J $ is estimated as
\begin{align}
J &\leq ( \det g^{ - 1 } )^{\frac{1}{2}} \iiint_{ \{h\sqrt{s} \geq k \}}   v_{\phi,m} (h_k)^\gamma \left( f_m(p')f_m(q') + f_m(p)f_m(q) \right) p^0 d\omega \, dq \, dp \nonumber \\
& \quad + ( \det g^{ - 1 } )^{\frac{1}{2}} \iiint_{ \{h\geq k \}}   v_{\phi,m} (h_m)^\gamma \left( f_m(p')f_m(q') + f_m(p)f_m(q) \right) p^0 d\omega \, dq \, dp \nonumber \\
&:= J_1 + J_2 ,
\end{align}
where $ J_1 $ and $ J_2 $ are further estimated as follows:
\begin{align}
J_1 & \leq C ( \det g^{ - 1 } )^{\frac{1}{2}} \iint_{ \{h\sqrt{s} \geq k \}}   v_{\phi,m} (h_k)^\gamma  f_m(p)f_m(q) p^0 dq \, dp \nonumber \\
&\leq \frac{C_A }{k^{\eta}} \iint_{ \{4p^0q^0 \geq k \}}   v_{\phi,m} (h_k)^\gamma f_m(p)f_m(q)  (p^0)^{1+\eta} (q^0)^\eta dq \, dp \nonumber \\
&\leq \frac{C}{k^{\eta}} \Vert f_m \Vert_{1+ \frac{\gamma }{2} +\eta} \Vert f_m(t) \Vert_{\frac{\gamma}{2}+\eta} ,
\end{align}
where $ \eta > 0 $ is a small number satisfying
\begin{align}
1 + \frac{ \gamma }{ 2 } + \eta < \nu ,
\end{align}
and
\begin{align}
J_2 & \leq C ( \det g^{ - 1 } )^{\frac{1}{2}} \iint_{ \{h\geq k \}}   v_{\phi,m} (h_m)^\gamma  f_m(p)f_m(q) p^0 dq \, dp \nonumber \\
&\leq C \iint_{\left\{ \sqrt{g^{ab}p_a p_b} \geq \frac{k}{2} \right\} \cup \left\{ \sqrt{g^{ab}q_a q_b} \geq \frac{k}{2} \right\}} f_m(p)f_m(q) ( p^0 )^{ 1 + \frac{ \gamma }{ 2 } } ( q^0 )^{ \frac{ \gamma }{ 2 } } dq \, dp \nonumber \\
&\leq C \| f_m \|_{ 1 + \frac{ \gamma }{ 2 } } \int_{\left\{ \sqrt{g^{ab}q_a q_b} \geq \frac{k}{2} \right\}} f_m(q) ( q^0 )^{ \frac{ \gamma }{ 2 } } dq \nonumber \\
&\leq \frac{ C }{ k } \| f_m \|_{ 1 + \frac{ \gamma }{ 2 } } \int_{\bbr^3 } f_m(q) ( q^0 )^{ 1 + \frac{ \gamma }{ 2 } } dq \nonumber \\
&\leq \frac{ C }{ k } \| f_m \|_{ 1 + \frac{ \gamma }{ 2 } }^2 .
\end{align}
We combine the above estimates to obtain
\begin{align}
& \frac{d}{dt} \Vert f_k - f_m \Vert_{1} \leq C \Vert f_k - f_m \Vert_{1} + \frac{ C }{ k^\eta } ,
\end{align}
which shows that the sequence $ \{ f_m \} $ is Cauchy in $ L^1_1 $. Hence, we obtain a solution to the original Boltzmann equation \eqref{LBoltzmann} with \eqref{LQ}. The property \eqref{prop Boltz-1} can be derived by the same calculation as in Lemma \ref{lem tBoltz}, and this completes the proof.
\end{proof}

\subsection{Local existence for the Einstein--Boltzmann system} \label{sec LEB}
We now consider the coupled Einstein--Boltzmann system \eqref{LEinstein1}--\eqref{LQ}. Local existence will be obtained by iterating the Einstein equations \eqref{LEinstein1}--\eqref{LEinstein2} and the Boltzmann equation \eqref{LBoltzmann} with \eqref{LQ}.

We define the iteration as follows. Suppose that an inverse metric $ g_0^{ - 1 } $, a second fundamental form $ k_0 $ and a distribution function $ f_0 $ are given as initial data, and let $ { g_0 }^{ a b } $ and $ { k_0 }_{ a b } $ denote the $ ( a , b ) $-components of $ g_0^{ - 1 } $ and $ k_0 $, respectively. We define the zeroth iteration functions with a slight abuse of notation as
\begin{align}
{ g_0 }^{ a b } ( t ) = { g_0 }^{ a b } , \qquad { k_0 }_{ a b } ( t ) = { k_0 }_{ a b } , \qquad f_0 ( t , p ) = f_0 ( p ) .
\end{align}
Now, suppose that the $ j $-th iteration functions $ g_j^{ - 1 } $, $ k_j $ and $ f_j $ are given, and let $ { g_j }^{ a b } $ and $ { k_j }_{ a b } $ denote the $ ( a , b ) $-components of $ g_j^{ - 1 } $ and $ k_j $, respectively. Then, define $ f_{ j + 1 } $ as the solution of the Boltzmann equation with respect to $ { g_j }^{ a b } $ and $ { k_j }_{ a b } $:
\begin{align}
\frac{ \partial f_{ j + 1 } }{ \partial t } & = Q_j(f_{ j + 1 },f_{ j + 1 }), \label{iter f} \\
Q_j(f_{ j + 1 },f_{ j + 1 }) & = ( \det g_j^{ - 1 } )^{\frac{1}{2}} \iint \frac{ h_j^{1+\gamma } \sqrt{s_j}}{{p_j}^0 {q_j}^0}( f_{ j + 1 }(p_j') f_{ j + 1 }(q_j') - f_{ j + 1 }(p)f_{ j + 1 }(q) ) \, d\omega \, dq. \label{iter Q}
\end{align}
Here, ${p_j}^0$, ${q_j}^0$, $h_j$ and $s_j$ are defined by \eqref{p^0}--\eqref{s} using $ { g_j }^{ a b } $:
\begin{align}
{p_j}^0 &= \sqrt{ 1+ {g_j}^{ ab } p_a p_b} , \label{iter p} \\
{q_j}^0 &= \sqrt{ 1+ {g_j}^{ ab } q_a q_b} , \label{iter q} \\
h_j &= \sqrt{ - ( { p_j }^0 - { q_j }^0 )^2 + {g_j}^{ab} (p_a - q_a) (p_b - q_b)} , \label{iter h} \\
s_j &= ( {p_j}^0 + {q_j}^0 )^2 - {g_j}^{ab} (p_a + q_a) (p_b + q_b) . \label{iter s}
\end{align}
For the parametrization of the post-collision momenta $ p'_j $ and $ q'_j $, we use $ g_j^{ - 1 } $ to obtain an orthonormal frame $ e_j^{ - 1 } $ as in \eqref{onf}, and let $ { { e_j }^i }_a$ denote the $ ( i , a ) $-component of $ e_j^{ - 1 } $. Let $ { p'_j }^0 $, $ { q'_j }^0 $, $ { p'_j }_a $ and $ { q'_j }_a $ denote the particle energies and the $ a $-th components of the three-dimensional momenta $ p'_j $ and $ q'_j $, respectively. By using \eqref{p'^0}--\eqref{q'}, we obtain
\begin{align}
{ p'_j }^0 &= \frac{ { n_j }^0}{2} + \frac{h_j }{2} \frac{ { n_j }^a \omega_i {{e_j}^i}_a }{ \sqrt{ s_j } }, \label{iter p'0} \\
{ q'_j }^0 &= \frac{ { n_j }^0}{2} - \frac{h_j }{2} \frac{ { n_j }^a \omega_i {{e_j}^i}_a }{ \sqrt{ s_j } }, \label{iter q'0} \\
{ p'_j }_a &= \frac{n_a}{2} + \frac{h_j }{2} \left( \omega_i {{ e_j }^i}_a + \frac{ { n_j }^b \omega_i { { e_j }^i}_b}{\sqrt{s_j }({ n_j }^0 + \sqrt{s_j })} n_a \right) , \label{iter p'} \\
{ q'_j }_a &= \frac{n_a}{2} - \frac{h_j }{2} \left( \omega_i {{ e_j }^i}_a + \frac{ { n_j }^b \omega_i {{e_j }^i}_b}{\sqrt{s_j }({ n_j }^0 + \sqrt{s_j })} n_a \right) , \label{iter q'}
\end{align}
where the index $ j $ indicates that the metric $ g_j $ is being used, so that the index $ j $ is not summed over under the Einstein summation convention. We now apply Proposition \ref{prop Boltz} to obtain a solution to the Boltzmann equation \eqref{iter f}--\eqref{iter Q} with respect to $ g_j^{ - 1 } $, and let $ f_{ j + 1 } $ denote the solution. Next, we use $ f_{ j + 1 } $ to define the following matter terms:
\begin{align}
{S_{j+1}}_{ab} &= (\det g_j^{ - 1 } )^{\frac{1}{2}} \int f_{j+1}(p) \frac{p_a p_b}{ {p_j}^0} \, dp , \label{iter S} \\
\rho_{j+1} &= (\det g_j^{ - 1 } )^{\frac{1}{2}} \int f_{j+1}(p)  {p_j}^0 dp . \label{iter rho}
\end{align}
Finally, we define $ { g_{ j + 1 } }^{ a b } $ and $ { k_{ j + 1 } }_{ a b } $ as the solutions of the following equations:
\begin{align}
\frac{d}{dt} {g_{j+1}}^{ab} &= - 2 { g_j }^{ a c } { g_j }^{ b d } {k_j}_{c d }, \label{iter g} \\
\frac{d}{dt} {k_{j+1}}_{ab} &= 2 { k_j }_{ a c } { k_j }_{ b d } { g_j }^{ c d } - ( { g_j }^{ c d } { k_j }_{ c d } ) { k_j }_{ a b } + { S_{ j + 1 } }_{ a b } + \frac12 ( \rho_{ j + 1 } - { g_j }^{ c d } { S_{ j + 1 } }_{ c d } ) { g_j }_{ a b } , \label{iter k}
\end{align}
where $ { g_j }_{ a b } $ is understood as the inverse of $ { g_j }^{ a b } $.

\subsubsection{Uniform estimates}
In this part, we show that iteration functions are bounded uniformly in $ j $ on a finite time interval. We will also show that $ p $-derivatives of $ f_j $ are uniformly bounded. To estimate $ p $-derivatives, we will use Theorem 1.2 of \cite{CL}, where the Boltzmann equation was studied in special relativity and the following chain rule for the derivatives with respect to momentum variable $ v $ was obtained:
\begin{align}
\partial_{ v_j } Q ( h , f ) = \frac{ 1 }{ v_0 } Q ( h , ( v_0 \partial_{ v_j } f ) ) + \frac{ 1 }{ v_0 } Q ( ( v_0 \partial_{ v_j } h ) , f ) - \frac{ v_j }{ v_0^2 } Q ( h , f ) . \label{chain rule}
\end{align}
In our notation, the momentum variable $ p $ is written as $ \p $ in the orthonormal frame such that
\begin{align}
p_a = \hat{ p }_i { e^i }_a , \qquad \frac{ \partial }{ \partial \p_i } = { e^i }_a \frac{ \partial }{ \partial p_a } , \qquad \frac{ \partial }{ \partial p_a } = { e_i }^a \frac{ \partial }{ \partial \p_i } ,
\end{align}
where $ { e_i }^a $ denote the inverse of $ { e^i }_a $. Let $ \f $ and $ \Q $ denote the distribution function and the collision operator written in the orthonormal frame, respectively:
\begin{align}
f ( t , p ) = \f ( t , \p ) , \qquad Q ( f , f ) = \Q ( \f , \f ) .
\end{align}
Then, the chain rule \eqref{chain rule} can be applied to $ \f $ and $ \Q $. We now obtain
\begin{align}
\frac{ \partial }{ \partial p_a } Q ( h , f ) & = { e_i }^a \frac{ \partial }{ \partial \p_i } \Q ( \hat h , \f ) \nonumber \\
& = { e_i }^a \left( \frac{ 1 }{ p^0 } \Q \left( \hat h , p^0 \frac{ \partial \f }{ \partial \p_i } \right) + \frac{ 1 }{ p^0 } \Q \left( p^0 \frac{ \partial \hat h }{ \partial \p_i } , \f \right) - \frac{ \delta^{ i j } \p_j }{ ( p^0 )^2 } \Q ( \f , \f ) \right) \nonumber \\
& = { e_i }^a \left( \frac{ 1 }{ p^0 } Q \left( h , p^0 { e^i }_b \frac{ \partial f }{ \partial p_b } \right) + \frac{ 1 }{ p^0 } Q \left( p^0 { e^i }_b \frac{ \partial h }{ \partial p_b } , f \right) - \frac{ g^{ b c } { e^i }_b p_c }{ ( p^0 )^2 } Q ( f , f ) \right) \nonumber \\
& = \frac{ 1 }{ p^0 } Q \left( h , p^0 \frac{ \partial f }{ \partial p_a } \right) + \frac{ 1 }{ p^0 } Q \left( p^0 \frac{ \partial h }{ \partial p_a } , f \right) - \frac{ g^{ a c } p_c }{ ( p^0 )^2 } Q ( f , f ) , \label{chain rule1}
\end{align}
where we used $ g^{ b c } { e^i }_b { e^j }_c = \delta^{ i j } $ and the bilinearity of $ Q $. This will be used to obtain the estimate \eqref{uniform_j_t3} in the following lemma.

\begin{lemma} \label{lem uniform}
Let $ g_0^{ - 1 } $, $ k_0 $ and $ f_0 $ be initial data of the Einstein--Boltzmann system, and consider the iteration \eqref{iter f}, \eqref{iter Q}, \eqref{iter g} and \eqref{iter k}. Suppose that initial data satisfy
\begin{align}
\| g_0^{ - 1 } \| \leq A , \qquad \| k_0 \| \leq A , \qquad \frac{ 1 }{ \det g_0^{ - 1 } } \leq A , \qquad \| f_0 \|_{ g_0 , r } \leq A ,
\end{align}
for some $ A > 0 $ with $ r > 2 + \gamma / 2 $. Then, there exists an interval $ [ t_0 , T ] $ such that the following estimates hold:
\begin{align}
\sup_{ j \geq 0 } \sup_{ t_0 \leq t \leq T } \| g_j^{ - 1 } ( t ) \| \leq 2 A , & \qquad \sup_{ j \geq 0 } \sup_{ t_0 \leq t \leq T } \| k_j ( t ) \| \leq 2 A , \label{uniform_j_t1} \\
\sup_{ j \geq 0 } \sup_{ t_0 \leq t \leq T } \frac{ 1 }{ \det g_j^{ - 1 } ( t ) } \leq 2 A , & \qquad \sup_{ j \geq 0 } \sup_{ t_0 \leq t \leq T } \| f_{ j + 1 } ( t ) \|_{ g_j , r } \leq 2 A . \label{uniform_j_t2}
\end{align}
If, in addition, $ \partial_p f_0 \in L^1_{ g_0 , r } ( \bbr^3 ) $, then we obtain
\begin{align}
\sup_{ j \geq 0 } \sup_{ t_0 \leq t \leq T } \left\| \frac{ \partial f_{ j + 1 } }{ \partial p } ( t ) \right\|_{ g_j , r } \leq C_A , \label{uniform_j_t3}
\end{align}
where $ C_A $ depends on $ A $ and initial value of $ \partial_p f_0 $.
\end{lemma}
\begin{proof}
The differential equation for $ { g_{ j + 1 } }^{ a b } $ is given by \eqref{iter g}. So, we obtain
\begin{align}
\frac{ d }{ d t } \| g_{ j + 1 }^{ - 1 } \| & \leq C \| g_j^{ - 1 } \|^2 \| k_j \| . \label{dt_gj}
\end{align}
To obtain the estimate for $ \| k_j \| $, we notice that
\begin{align}
| \rho_{ j + 1 } | & \leq C \| g_j^{ - 1 } \|^{ \frac32 } \int f_{ j + 1 } ( p ) { p_j }^0 d p \leq C \| g_j^{ - 1 } \|^{ \frac32 } \| f_{ j + 1 } \|_{ g_j , 1 } , \\
{ g_j }^{ c d } { S_{ j + 1 } }_{ c d } & \leq C \| g_j^{ - 1 } \|^{ \frac32 } \int f_{j+1}(p) \frac{ { g_j }^{ c d } p_c p_d }{ {p_j}^0} \, dp \leq C \| g_j^{ - 1 } \|^{ \frac32 } \| f_{ j + 1 } \|_{ g_j , 1 } ,
\end{align}
since $ { g_j }^{ c d } p_c p_d = ( { p_j }^0 )^2 - 1 $. Moreover, since $ p_a = \p_i { e^i }_a $, we have
\begin{align}
| {S_{j+1}}_{ab} | &\leq C \| g_j^{ - 1 } \|^{ \frac32 } \int f_{j+1}(p) \frac{ | \p_i { { e_j }^i }_a | | \p_k { { e_j }^k }_b | }{ { p_j }^0 } \, dp \nonumber \\
& \leq C \| g_j^{ - 1 } \|^{ \frac32 } \| e_j^{ - 1 } \|^2 \int f_{ j + 1 } ( p ) { p_j }^0 d p \nonumber \\
& \leq C \frac{ \| g_j^{ - 1 } \|^{ \frac{ 13 }{ 2 } } }{ ( \det g_j^{ - 1 } )^2 } \| f_{ j + 1 } \|_{ g_j , 1 } ,
\end{align}
where we used Lemma \ref{lem e_bound}. Now, by using \eqref{iter k}, we obtain
\begin{align}
\frac{ d }{ d t } \| k_{ j + 1 } \| & \leq C \left( \| g_j^{ - 1 } \| \| k_j \|^2 + \frac{ \| g_j^{ - 1 } \|^{ \frac{ 13 }{ 2 } } }{ ( \det g_j^{ - 1 } )^2 } \| f_{ j + 1 } \|_{ g_j , 1 } \right) + C \| g_j^{ - 1 } \|^{ \frac32 } \| f_{ j + 1 } \|_{ g_j , 1 } \frac{ \| g_j^{ - 1 } \|^2 }{ \det g_j^{ - 1 } } . \label{dt_kj}
\end{align}
For the estimate of the determinants, we notice that
\begin{align}
\frac{ d }{ d t } \det g_{ j + 1 }^{ - 1 } & = - 2 { g_{ j + 1 } }_{ a b } { k_j }^{ a b } \det g_{ j + 1 }^{ - 1 } \nonumber \\
& = - 2 { g_{ j + 1 } }_{ a b } { g_j }^{ a c } { g_j }^{ b d } { k_j }_{ c d } \det g_{ j + 1 }^{ - 1 } ,
\end{align}
where $ { g_{ j + 1 } }_{ a b } $ is understood as the inverse of $ { g_{ j + 1 } }^{ a b } $. Hence, we have
\begin{align}
\frac{ d }{ d t } \left( \frac{ 1 }{ \det g_{ j + 1 }^{ - 1 } } \right) & = \frac{ 2 { g_{ j + 1 } }_{ a b } { g_j }^{ a c } { g_j }^{ b d } { k_j }_{ c d } }{ \det g_{ j + 1 }^{ - 1 } } \nonumber \\
& \leq C \| g_{ j + 1 }^{ - 1 } \|^2 \| g_j^{ - 1 } \|^2 \| k_j \| \frac{ 1 }{ ( \det g_{ j + 1 }^{ - 1 } )^2 } , \label{dt_detgj}
\end{align}
where we used the fact each element of $ { g_{ j + 1 } }_{ a b } $ is a polynomial of degree two in $ { g_{ j + 1 } }^{ a b } $ divided by the determinant $ \det g_{ j + 1 }^{ - 1 } $.

Next, we consider the Boltzmann equation \eqref{iter f}--\eqref{iter Q}. The estimate of $ f_j $ is basically the same as in Lemma \ref{lem tBoltz}. We multiply the equation \eqref{iter f} with \eqref{iter Q} by $ ( { p_j }^0 )^r $ to obtain
\begin{align}
\frac{ d }{ d t } \| f_{ j + 1 } \|_{ g_j , r } & = ( \det g_j^{ - 1 } )^{\frac{1}{2}} \iiint \frac{ h_j^{1+\gamma } \sqrt{s_j}}{{p_j}^0 {q_j}^0}( f_{ j + 1 }(p_j') f_{ j + 1 }(q_j') - f_{ j + 1 }(p)f_{ j + 1 }(q) ) ( { p_j }^0 )^r d\omega \, dq \, d p \nonumber \\
& \quad - r \int f_{ j + 1 } ( p ) ( { p_j }^0 )^{ r - 2 } { g_{ j - 1 } }^{ a c } { g_{ j - 1 } }^{ b d } { k_{ j - 1 } }_{ c d } p_a p_b \, d p \nonumber \\
& \leq \frac{ ( \det g_j^{ - 1 } )^{\frac{1}{2}} }{ 2 } \iiint \frac{ h_j^{1+\gamma } \sqrt{s_j}}{{p_j}^0 {q_j}^0} f_{ j + 1 }(p)f_{ j + 1 }(q) ( ( { p_j' }^0 )^r + ( { q_j' }^0 )^r - ( { p_j }^0 )^r - ( { q_j }^0 )^r ) \, d\omega \, dq \, d p \nonumber \\
& \quad + C \| g_{ j - 1 }^{ - 1 } \|^2 \| k_{ j - 1 } \| \| e_{ j }^{ - 1 } \|^2 \int f_{ j + 1 } ( p ) ( { p_j }^0 )^{ r } d p \nonumber \allowdisplaybreaks \\
& \leq C_r ( \det g_j^{ - 1 } )^{\frac{1}{2}} \iint \frac{ h_j^{1+\gamma } \sqrt{s_j}}{{p_j}^0 {q_j}^0} f_{ j + 1 }(p)f_{ j + 1 }(q) ( ( { p_j }^0 )^{ r - 1 } { q_j }^0 + { p_j }^0 ( { q_j }^0 )^{ r - 1 } ) \, dq \, d p \nonumber \\
& \quad - c_r ( \det g_j^{ - 1 } )^{\frac{1}{2}} \iint \frac{ h_j^{1+\gamma } \sqrt{s_j}}{{p_j}^0 {q_j}^0} f_{ j + 1 }(p)f_{ j + 1 }(q) ( ( { p_j }^0 )^{ r } + ( { q_j }^0 )^{ r } ) \, dq \, d p \nonumber \\
& \quad + C \| g_{ j - 1 }^{ - 1 } \|^2 \| k_{ j - 1 } \| \frac{ \| g_j^{ - 1 } \|^5 }{ ( \det g_j^{ - 1 } )^2 } \| f_{ j + 1 } \|_{ g_j , r } ,
\end{align}
where we used Lemmas \ref{lem Povzner}, \ref{lem symmetry}, \ref{lem e_bound} and \eqref{p_equiv2}. We notice that for $ r = 1 $,
\begin{align}
\frac{ d }{ d t } \| f _{ j + 1 } \|_{ g_j , 1 } \leq C \| g_{ j - 1 }^{ - 1 } \|^2 \| k_{ j - 1 } \| \frac{ \| g_j^{ - 1 } \|^5 }{ ( \det g_j^{ - 1 } )^2 } \| f_{ j + 1 } \|_{ g_j , 1 } .
\end{align}
For $ r \geq 1 $, we follow the proof of Lemma \ref{lem tBoltz} to obtain
\begin{align}
\frac{ d }{ d t } \| f_{ j + 1 } \|_{ g_j , r } & \leq C ( \det g_j^{ - 1 } )^{\frac{1}{2}} \iint f_{ j + 1 }(p)f_{ j + 1 }(q) ( { p_j }^0 )^{ r - 1 + \gamma } { q_j }^0 dq \, d p \nonumber \\
& \quad + C \| g_{ j - 1 }^{ - 1 } \|^2 \| k_{ j - 1 } \| \frac{ \| g_j^{ - 1 } \|^5 }{ ( \det g_j^{ - 1 } )^2 } \| f_{ j + 1 } \|_{ g_j , r } \nonumber \\
& \leq C \| g_j^{ - 1 } \|^{\frac{3}{2}} \| f_{ j + 1 } \|_{ g_j , r } \| f_{ j + 1 } \|_{ g_j , 1 } + C \| g_{ j - 1 }^{ - 1 } \|^2 \| k_{ j - 1 } \| \frac{ \| g_j^{ - 1 } \|^5 }{ ( \det g_j^{ - 1 } )^2 } \| f_{ j + 1 } \|_{ g_j , r } , \label{dt_fj}
\end{align}
since $ \gamma < 1 $. We combine \eqref{dt_gj}--\eqref{dt_fj} to obtain an interval $ [ t_0 , T ] $, on which the following quantities are bounded by $ 2 A $ uniformly in $ j $:
\begin{align}
\| g_j^{ - 1 } \| , \quad \| k_j \| , \quad \frac{ 1 }{ \det g_j^{ - 1 } } , \quad \| f_{ j+1 } \|_{ g_j , r } ,
\end{align}
provided that initial values of them are bounded by $ A $. This proves the estimates \eqref{uniform_j_t1}--\eqref{uniform_j_t2}.

We next consider the estimate for $ \partial_p f_{ j } $ on the interval $ [ t_0 , T ] $. Take the derivative with respect to $ p $ on the equation \eqref{iter f} with \eqref{iter Q} and apply the chain rule \eqref{chain rule1} to obtain
\begin{align}
& \frac{ \partial }{ \partial t } \left( \frac{ \partial f_{ j + 1 } }{ \partial p_a } \right) \nonumber \\
& = \frac{ 1 }{ { p_j }^0 } Q_j \left( f_{ j + 1 } , { p_j }^0 \frac{ \partial f_{ j + 1 } }{ \partial p_a } \right) + \frac{ 1 }{ { p_j }^0 } Q_j \left( { p_j }^0 \frac{ \partial f_{ j + 1 } }{ \partial p_a } , f_{ j + 1 } \right) - \frac{ { g_j }^{ a b } p_b }{ ( { p_j }^0 )^2 } Q_j ( f_{ j + 1 } , f_{ j + 1 } ) \nonumber \\
& = ( \det g_j^{ - 1 } )^{\frac{1}{2}} \iint \frac{ h_j^{1+\gamma } \sqrt{s_j}}{ ( {p_j}^0 )^2 {q_j}^0} \left( f_{ j + 1 }(p_j') { q'_j }^0 \frac{ \partial f_{ j + 1 } }{ \partial p_a } (q_j') - f_{ j + 1 }(p) { q_j }^0 \frac{ \partial f_{ j + 1 } }{ \partial p_a } (q ) \right) d\omega \, dq \nonumber \\
& \quad + ( \det g_j^{ - 1 } )^{\frac{1}{2}} \iint \frac{ h_j^{1+\gamma } \sqrt{s_j}}{ ( {p_j}^0 )^2 {q_j}^0} \left( { p'_j }^0 \frac{ \partial f_{ j + 1 } }{ \partial p_a } (p_j') f_{ j + 1 } (q_j') - {p_j }^0 \frac{ \partial f_{ j + 1 } }{ \partial p_a } (p) f_{ j + 1 } (q ) \right) d\omega \, dq \nonumber \\
& \quad - ( \det g_j^{ - 1 } )^{\frac{1}{2}} \iint \frac{ { g_j }^{ a b } p_b h_j^{1+\gamma } \sqrt{s_j}}{ ( {p_j}^0 )^3 {q_j}^0}( f_{ j + 1 }(p_j') f_{ j + 1 }(q_j') - f_{ j + 1 }(p)f_{ j + 1 }(q) ) \, d\omega \, dq .
\end{align}
We multiply the above equation by $ ( { p_j }^0 )^r $ to obtain
\begin{align}
& \frac{ \partial }{ \partial t } \left( ( { p_j }^0 )^r \frac{ \partial f_{ j + 1 } }{ \partial p_a } \right) - \frac{ \partial ( { p_j }^0 )^r }{ \partial t } \frac{ \partial f_{ j + 1 } }{ \partial p_a } \nonumber \\
& = ( \det g_j^{ - 1 } )^{\frac{1}{2}} \iint \frac{ h_j^{1+\gamma } \sqrt{s_j}}{ ( {p_j}^0 )^2 {q_j}^0} \left( f_{ j + 1 }(p_j') { q'_j }^0 \frac{ \partial f_{ j + 1 } }{ \partial p_a } (q_j') - f_{ j + 1 }(p) { q_j }^0 \frac{ \partial f_{ j + 1 } }{ \partial p_a } (q ) \right) ( { p_j }^0 )^r d\omega \, dq \nonumber \\
& \quad + ( \det g_j^{ - 1 } )^{\frac{1}{2}} \iint \frac{ h_j^{1+\gamma } \sqrt{s_j}}{ ( {p_j}^0 )^2 {q_j}^0} \left( { p'_j }^0 \frac{ \partial f_{ j + 1 } }{ \partial p_a } (p_j') f_{ j + 1 } (q_j') - {p_j }^0 \frac{ \partial f_{ j + 1 } }{ \partial p_a } (p) f_{ j + 1 } (q ) \right) ( { p_j }^0 )^r d\omega \, dq \nonumber \\
& \quad - ( \det g_j^{ - 1 } )^{\frac{1}{2}} \iint \frac{ { g_j }^{ a b } p_b h_j^{1+\gamma } \sqrt{s_j}}{ ( {p_j}^0 )^3 {q_j}^0}( f_{ j + 1 }(p_j') f_{ j + 1 }(q_j') - f_{ j + 1 }(p)f_{ j + 1 }(q) ) ( { p_j }^0 )^r d\omega \, dq ,
\end{align}
and then multiply $ ( \partial_{ p_a } f_{ j + 1 } ) / | \partial_{ p_a } f_{ j + 1 } | $ to obtain
\begin{align}
& \frac{ \partial }{ \partial t } \left| ( { p_j }^0 )^r \frac{ \partial f_{ j + 1 } }{ \partial p_a } \right| - \frac{ \partial ( { p_j }^0 )^r }{ \partial t } \left| \frac{ \partial f_{ j + 1 } }{ \partial p_a } \right| \nonumber \\
& \leq ( \det g_j^{ - 1 } )^{\frac{1}{2}} \iint \frac{ h_j^{1+\gamma } \sqrt{s_j}}{ ( {p_j}^0 )^2 {q_j}^0} \left( f_{ j + 1 }(p_j') { q'_j }^0 \left| \frac{ \partial f_{ j + 1 } }{ \partial p_a } (q_j') \right| + f_{ j + 1 }(p) { q_j }^0 \left| \frac{ \partial f_{ j + 1 } }{ \partial p_a } (q ) \right| \right) ( { p_j }^0 )^r d\omega \, dq \nonumber \\
& \quad + ( \det g_j^{ - 1 } )^{\frac{1}{2}} \iint \frac{ h_j^{1+\gamma } \sqrt{s_j}}{ ( {p_j}^0 )^2 {q_j}^0} \left( { p'_j }^0 \left| \frac{ \partial f_{ j + 1 } }{ \partial p_a } (p_j') \right| f_{ j + 1 } (q_j') - {p_j }^0 \left| \frac{ \partial f_{ j + 1 } }{ \partial p_a } (p) \right| f_{ j + 1 } (q ) \right) ( { p_j }^0 )^r d\omega \, dq \nonumber \\
& \quad + ( \det g_j^{ - 1 } )^{\frac{1}{2}} \iint \frac{ | { g_j }^{ a b } p_b | h_j^{1+\gamma } \sqrt{s_j}}{ ( {p_j}^0 )^3 {q_j}^0}( f_{ j + 1 }(p_j') f_{ j + 1 }(q_j') + f_{ j + 1 }(p)f_{ j + 1 }(q) ) ( { p_j }^0 )^r d\omega \, dq .
\end{align}
Now, we integrate the above over $ \bbr^3 $ to obtain
\begin{align}
\frac{ d }{ d t } \left\| \frac{ \partial f_{ j + 1 } }{ \partial p_a } \right\|_{ g_j , r } \leq L_0 + L_1 + L_2 + L_3 - L_4 + L_5 + L_6 , \label{est_L}
\end{align}
where $ L_0 , \dots , L_6 $ are estimated as follows. For $ L_0 $, we note that
\begin{align}
\frac{ \partial ( { p_j }^0 )^r }{ \partial t } = - r ( { p_j }^0 )^{ r - 2 } { g_{ j - 1 } }^{ a c } { g_{ j - 1 } }^{ b d } { k_{ k - 1 } }_{ c d } p_a p_b ,
\end{align}
so that we have
\begin{align}
\left| \frac{ \partial ( { p_j }^0 )^r }{ \partial t } \right| \leq C \| g_{ j - 1 }^{ - 1 } \|^2 \| k_{ j - 1 } \| \| e_j^{ - 1 } \|^2 ( { p_j }^0 )^r \leq C_A ( { p_j }^0 )^r ,
\end{align}
where $ C_A $ is a constant depending on $ A $. Hence, we obtain
\begin{align}
L_0 \leq C_A \left\| \frac{ \partial f_{ j + 1 } }{ \partial p_a } \right\|_{ g_j , r } . \label{est_L0}
\end{align}
For $ L_1 $, $ L_2 $, $ L_3 $ and $ L_4 $, we obtain
\begin{align}
L_1 & = ( \det g_j^{ - 1 } )^{\frac{1}{2}} \iiint \frac{ h_j^{1+\gamma } \sqrt{s_j}}{ {p_j}^0 {q_j}^0} f_{ j + 1 }(p_j') { q'_j }^0 \left| \frac{ \partial f_{ j + 1 } }{ \partial p_a } (q_j') \right| ( { p_j }^0 )^{ r - 1 } d\omega \, dq \, d p \nonumber \\
& = ( \det g_j^{ - 1 } )^{\frac{1}{2}} \iiint \frac{ h_j^{1+\gamma } \sqrt{s_j}}{ {p_j}^0 {q_j}^0} f_{ j + 1 }( q ) { p_j }^0 \left| \frac{ \partial f_{ j + 1 } }{ \partial p_a } ( p ) \right| ( { q'_j }^0 )^{ r - 1 } d\omega \, dq \, d p , \\
L_2 & = ( \det g_j^{ - 1 } )^{\frac{1}{2}} \iiint \frac{ h_j^{1+\gamma } \sqrt{s_j}}{ {p_j}^0 {q_j}^0} f_{ j + 1 }(p) { q_j }^0 \left| \frac{ \partial f_{ j + 1 } }{ \partial p_a } (q ) \right| ( { p_j }^0 )^{ r - 1 } d\omega \, dq \, d p \nonumber \\
& = ( \det g_j^{ - 1 } )^{\frac{1}{2}} \iiint \frac{ h_j^{1+\gamma } \sqrt{s_j}}{ {p_j}^0 {q_j}^0} f_{ j + 1 }( q ) { p_j }^0 \left| \frac{ \partial f_{ j + 1 } }{ \partial p_a } ( p ) \right| ( { q_j }^0 )^{ r - 1 } d\omega \, dq \, d p , \allowdisplaybreaks \\
L_3 & = ( \det g_j^{ - 1 } )^{\frac{1}{2}} \iiint \frac{ h_j^{1+\gamma } \sqrt{s_j}}{ {p_j}^0 {q_j}^0} { p'_j }^0 \left| \frac{ \partial f_{ j + 1 } }{ \partial p_a } (p_j') \right| f_{ j + 1 } (q_j') ( { p_j }^0 )^{ r - 1 } d\omega \, dq \, d p \nonumber \\
& = ( \det g_j^{ - 1 } )^{\frac{1}{2}} \iiint \frac{ h_j^{1+\gamma } \sqrt{s_j}}{ {p_j}^0 {q_j}^0} { p_j }^0 \left| \frac{ \partial f_{ j + 1 } }{ \partial p_a } ( p ) \right| f_{ j + 1 } ( q ) ( { p'_j }^0 )^{ r - 1 } d\omega \, dq \, d p , \\
L_4 & = ( \det g_j^{ - 1 } )^{\frac{1}{2}} \iiint \frac{ h_j^{1+\gamma } \sqrt{s_j}}{ {p_j}^0 {q_j}^0} {p_j }^0 \left| \frac{ \partial f_{ j + 1 } }{ \partial p_a } (p) \right| f_{ j + 1 } (q ) ( { p_j }^0 )^{ r - 1 } d\omega \, dq \, d p .
\end{align}
Hence, we have
\begin{align}
& L_1 + L_2 + L_3 - L_4 \nonumber \\
& = ( \det g_j^{ - 1 } )^{\frac{1}{2}} \iiint \frac{ h_j^{1+\gamma } \sqrt{s_j}}{ {p_j}^0 {q_j}^0} {p_j }^0 \left| \frac{ \partial f_{ j + 1 } }{ \partial p_a } (p) \right| f_{ j + 1 } (q ) \nonumber \\ 
& \qquad \qquad \qquad \qquad \qquad \times \left( ( { p'_j }^0 )^{ r - 1 } + ( { q'_j }^0 )^{ r - 1 } + ( { q_j }^0 )^{ r - 1 } - ( { p_j }^0 )^{ r - 1 } \right) d\omega \, dq \, d p \nonumber \\
& \leq C_A \iint \frac{ h_j^{1+\gamma } \sqrt{s_j}}{ {p_j}^0 {q_j}^0} {p_j }^0 \left| \frac{ \partial f_{ j + 1 } }{ \partial p_a } (p) \right| f_{ j + 1 } (q ) \left( ( { p_j }^0 )^{ r - 2 } { q_j }^0 + { p_j }^0 ( { q_j }^0 )^{ r - 2 } + 2 ( { q_j }^0 )^{ r - 1 } \right) dq \, d p ,
\end{align}
where we used Lemma \ref{lem Povzner}. By a direct calculation, we obtain
\begin{align}
& L_1 + L_2 + L_3 - L_4 \nonumber \\
& \leq C_A \left( \left\| \frac{ \partial f_{ j + 1 } }{ \partial p_a } \right\|_{ g_j , \frac{ \gamma }{ 2 } + r - 1 } \| f_{ j + 1 } \|_{ g_j , \frac{ \gamma }{ 2 } + 1 } \right. \nonumber \\
& \qquad \qquad \left. + \left\| \frac{ \partial f_{ j + 1 } }{ \partial p_a } \right\|_{ g_j , \frac{ \gamma }{ 2 } + 2 } \| f_{ j + 1 } \|_{ g_j , \frac{ \gamma }{ 2 } + r - 2 } + \left\| \frac{ \partial f_{ j + 1 } }{ \partial p_a } \right\|_{ g_j , \frac{ \gamma }{ 2 } + 1 } \| f_{ j + 1 } \|_{ g_j , \frac{ \gamma }{ 2 } + r - 1 } \right) \nonumber \\
& \leq C_A \left\| \frac{ \partial f_{ j + 1 } }{ \partial p_a } \right\|_{ g_j , r } , \label{est_L1234}
\end{align}
since $ r > 2 + \gamma / 2 $. For $ L_5 $ and $ L_6 $, we have
\begin{align}
& L_5 + L_6 \nonumber \\
& \leq ( \det g_j^{ - 1 } )^{\frac{1}{2}} \iiint \frac{ | { g_j }^{ a b } p_b | h_j^{1+\gamma } \sqrt{s_j}}{ ( {p_j}^0 )^3 {q_j}^0}( f_{ j + 1 }(p_j') f_{ j + 1 }(q_j') + f_{ j + 1 }(p)f_{ j + 1 }(q) ) ( { p_j }^0 )^r d\omega \, dq \, d p \nonumber \\
& \leq C_A \iiint \frac{ h_j^{1+\gamma } \sqrt{s_j}}{ {p_j}^0 {q_j}^0}( f_{ j + 1 }(p_j') f_{ j + 1 }(q_j') + f_{ j + 1 }(p)f_{ j + 1 }(q) ) ( { p_j }^0 )^{ r - 1 } d\omega \, dq \, d p \nonumber \\
& \leq C_A \iiint \frac{ h_j^{1+\gamma } \sqrt{s_j}}{ {p_j}^0 {q_j}^0} f_{ j + 1 }(p)f_{ j + 1 }(q) ( ( { p'_j }^0 )^{ r - 1 } + ( { p_j }^0 )^{ r - 1 } ) \, d\omega \, dq \, d p \nonumber \\
& \leq C_A \| f_{ j + 1 } \|_{ g_j , \frac{ \gamma }{ 2 } + r - 1 } \| f_{ j + 1 } \|_{ g_j , \frac{ \gamma }{ 2 } } \nonumber \\
& \leq C_A , \label{est_L56}
\end{align}
where we used $ { p'_j }^0 \leq { p_j }^0 + { q_j }^0 $. We combine the estimates \eqref{est_L}, \eqref{est_L0}, \eqref{est_L1234} and \eqref{est_L56} to obtain the desired result \eqref{uniform_j_t3}.
\end{proof}

\subsubsection{Proof of the local existence}
We will show that the sequences $ f_j $, $ { g_j }^{ a b } $ and $ { k_j }_{ a b } $ obtained in Lemma \ref{lem uniform} converge. Let us first consider the Boltzmann equation \eqref{iter f}--\eqref{iter Q}. Below, we will assume that
\begin{align}
r > \gamma + \frac{ 15 }{ 2 } .
\end{align}
By a direct calculation, we obtain
\begin{align}
& \frac{ \partial ( f_{ j + 1 } - f_j ) }{ \partial t } \nonumber \\
& = ( ( \det g_j^{ - 1 } )^{\frac{1}{2}} - ( \det g_{ j - 1 }^{ - 1 }  )^{ \frac12 } ) \iint \frac{ h_j^{1+\gamma } \sqrt{s_j}}{{p_j}^0 {q_j}^0}( f_{ j + 1 }(p_j') f_{ j + 1 }(q_j') - f_{ j + 1 }(p)f_{ j + 1 }(q) ) \, d\omega \, dq \nonumber \\
& \quad + ( \det g_{ j - 1 }^{ - 1 } )^{\frac{1}{2}} \iint \left( \frac{ h_j^{1+\gamma } \sqrt{s_j}}{{p_j}^0 {q_j}^0} - \frac{ h_{ j - 1 }^{1+\gamma } \sqrt{s_{ j - 1 }}}{{p_{ j - 1 }}^0 {q_{ j - 1 }}^0} \right) ( f_{ j + 1 }(p_j') f_{ j + 1 }(q_j') - f_{ j + 1 }(p)f_{ j + 1 }(q) ) \, d\omega \, dq \nonumber \allowdisplaybreaks \\
& \quad + ( \det g_{ j - 1 }^{ - 1 } )^{\frac{1}{2}} \iint \frac{ h_{ j - 1 }^{1+\gamma } \sqrt{s_{ j - 1 }}}{{p_{ j - 1 }}^0 {q_{ j - 1 }}^0} ( f_{ j + 1 }(p_j') f_{ j + 1 }(q_j') - f_{ j + 1 }(p_{ j - 1 }' )f_{ j + 1 }(q_{ j - 1 }' ) ) \, d\omega \, dq \nonumber \allowdisplaybreaks \\
& \quad + \frac{ ( \det g_{ j - 1 }^{ - 1 } )^{\frac{1}{2}} }{ 2 } \iint \frac{ h_{ j - 1 }^{1+\gamma } \sqrt{s_{ j - 1 }}}{{p_{ j - 1 }}^0 {q_{ j - 1 }}^0} \nonumber \\
& \qquad \qquad \qquad \qquad \times \bigg( ( f_{ j + 1 } + f_{ j } ) ( p_{ j - 1 }' ) ( f_{ j + 1 } - f_{ j } ) ( q_{ j - 1 }' ) + ( f_{ j + 1 } - f_{ j } ) ( p_{ j - 1 }' ) ( f_{ j + 1 } + f_{ j } ) ( q_{ j - 1 }' ) \nonumber \\
& \qquad \qquad \qquad \qquad \qquad - ( f_{ j + 1 } + f_{ j } ) ( p ) ( f_{ j + 1 } - f_{ j } ) ( q ) - ( f_{ j + 1 } - f_{ j } ) ( p ) ( f_{ j + 1 } + f_{ j } ) ( q ) \bigg) \, d \omega \, d q .
\end{align}
Multiplying the above by $ ( f_{ j + 1 } - f_j ) ( p ) / | f_{ j + 1 } - f_j | ( p ) $ and $ { p_{ j - 1 } }^0 $, and integrating over $ \bbr^3 $, we obtain
\begin{align}
& \frac{ d }{ d t } \| f_{ j + 1 } - f_j \|_{ g_{ j - 1 } , 1 } \leq K_0 + K_1 + K_2 + K_3 + K_4 ,
\end{align}
where 
\begin{align}
K_0 & = \int_{ \bbr^3 } | f_{ j + 1 } - f_j | ( p ) \left| \frac{ \partial { p_{ j - 1 } }^0 }{ \partial t } \right| d p , \\
K_1 & = | ( \det g_j^{ - 1 } )^{\frac{1}{2}} - ( \det g_{ j - 1 }^{ - 1 } )^{ \frac12 } | \iiint \frac{ h_j^{1+\gamma } \sqrt{s_j}}{{p_j}^0 {q_j}^0}( f_{ j + 1 }(p_j') f_{ j + 1 }(q_j') + f_{ j + 1 }(p)f_{ j + 1 }(q) ) { p_{ j - 1 } }^0 d\omega \, dq \, d p , \\
K_2 & = ( \det g_{ j - 1 }^{ - 1 } )^{\frac{1}{2}} \iiint \left| \frac{ h_j^{1+\gamma } \sqrt{s_j}}{{p_j}^0 {q_j}^0} - \frac{ h_{ j - 1 }^{1+\gamma } \sqrt{s_{ j - 1 }}}{{p_{ j - 1 }}^0 {q_{ j - 1 }}^0} \right| ( f_{ j + 1 }(p_j') f_{ j + 1 }(q_j') + f_{ j + 1 }(p)f_{ j + 1 }(q) ) ( { p_{ j - 1 } }^0 )^r d\omega \, dq \, d p , \\
K_3 & = ( \det g_{ j - 1 }^{ - 1 } )^{\frac{1}{2}} \iiint \frac{ h_{ j - 1 }^{1+\gamma } \sqrt{s_{ j - 1 }}}{{p_{ j - 1 }}^0 {q_{ j - 1 }}^0} | f_{ j + 1 }(p_j') f_{ j + 1 }(q_j') - f_{ j + 1 }(p_{ j - 1 }' )f_{ j + 1 }(q_{ j - 1 }' ) | ( { p_{ j - 1 } }^0 )^r d\omega \, dq \, d p , \\
K_4 & = \frac{ ( \det g_{ j - 1 }^{ - 1 } )^{\frac{1}{2}} }{ 2 } \iiint \frac{ h_{ j - 1 }^{1+\gamma } \sqrt{s_{ j - 1 }}}{{p_{ j - 1 }}^0 {q_{ j - 1 }}^0} \bigg( ( f_{ j + 1 } + f_{ j } ) ( p_{ j - 1 }' ) | f_{ j + 1 } - f_{ j } | ( q_{ j - 1 }' ) + | f_{ j + 1 } - f_{ j } | ( p_{ j - 1 }' ) ( f_{ j + 1 } + f_{ j } ) ( q_{ j - 1 }' ) \nonumber \\
& \qquad \qquad \qquad \qquad \qquad + ( f_{ j + 1 } + f_{ j } ) ( p ) | f_{ j + 1 } - f_{ j } | ( q ) - | f_{ j + 1 } - f_{ j } | ( p ) ( f_{ j + 1 } + f_{ j } ) ( q ) \bigg) ( { p_{ j - 1 } }^0 )^r d \omega \, d q \, d p .
\end{align}
Below, we estimate each $ K_i $ separately. \medskip

\noindent $ \bullet $ The quantity $ K_0 $ can be estimated by using \eqref{iter p} and \eqref{iter g} and applying Lemma \ref{lem est p} as
\begin{align}
K_0 & \leq \int_{ \bbr^3 } | f_{ j + 1 } - f_j | ( p ) \frac{ | { g_{ j - 2 } }^{ a c } { g_{ j - 2 } }^{ b d } { k_{ j -2 } }_{ c d } p_a p_b | }{ { p_{ j - 1 } }^0 } \, d p \nonumber \\
& \leq C_A \int_{ \bbr^3 } | f_{ j + 1 } - f_j | ( p ) \frac{ \langle p \rangle^2 }{ { p_{ j - 1 } }^0 } d p \nonumber \\
& \leq C_A \| f_{ j + 1 } - f_j \|_{ g_{ j - 1 } , 1 } ,
\end{align}
since $ { p_{ j - 1 } }^0 $ and $ \langle p \rangle $ are equivalent as in \eqref{p_equiv1}--\eqref{p_equiv2}. \medskip

\noindent $ \bullet $ For $ K_1 $, we notice that $ \det g^{ - 1 } $ is a polynomial of degree three in $ g^{ a b } $, so that we obtain
\begin{align}
\left| \frac{ \partial ( \det { g_{ j_\lambda }^{ - 1 }  } )^{ \frac12 } }{ \partial g^{ k l } } \right| \leq C \frac{ \| g_{ j_\lambda }^{ - 1 } \|^2}{ ( \det { g_{ j_\lambda }^{ - 1 } } )^{ \frac12 } } ,
\end{align}
where $ g_{ j_\lambda }^{ - 1 } $ is given in Lemma \ref{lem F_alpha}. We use Lemmas \ref{lem det_lower} and \ref{lem uniform} to obtain
\begin{align}
\left| \frac{ \partial ( \det { g_{ j_\lambda }^{ - 1 } } )^{ \frac12 } }{ \partial g^{ k l } } \right| \leq C_A ,
\end{align}
and this implies by Lemma \ref{lem F_alpha} that
\begin{align}
| ( \det g_j^{ - 1 } )^{\frac{1}{2}} - ( \det g_{ j - 1 }^{ - 1 } )^{ \frac12 } | \leq C_A \| g_j^{ - 1 } - g_{ j - 1 }^{ - 1 } \| . \label{det difference}
\end{align}
We replace $ { p_{ j - 1 } }^0 $ with $ { p_{ j } }^0 $ in the integrand of $ K_1 $ to obtain
\begin{align}
K_1 & \leq C_A \| g_j^{ - 1 } - g_{ j - 1 }^{ - 1 } \| \iiint \frac{ h_j^{1+\gamma } \sqrt{s_j}}{{p_j}^0 {q_j}^0}( f_{ j + 1 }(p_j') f_{ j + 1 }(q_j') + f_{ j + 1 }(p)f_{ j + 1 }(q) ) { p_j }^0 d\omega \, dq \, d p \nonumber \\
& \leq C_A \| g_j^{ - 1 } - g_{ j - 1 }^{ - 1 } \| \iiint \frac{ h_j^{1+\gamma } \sqrt{s_j}}{{p_j}^0 {q_j}^0} f_{ j + 1 }(p) f_{ j + 1 }(q) ( { p'_j }^0 + { p_j }^0 ) \, d\omega \, dq \, d p \nonumber \\
& \leq C_A \| g_j^{ - 1 } - g_{ j - 1 }^{ - 1 } \| \iiint ( { p_j }^0 { q_j }^0 )^{ \frac{ \gamma }{ 2 } } f_{ j + 1 }(p) f_{ j + 1 }(q) ( { p_j }^0 + { q_j }^0 ) \, d\omega \, dq \, d p ,
\end{align}
where we used $ { p'_j }^0 \leq { p_j }^0 + { q_j }^0 $. Hence, we obtain
\begin{align}
K_1 & \leq C_A \| g_j^{ - 1 } - g_{ j - 1 }^{ - 1 } \| \| f_{ j + 1 } \|_{ g_j , \frac{ \gamma }{ 2 } + 1 } \| f_{ j + 1 } \|_{ g_j , \frac{ \gamma }{ 2 } } \nonumber \\
& \leq C_A \| g_j^{ - 1 } - g_{ j - 1 }^{ - 1 } \| ,
\end{align}
by the estimate \eqref{uniform_j_t2}. \medskip

\noindent $ \bullet $ For $ K_2 $, we need to consider the derivatives of $ h^{ 1 + \gamma } $, $ \sqrt{ s } $ and $ 1 / p^0 $ with respect to $ g^{ k l } $. By a direct calculation, we have
\begin{align}
\left| \frac{ \partial h^{ 1 + \gamma } }{ \partial g^{ k l } } \right| & = ( 1 + \gamma ) h^\gamma \left| \frac{ \partial h }{ \partial g^{ k l } } \right| \leq C \frac{ \| g^{ - 1 } \|^5 ( p^0 q^0 )^2 h^{ 1 + \gamma } }{ ( \det g^{ - 1 } )^2 } \leq C_A ( p^0 q^0 )^2 h^{ 1 + \gamma } ,
\end{align}
by using Lemma \ref{lem phs_dg}. In a similar way, we obtain
\begin{align}
\left| \frac{ \partial \sqrt{ s } }{ \partial g^{ k l } } \right| & \leq C \frac{ \| g^{ - 1 } \|^5 ( p^0 q^0 )^2 h }{ ( \det g^{ - 1 } )^2 } ,
\end{align}
and
\begin{align}
\left| \frac{ \partial }{ \partial g^{ k l } } \left( \frac{ 1 }{ p^0 } \right) \right| \leq C \frac{ 1 }{ ( p^0 )^2 } \frac{ \| g^{ - 1 } \|^{ 5 } p^0 }{ ( \det g^{ - 1 } )^2 } \leq C \frac{ \| g^{ - 1 } \|^{ 5 } }{ ( \det g^{ - 1 } )^2 p^0 } .
\end{align}
Hence, we use Lemma \ref{lem F_alpha} to obtain the following estimates:
\begin{align}
| h_j^{ 1 + \gamma } - h_{ j - 1 }^{ 1 + \gamma } | & \leq C_A \| g_j^{ - 1 } - g_{ j - 1 }^{ - 1 } \| \langle p \rangle^{ \frac52 + \frac{ \gamma }{ 2 } } \langle q \rangle^{ \frac52 + \frac{ \gamma }{ 2 } } , \\
| \sqrt{ s_j } - \sqrt{ s_{ j - 1 } } | & \leq C_A  \| g_j^{ - 1 } - g_{ j - 1 }^{ - 1 } \| \langle p \rangle^{ \frac52 } \langle q \rangle^{ \frac52 } , \\
\left| \frac{ 1 }{ { p_j }^0 } - \frac{ 1 }{ { p_{ j - 1 } }^0 } \right| & \leq C_A  \| g_j^{ - 1 } - g_{ j - 1 }^{ - 1 } \| \frac{ 1 }{ \langle p \rangle } , \label{1/p difference}
\end{align}
where we used the equivalence \eqref{p_equiv1}--\eqref{p_equiv2}. Then, the following quantity in the integrand of $ K_2 $ is estimated as follows:
\begin{align}
\left| \frac{ h_j^{1+\gamma } \sqrt{s_j}}{{p_j}^0 {q_j}^0} - \frac{ h_{ j - 1 }^{1+\gamma } \sqrt{s_{ j - 1 }}}{{p_{ j - 1 }}^0 {q_{ j - 1 }}^0} \right| \leq C_A \| g_j^{ - 1 } - g_{ j - 1 }^{ - 1 } \| \langle p \rangle^{ 2 + \frac{ \gamma }{ 2 } } \langle q \rangle^{ 2 + \frac{ \gamma }{ 2 } } .
\end{align}
Since $ \langle p \rangle $, $ { p_j }^0$ and $ { p_{ j - 1 } }^0 $ are equivalent, we obtain
\begin{align}
K_2 & = ( \det g_{ j - 1 }^{ - 1 } )^{\frac{1}{2}} \iiint \left| \frac{ h_j^{1+\gamma } \sqrt{s_j}}{{p_j}^0 {q_j}^0} - \frac{ h_{ j - 1 }^{1+\gamma } \sqrt{s_{ j - 1 }}}{{p_{ j - 1 }}^0 {q_{ j - 1 }}^0} \right| ( f_{ j + 1 }(p_j') f_{ j + 1 }(q_j') + f_{ j + 1 }(p)f_{ j + 1 }(q) ) { p_{ j - 1 } }^0 d\omega \, dq \, d p \nonumber \\
& \leq C_A \| g_j^{ - 1 } - g_{ j - 1 }^{ - 1 } \| \iiint ( { p_j }^0 )^{ 3 + \frac{ \gamma }{ 2 } } ( { q_j }^0 )^{ 2 + \frac{ \gamma }{ 2 } } ( f_{ j + 1 }(p_j') f_{ j + 1 }(q_j') + f_{ j + 1 }(p)f_{ j + 1 }(q) ) \, d \omega \, d q \, d p \nonumber \\ 
& \leq C_A \| g_j^{ - 1 } - g_{ j - 1 }^{ - 1 } \| \iiint \left( \frac{ ( { p_j' }^0 )^{ 4 + \frac{ \gamma }{ 2 } } ( { q_j' }^0 )^{ 3 + \frac{ \gamma }{ 2 } } }{ { p_j }^0 { q_j }^0 } + ( { p_j }^0 )^{ 3 + \frac{ \gamma }{ 2 } } ( { q_j }^0 )^{ 2 + \frac{ \gamma }{ 2 } } \right) f_{ j + 1 }(p)f_{ j + 1 }(q) \, d \omega \, d q \, d p \nonumber \allowdisplaybreaks \\
& \leq C_A \| g_j^{ - 1 } - g_{ j - 1 }^{ - 1 } \| \iint \left( \frac{ ( { n_j }^0 )^{ 7 + \gamma } }{ { p_j }^0 { q_j }^0 } + ( { p_j }^0 )^{ 3 + \frac{ \gamma }{ 2 } } ( { q_j }^0 )^{ 2 + \frac{ \gamma }{ 2 } } \right) f_{ j + 1 }(p)f_{ j + 1 }(q) \, d q \, d p \nonumber \\
& \leq C_A \| g_j^{ - 1 } - g_{ j - 1 }^{ - 1 } \| \iint \left( ( { p_j }^0 )^{ 6 + \gamma } + ( { q_j }^0 )^{ 6 + \gamma } + ( { p_j }^0 )^{ 3 + \frac{ \gamma }{ 2 } } ( { q_j }^0 )^{ 2 + \frac{ \gamma }{ 2 } } \right) f_{ j + 1 }(p)f_{ j + 1 }(q) \, d q \, d p \nonumber \\
& \leq C_A \| g_j^{ - 1 } - g_{ j - 1 }^{ - 1 } \| \left( \| f_{ j + 1 } \|_{ g_j , 6 + \gamma } \| f_{ j + 1 } \|_{ g_j , 0 } + \| f_{ j + 1 } \|_{ g_j , 3 + \frac{ \gamma }{ 2 } } \| f_{ j + 1 } \|_{ g_j , 2 + \frac{ \gamma }{ 2 } } \right) \nonumber \\
& \leq C_A \| g_j^{ - 1 } - g_{ j - 1 }^{ - 1 } \| ,
\end{align}
by the estimate \eqref{uniform_j_t2}. \medskip

\noindent $ \bullet $ For $ K_3 $, we consider the quantity $ f_{ j + 1 } ( p' ) f_{ j + 1 } ( q' ) $ as a function of $ g^{ a b } $. We write
\begin{align}
F ( g^{ a b } ) = f_{ j + 1 } ( p' ) f_{ j + 1 } ( q' ) ,
\end{align}
such that
\begin{align}
f_{ j + 1 }(p_j') f_{ j + 1 }(q_j') - f_{ j + 1 }(p_{ j - 1 }' )f_{ j + 1 }(q_{ j - 1 }' ) & = F ( { g_{ j } }^{ a b } ) - F ( { g_{ j - 1 } }^{ a b } ) \nonumber \\
& = \int_0^1 \frac{ d ( F ( { g_{ j_\lambda } }^{ a b } ) ) }{ d \lambda } d \lambda ,
\end{align}
where $ { g_{ j_\lambda } }^{ a b } $ is given in Lemma \ref{lem F_alpha}. By the chain rule, we obtain
\begin{align}
& | f_{ j + 1 }(p_j') f_{ j + 1 }(q_j') - f_{ j + 1 }(p_{ j - 1 }' )f_{ j + 1 }(q_{ j - 1 }' ) | \nonumber \\
& \leq C | { g_j }^{ k l } - { g_{ j - 1 } }^{ k l } | \int_0^1 \left| \frac{ \partial f_{ j + 1 } }{ \partial p } ( p_{ j_\lambda }' ) \right| \left| \frac{ \partial p' }{ \partial g^{ k l } } ( { g_{ j_\lambda } }^{ a b } ) \right| | f_{ j + 1 } ( q_{ j_\lambda }' ) | + | f_{ j + 1 } ( p_{ j_\lambda }' ) | \left| \frac{ \partial f_{ j + 1 } }{ \partial p } ( q_{ j_\lambda }' ) \right| \left| \frac{ \partial q' }{ \partial g^{ k l } } ( { g_{ j_\lambda } }^{ a b } ) \right| d \lambda \nonumber \\
& \leq C_A \| g_j^{ - 1 } - g_{ j - 1 }^{ - 1 } \| \int_0^1 \left( \left| \frac{ \partial f_{ j + 1 } }{ \partial p } ( p_{ j_\lambda }' ) \right| | f_{ j + 1 } ( q_{ j_\lambda }' ) | + | f_{ j + 1 } ( p_{ j_\lambda }' ) | \left| \frac{ \partial f_{ j + 1 } }{ \partial p } ( q_{ j_\lambda }' ) \right| \right) ( { p_{ j_\lambda } }^0 { q_{ j_\lambda } }^0 )^{ 2 } h_{ j_\lambda } { n_{ j_\lambda } }^0 d \lambda ,
\end{align}
where we used Lemma \ref{lem p'_dg}. Then, $ K_3 $ can be estimated as follows:
\begin{align}
K_3 & = ( \det g_{ j - 1 }^{ - 1 } )^{\frac{1}{2}} \iiint \frac{ h_{ j - 1 }^{1+\gamma } \sqrt{s_{ j - 1 }}}{{p_{ j - 1 }}^0 {q_{ j - 1 }}^0} | f_{ j + 1 }(p_j') f_{ j + 1 }(q_j') - f_{ j + 1 }(p_{ j - 1 }' )f_{ j + 1 }(q_{ j - 1 }' ) | { p_{ j - 1 } }^0 d\omega \, dq \, d p \nonumber \\
& \leq C_A \| g_j^{ - 1 } - g_{ j - 1 }^{ - 1 } \| \iiint \int_0^1 \frac{ h_{ j - 1 }^{1+\gamma } \sqrt{s_{ j - 1 }}}{{p_{ j - 1 }}^0 {q_{ j - 1 }}^0} \nonumber \\
& \qquad \times \left( \left| \frac{ \partial f_{ j + 1 } }{ \partial p } ( p_{ j_\lambda }' ) \right| | f_{ j + 1 } ( q_{ j_\lambda }' ) | + | f_{ j + 1 } ( p_{ j_\lambda }' ) | \left| \frac{ \partial f_{ j + 1 } }{ \partial p } ( q_{ j_\lambda }' ) \right| \right) ( { p_{ j_\lambda } }^0 { q_{ j_\lambda } }^0 )^{ 2 } h_{ j_\lambda } { n_{ j_\lambda } }^0 { p_{ j - 1 } }^0 d \lambda \, d\omega \, dq \, d p \nonumber \\
& \leq C_A \| g_j^{ - 1 } - g_{ j - 1 }^{ - 1 } \| \int_0^1 \iiint ( { p_{ j_\lambda } }^0 )^{ \frac{ \gamma }{ 2 } + 3 } ( { q_{ j_\lambda } }^0 )^{ \frac{ \gamma }{ 2 } + 2 } h_{ j_\lambda } { n_{ j_\lambda } }^0 \nonumber \\
& \qquad \times \left( \left| \frac{ \partial f_{ j + 1 } }{ \partial p } ( p_{ j_\lambda }' ) \right| | f_{ j + 1 } ( q_{ j_\lambda }' ) | + | f_{ j + 1 } ( p_{ j_\lambda }' ) | \left| \frac{ \partial f_{ j + 1 } }{ \partial p } ( q_{ j_\lambda }' ) \right| \right) d\omega \, dq \, d p \, d \lambda \nonumber \\
& \leq C_A \| g_j^{ - 1 } - g_{ j - 1 }^{ - 1 } \| \iiiint \frac{ ( { p_{ j_\lambda }' }^0 )^{ \frac{ \gamma }{ 2 } + 4 } ( { q_{ j_\lambda }' }^0 )^{ \frac{ \gamma }{ 2 } + 3 } }{ { p_{ j_\lambda } }^0 { q_{ j_\lambda } }^0 } h_{ j_\lambda } { n_{ j_\lambda } }^0 \nonumber \\
& \qquad \times \left( \left| \frac{ \partial f_{ j + 1 } }{ \partial p } ( p ) \right| | f_{ j + 1 } ( q ) | + | f_{ j + 1 } ( p ) | \left| \frac{ \partial f_{ j + 1 } }{ \partial p } ( q ) \right| \right) d\omega \, dq \, d p \, d \lambda ,
\end{align}
where we used the change of variables \eqref{dqdp}. We proceed the estimate as follows:
\begin{align}
K_3 & \leq C_A \| g_j^{ - 1 } - g_{ j - 1 }^{ - 1 } \| \iiint \frac{ ( { n_{ j_\lambda } }^0 )^{ \gamma + 8 } h_{ j_\lambda } }{ { p_{ j_\lambda } }^0 { q_{ j_\lambda } }^0 } \nonumber \\
& \qquad \times \left( \left| \frac{ \partial f_{ j + 1 } }{ \partial p } ( p ) \right| | f_{ j + 1 } ( q ) | + | f_{ j + 1 } ( p ) | \left| \frac{ \partial f_{ j + 1 } }{ \partial p } ( q ) \right| \right) dq \, d p \, d \lambda \nonumber \\
& \leq C_A \| g_j^{ - 1 } - g_{ j - 1 }^{ - 1 } \| \iiint \frac{ ( { n_{ j_\lambda } }^0 )^{ \gamma + 8 } h_{ j_\lambda } }{ { p_{ j_\lambda } }^0 { q_{ j_\lambda } }^0 } \left| \frac{ \partial f_{ j + 1 } }{ \partial p } ( p ) \right| | f_{ j + 1 } ( q ) | \, dq \, d p \, d \lambda \nonumber \\
& \leq C_A \| g_j^{ - 1 } - g_{ j - 1 }^{ - 1 } \| \iiint \frac{ ( { p_{ j_\lambda } }^0 )^{ \gamma + 8 } + ( { q_{ j_\lambda } }^0 )^{ \gamma + 8 } }{ \sqrt{ { p_{ j_\lambda } }^0 { q_{ j_\lambda } }^0 } } \left| \frac{ \partial f_{ j + 1 } }{ \partial p } ( p ) \right| | f_{ j + 1 } ( q ) | \, dq \, d p \, d \lambda \nonumber \\
& \leq C_A \| g_j^{ - 1 } - g_{ j - 1 }^{ - 1 } \| \int_0^1 \left( \left\| \frac{ \partial f_{ j + 1 } }{ \partial p } \right\|_{ g_{ j_\lambda } , \gamma + \frac{ 15 }{ 2 } } \| f_{ j + 1 } \|_{ g_{ j_\lambda } , 0 } + \left\| \frac{ \partial f_{ j + 1 } }{ \partial p } \right\|_{ g_{ j_\lambda } , 0 } \| f_{ j + 1 } \|_{ g_{ j_\lambda } , \gamma + \frac{ 15 }{ 2 } } \right) d \lambda \nonumber \\
& \leq C_A \| g_j^{ - 1 } - g_{ j - 1 }^{ - 1 } \| \left( \left\| \frac{ \partial f_{ j + 1 } }{ \partial p } \right\|_{ g_{ j } , \gamma + \frac{ 15 }{ 2 } } \| f_{ j + 1 } \|_{ g_j , 0 } + \left\| \frac{ \partial f_{ j + 1 } }{ \partial p } \right\|_{ g_j , 0 } \| f_{ j + 1 } \|_{ g_{ j } , \gamma + \frac{ 15 }{ 2 } } \right) \nonumber \\
& \leq C_A \| g_j^{ - 1 } - g_{ j - 1 }^{ - 1 } \| ,
\end{align}
since $ r > \gamma + 15 / 2 $. \medskip

\noindent $ \bullet $ For $ K_4 $, we apply Lemma \ref{lem symmetry} to obtain the following estimate:
\begin{align}
K_4 & = \frac{ ( \det g_{ j - 1 }^{ - 1 } )^{\frac{1}{2}} }{ 2 } \iiint \frac{ h_{ j - 1 }^{1+\gamma } \sqrt{s_{ j - 1 }}}{{p_{ j - 1 }}^0 {q_{ j - 1 }}^0} \bigg( ( f_{ j + 1 } + f_{ j } ) ( p_{ j - 1 }' ) | f_{ j + 1 } - f_{ j } | ( q_{ j - 1 }' ) + | f_{ j + 1 } - f_{ j } | ( p_{ j - 1 }' ) ( f_{ j + 1 } + f_{ j } ) ( q_{ j - 1 }' ) \nonumber \\
& \qquad \qquad \qquad \qquad \qquad + ( f_{ j + 1 } + f_{ j } ) ( p ) | f_{ j + 1 } - f_{ j } | ( q ) - | f_{ j + 1 } - f_{ j } | ( p ) ( f_{ j + 1 } + f_{ j } ) ( q ) \bigg) { p_{ j - 1 } }^0 d \omega \, d q \, d p \nonumber \\
& = \frac{ ( \det g_{ j - 1 }^{ - 1 } )^{\frac{1}{2}} }{ 2 } \iiint \frac{ h_{ j - 1 }^{1+\gamma } \sqrt{s_{ j - 1 }}}{{p_{ j - 1 }}^0 {q_{ j - 1 }}^0} | f_{ j + 1 } - f_{ j } | ( p ) ( f_{ j + 1 } + f_{ j } ) ( q ) \nonumber \\
& \qquad \qquad \qquad \qquad \qquad \times \Big( { p_{ j - 1 }' }^0 + { q_{ j - 1 }' }^0 + { q_{ j - 1 } }^0 - { p_{ j - 1 } }^0 \Big) d \omega \, d q \, d p \nonumber \\
& \leq C_A \iint ( {p_{ j - 1 }}^0 )^{ \frac{ \gamma }{ 2 } } ( {q_{ j - 1 }}^0 )^{ \frac{ \gamma }{ 2 } + 1 } | f_{ j + 1 } - f_{ j } | ( p ) ( f_{ j + 1 } + f_{ j } ) ( q ) \, d q \, d p \nonumber \\
& \leq C_A \| f_{ j + 1 } - f_{ j } \|_{ g_{ j - 1 } , \frac{ \gamma }{ 2 } } \left( \| f_{ j + 1 } \|_{ g_{ j - 1 } , \frac{ \gamma }{ 2 } + 1 } + \| f_{ j } \|_{ g_{ j - 1 } , \frac{ \gamma }{ 2 } + 1 } \right) \nonumber \\
& \leq C_A \| f_{ j + 1 } - f_{ j } \|_{ g_{ j - 1 } , 1 } ,
\end{align}
since $ 0 \leq \gamma < 1 $. \medskip

\noindent Now, we combine the above estimates for $ K_i $, $ i = 0 , \dots , 4 $, to obtain
\begin{align}
\frac{ d }{ d t } \| f_{ j + 1 } - f_j \|_{ g_{ j - 1 } , 1 } & \leq C_A \left( \| f_{ j + 1 } - f_j \|_{ g_{ j - 1 } , 1 } + \| g_j^{ - 1 } - g_{ j - 1 }^{ - 1 } \| \right) . \label{f difference}
\end{align}

Next, we need to derive differential inequalities for $ { g_{ j + 1 } }^{ a b } - { g_j }^{ a b } $ and $ { k_{ j + 1 } }_{ a b } - { k_j }_{ a b } $, which can be easily obtained as follows:
\begin{align}
\frac{ d }{ d t } \| g_{ j + 1 }^{ - 1 } - g_j^{ - 1 } \| & \leq C_A ( \| g_j^{ - 1 } - g_{ j - 1 }^{ - 1 } \| + \| k_j - k_{ j - 1 } \| ) , \label{g difference} \\
\frac{ d }{ d t } \| k_{ j + 1 } - k_j \| & \leq C_A ( \| g_j^{ - 1 } - g_{ j - 1 }^{ - 1 } \| + \| k_j - k_{ j - 1 } \| + \| f_{ j + 1 } - f_j \|_{ \langle 1 \rangle } ) . \label{k difference}
\end{align}
The above inequalities can be derived by using \eqref{iter g}--\eqref{iter k}. For instance, we can estimate the quantity $ { S_{ j + 1 } }_{ a b } - { S_{ j } }_{ a b } $ as follows:
\begin{align}
| { S_{ j + 1 } }_{ a b } - { S_{ j } }_{ a b } | & \leq | (\det g_j^{ - 1 } )^{\frac{1}{2}} - (\det g_{ j -1 }^{ - 1 } )^{\frac{1}{2}} | \int f_{j + 1 }(p) \frac{ | p_a p_b | }{ {p_{ j }}^0} \, dp \nonumber \\
& \quad + (\det g_{ j - 1 }^{ - 1 } )^{\frac{1}{2}} \int | f_{j+1}(p) - f_{j}(p) | \frac{ | p_a p_b | }{ {p_{ j }}^0} \, dp \nonumber \\
& \quad + (\det g_{ j - 1 }^{ - 1 } )^{\frac{1}{2}} \int f_{j}(p) | p_a p_b | \left| \frac{ 1 }{ {p_j}^0} - \frac{ 1 }{ {p_{ j - 1 }}^0} \right| dp \nonumber \\
& \leq C_A \left( \| g_j^{ - 1 } - g_{ j - 1 }^{ - 1 } \| + \| f_{ j + 1 } - f_j \|_{ \langle 1 \rangle } \right) ,
\end{align}
where we used \eqref{det difference} and \eqref{1/p difference}. Now, we obtain from the estimates \eqref{f difference}--\eqref{k difference} the following local existence result:

\begin{prop} \label{prop EB}
Let $ g_0^{ - 1 } $, $ k_0 $ and $ f_0 $ be initial data of the Einstein--Boltzmann system such that $ f_0 $ is non-negative and $ f_0 , \partial_p f_0 \in L^1_{ g_0 , r } ( \bbr^3 ) $ with $ r > \gamma + 15 / 2 $. Then, there exists an interval $ [ t_0 , T ] $ such that the Einstein--Boltzmann system has a unique solution $ g^{ - 1 } \in C^1 ( [ t_0 , T ] ; S_3^+ ( \bbr ) )$, $ k \in C^1 ( [ t_0 , T ] ; S_3 ( \bbr ) ) $ and $ f \in C^1 ( [ t_0 , T ] ; L^1_r ( \bbr^3 ) ) $. Let $ [ t_0 , T_{\max} ) $ denote the maximal time interval of existence. If $ T_{\max} < \infty $, then we have
\begin{align}
\limsup_{ t \to T_{\max} } \left( \| g^{ - 1 } ( t ) \| + \| k ( t ) \| + \frac{ 1 }{ \det g^{ - 1 } ( t ) } + \| f ( t ) \|_{ g , r } \right) = \infty .
\end{align}
\end{prop}
\begin{proof}
From the estimates \eqref{f difference}--\eqref{k difference}, we obtain an interval $ [ t_0 , T ] $, on which the sequences $ g_j^{ - 1 } $, $ k_j $ and $ f_j $ converge, so that we obtain local existence. For the distribution function, we first obtain $ f ( t ) \in L^1_{ g , 1 } ( \bbr^3 ) $ for $ t \in [ t_0 , T ] $ and then follow the argument in the proof of Lemma \ref{lem uniform} to conclude that $ f ( t ) \in L^1_{ g , r } ( \bbr^3 ) $ for $ t \in [ t_0 , T ] $. For the continuation criterion, we suppose that $ T_{\max} < \infty $ and the quantities $ \| g^{ - 1 } \| $, $ \| k \| $, $ 1 / \det g^{ - 1 } $ and $ \| f \|_{ g , r } $ remain bounded on $ [ t_0 , T_{\max} ) $. Then, the boundedness of these quantities at $ t = T_{\max} $ allows us to apply the local existence result with data at $ t = T_{\max} $. This contradicts the maximality of $ T_{\max} $ and completes the proof of the proposition.
\end{proof}

\section{Global existence and isotropization} \label{sec G}
In this section, we will show that the Einstein--Boltzmann system has global solutions. The global solutions will be obtained by using a bootstrap argument. We will assume that the normalized shear variable $ F $ and the modified trace $ \pi $ are initially small and will show that they decay at certain rates, which leads to global existence and isotropization. Such a bootstrap argument was first introduced for the Einstein--Vlasov system in \cite{EN}, where the bootstrap assumptions were imposed on $ F $ and the momentum support of $ f $. The argument was extended to the Einstein--Boltzmann system in \cite{LN}, and the bootstrap assumptions were imposed on $ F $ and the pointwise bound on $ f $. In this section, we will apply the bootstrap argument to the Einstein--Boltzmann system, but the bootstrap assumptions will be imposed on $ F $ and the modified trace $ \pi $. This will enable us to obtain global existence and isotropization for solutions of the Einstein-Boltzmann system with the scattering kernels \eqref{scattering} considered here.

In the bootstrap argument, we need to obtain an appropriate decay estimate for $ \tr S $. In the FLRW case, we need to show that $ \tr S $ decays at the rate of $ R^{ - 5 } $. The main idea is to replace $ \tr S $ with the modified trace $ \pi $ and notice that
\begin{align}
\tr S \leq \pi = R^{ - 3 } ( m_2 - m_0 ) .
\end{align}
Then, the desired decay rate will be obtained by estimating the difference $ m_2 - m_0 $. Below, we will show that the difference $ m_2 - m_0 $ decays as $ R^{ - 2 } $ in the FLRW case, and slightly slower than $ R^{ - 2 } $ in the Bianchi I case.

In Section \ref{sec moment FLRW}, we will consider the FLRW case and will obtain appropriate decay rates for matter terms in Proposition \ref{prop FLRW}. In Section \ref{sec moment Bianchi}, we will consider the Bianchi I case. The argument of Section \ref{sec moment FLRW} will be applied, but we will assume that initial data are small so that a bootstrap argument can be applied. Our main theorem will be proved in this part.

\subsection{Moment estimates in FLRW} \label{sec moment FLRW}
In this part, we consider the FLRW case. We assume that the metric is given by $g_{ab}=R^2 \delta_{ab}$, and the scale factor $ R $ is increasing and satisfies $R \sim t^{\frac23}$. In this case, the Boltzmann equation is written as
\begin{align}
\frac{ \partial f }{ \partial t } = R^{ - 3 } \iint \frac{ h^{ 1 + \gamma } \sqrt{ s } }{ p^0 q^0 } ( f ( p' ) f ( q' ) - f ( p ) f ( q ) ) \, d \omega \, d q , \label{BoltzmannFLRW}
\end{align}
and the particle energy is given by
\begin{align}
p^0 = \sqrt{ 1 + R^{ - 2 } | p |^2 } .
\end{align}
The matter terms reduce to
\begin{align}
\rho & : = ( \det g )^{ - \frac12 } \int_{ \bbr^3 } p^0 f \, d p = R^{-3} \int_{\mathbb{R}^3} p^0 f \, dp , \\
\tr S & : = ( \det g )^{ - \frac12 } \int_{ \bbr^3 } \frac{ g^{ a b } p_a p_b }{ p^0 } f \, d p = R^{-5} \int_{\mathbb{R}^3} \frac{ \vert p \vert^2}{ p^0} f ( p ) \, dp , \\
\pi & : = ( \det g )^{ - \frac12 } \int_{ \bbr^3 } g^{ a b } p_a p_b f \, d p = R^{-5} \int_{\mathbb{R}^3} \vert p \vert^2 f ( p ) \, dp ,
\end{align}
and we define
\begin{align}
\bar{ \pi } & : = \int_{ \bbr^3 } g^{ a b } p_a p_b f \, d p = R^{-2} \int_{\mathbb{R}^3} \vert p \vert^2 f ( p ) \, dp ,
\end{align}
which we will call the scaled modified trace. The modified trace $ \pi $ will be used to estimate $ \tr S $, since we have
\begin{align}
\tr S \leq \pi .
\end{align}
Now, we define
\begin{align}
m_k & : = \int_{\mathbb{R}^3}  (p^0)^k f \, dp ,\\
d_k & : = m_{ k + 1 } - m_k ,
\end{align}
for $ k \geq 0 $. Note that
\begin{align}
\bar{ \pi } = m_2 - m_0 = d_1 + d_0 .
\end{align}
Below, we will show that $ m_k $ is bounded, $ d_k $ decays as $ R^{ - 1 } $ and $ \bar{ \pi } $ decays as $ R^{ - 2 } $, so that $ \pi $ and $ \tr S $ decay at the rate of $ R^{ - 5 } $. \medskip

\noindent $ \bullet $ Let us first consider the estimate of $ m_k $. For $ k = 1 $, we obtain
\begin{align}
\frac{d m_1 }{dt} &= - \frac{\dot{R}}{R} \int_{\mathbb{R}^3} \frac{ R^{-2} |p|^2}{p^0} f \, dp \leq 0 ,
\end{align}
since $ R $ is increasing. Thus, we obtain
\begin{align}
m_1 ( t ) \leq m_1 ( t_0 ) . \label{est M_1}
\end{align}
Next, we consider the case $ k = \frac32 $. We obtain
\begin{align}
\frac{d m_{ \frac32 } }{dt}  &= - \frac{ 3 \dot{R}}{ 2 R} \int \frac{ R^{-2}|p|^2 }{(p^0)^{\frac12}} f \, dp + R^{ - 3 } \iiint \frac{ h^{ 1 + \gamma } \sqrt{ s } }{ p^0 q^0 } ( f ( p' ) f ( q' ) - f ( p ) f ( q ) ) (p^0)^{\frac{3}{2}} d \omega \, d q  \,dp \nonumber \\
&\leq \frac{R^{-3}}{2} \iiint \frac{h^{1+\gamma } \sqrt{s}}{p^0 q^0} f(p)f(q) ( (p'^0)^{\frac{3}{2}} + (q'^0)^{\frac{3}{2}} - (p^0)^{\frac{3}{2}} -(q^0)^{\frac{3}{2}} ) \, d\omega \,dq \, dp \nonumber \\
&\leq C R^{-3} \iint \frac{h^{1+ \gamma } \sqrt{s}}{p^0 q^0} f(p)f(q) ( (p^0)^{\frac{1}{2}}q^0 + p^0(q^0)^{\frac{1}{2}} ) \, dq \, dp \nonumber \\
&\leq C R^{-3} \Vert f \Vert_{\frac{1+ \gamma }{2}} \Vert f \Vert_{1+\frac{ \gamma }{2}} \nonumber \\
&\leq C R^{-3} m_{\frac{3}{2}},
\end{align}
where we used Lemma \ref{lem Povzner} and the estimate \eqref{est M_1} for $ k = 1 $ with $ 0 \leq \gamma < 1 $. By the Gr{\"o}nwall inequality, we obtain
\begin{align}
m_{\frac{3}{2}} ( t ) \leq m_{ \frac32 } ( t_0 ) \exp \left( C \int^t_{ t_0 } R^{-3} ( s ) \, ds \right) \leq C m_{\frac32} ( t_0 ) , \label{est M_3/2}
\end{align}
since $ R\sim t^{\frac23} $. Now, we compute for $ m_k $ with $ k \geq \frac32 $. In a similar calculation, we obtain
\begin{align}
\frac{d m_k }{dt} & = - \frac{ k \dot{ R } }{ R } \int ( p^0 )^{ k - 2 } R^{ - 2 } | p |^{ - 2 } f \, d p + R^{ - 3 } \iiint \frac{ h^{ 1 + \gamma } \sqrt{ s } }{ p^0 q^0 } ( f ( p' ) f ( q' ) - f ( p ) f ( q ) ) (p^0)^k d \omega \, d q  \,dp \nonumber \\
& \leq \frac{R^{-3}}{2} \iiint \frac{h^{1+\gamma } \sqrt{s}}{p^0 q^0} f(p)f(q) ( (p'^0)^k + (q'^0)^k - (p^0)^k -(q^0)^k) \, d\omega \,dq \,dp \nonumber \\
&\leq C R^{-3} \iint \frac{h^{1+\gamma } \sqrt{s}}{p^0 q^0} f(p)f(q)  ( (p^0)^{k-1}q^0 + p^0(q^0)^{k-1})\, dq \,dp \nonumber \\
&\leq C R^{-3} \Vert f\Vert_{k-1+\frac{ \gamma }{2}} \Vert f \Vert_{1+\frac{ \gamma }{2}} \nonumber \\
&\leq C R^{-3} m_k,
\end{align}
where we used \eqref{est M_3/2} with $ 0 \leq \gamma < 1 $. We now obtain
\begin{align}
m_k ( t ) \leq C m_{ k } ( t_0 ) , \label{est M_k}
\end{align}
by the Gr{\"o}nwall inequality, which holds for all $ k \geq 0 $. \medskip

\noindent $ \bullet $ Let us consider the quantity $ d_j $. By a direct calculation, we obtain
\begin{align}
\frac{d d_j }{dt} & = \frac{d m_{ j + 1 } }{dt} - \frac{d m_j }{dt} \nonumber \\
&= - \frac{\dot{R}}{R} \int ( ( j + 1 ) (p^0)^{ j- 1 } - j (p^0)^{ j - 2 }) R^{-2}|p|^2 f \, dp \nonumber \\
& \quad + R^{ - 3 } \iiint \frac{ h^{ 1 + \gamma } \sqrt{ s } }{ p^0 q^0 } ( f ( p' ) f ( q' ) - f ( p ) f ( q ) ) ( ( p^0 )^{ j + 1 } - (p^0)^j ) \, d \omega \, d q  \,dp \nonumber \\
&= : I + J .
\end{align}
For $ I $, we note that
\begin{align}
& ( ( j + 1 ) (p^0)^{ j - 1 } - j (p^0)^{ j - 2 }) R^{-2}|p|^2 \nonumber \\
& = (p^0)^{ j - 2 }( ( j + 1 ) p^0 - j ) ((p^0)^2-1) \nonumber \\
& = ( j + 1 ) ((p^0)^{ j + 1 } -(p^0)^j ) + ((p^0)^j -(p^0)^{j- 1 }) - j ((p^0)^{j- 1 } -(p^0)^{j- 2 }),
\end{align}
so that we obtain
\begin{align}
I &= - \frac{\dot{R}}{R} \int ( j + 1 ) ((p^0)^{ j + 1 } -(p^0)^j ) + ((p^0)^j -(p^0)^{j- 1 }) - j ((p^0)^{j- 1 } -(p^0)^{j- 2 }) f \, dp \nonumber \\
&= -\frac{\dot{R}}{R} ( ( j + 1 ) d_{ j } + d_{j-1} - j d_{j-2} ) .
\end{align}
We observe that $ d_j \geq d_{ j - 1 } \geq \cdots \geq 0 $, since
\begin{align}
d_j = \int ( (p^0)^{ j + 1 } - (p^0)^{j} ) f \, d p \geq \int \frac{(p^0)^{ j + 1 } - (p^0)^{j}}{p^0} f \, d p = d_{j-1}.
\end{align}
Hence, we can estimate $I$ as
\begin{align}
I & \leq -\frac{\dot{R}}{R} ( ( j + 1 ) d_j - j d_{j- 2 } ) \nonumber \\
& \leq -\frac{\dot{R}}{R} ( ( j + 1 ) d_j - j d_{j } ) \nonumber \\
&\leq -\frac{\dot{R}}{R} d_j .
\end{align}
For $J$, we need to assume that $ m_{j + \frac{ \gamma }{2}} ( t_0 ) $ and $ m_{1+\frac{ \gamma }{2}} ( t_0 ) $ are finite. Then, we use the Povzner inequality to estimate as follows:
\begin{align}
J &= R^{ - 3 } \iiint \frac{ h^{ 1 + \gamma } \sqrt{ s } }{ p^0 q^0 } ( f ( p' ) f ( q' ) - f ( p ) f ( q ) ) ( ( p^0 )^{ j + 1 } - (p^0)^j ) \, d \omega \, d q  \,dp \nonumber \\
&= \frac{R^{-3}}{2} \iiint \frac{h^{1+ \gamma } \sqrt{s}}{p^0 q^0} f(p) f(q) ( (p'^0)^{j + 1 } + (q'^0)^{j + 1 } - (p^0)^{j + 1 } - (q^0)^{j + 1 } \nonumber \\
&\qquad \qquad \qquad \qquad \qquad \qquad \qquad - (p'^0)^{j} - (q'^0)^{j} + (p^0)^{j} + (q^0)^{j} ) \, d\omega \,dq \,dp \nonumber \\
&\leq C R^{-3} \iint \frac{h^{1+ \gamma } \sqrt{s}}{p^0 q^0} f(p) f(q) ( (p^0)^{j} q^0 + p^0(q^0)^{j} + (p^0)^{j} + (q^0)^{j} ) \, dq\, dp \nonumber \\
&\leq C R^{-3} \iint \frac{h^{1+ \gamma } \sqrt{s}}{p^0 q^0} f(p) f(q) (p^0)^{j} q^0 dq \,dp \nonumber \\
&\leq C  R^{-3} m_{j + \frac{ \gamma }{2}} m_{1+\frac{ \gamma }{2}} \nonumber \\
&\leq C  R^{-3} ,
\end{align}
where we used \eqref{est M_k}. We combine the above estimates to obtain
\begin{align}
\frac{d d_j }{dt} \leq - \frac{\dot{R}}{R} d_j+  C  R^{-3}.
\end{align}
Multiplying the above by $ R $, we obtain
\begin{align}
d_j &\leq R^{-1} \left( R ( t_0 ) d_j ( t_0 ) + C \int_{ t_0 }^t R^{-2} ( s ) \, ds \right) \nonumber \\
&\leq C R^{-1} , \label{est D_k}
\end{align}
which holds for all $ j \geq 0 $, provided that $ m_{j + \frac{ \gamma }{2}} ( t_0 ) $, $ m_{1+\frac{ \gamma }{2}} ( t_0 ) $ and $ d_j ( t_0 ) $ are finite, equivalently $ m_{ j + 1 } ( t_0 ) $ and $ m_{ 1 + \frac{ \gamma }{ 2 } } $ are finite. \medskip

\noindent $ \bullet $ Finally, we consider the estimate of $ \bar{ \pi } $. In this case, we need to assume that $ m_{ 2 + \frac{ \gamma }{ 2 } } ( t_0 ) $ is finite, so that we can use \eqref{est D_k} for $ j = 1 + \frac{ \gamma }{ 2 } $. Recall that in the FLRW case,
\begin{align}
\bar{ \pi } = R^{ - 2 } \int_{ \bbr^3 } | p |^2 f ( p ) \, d p .
\end{align}
By a direct calculation, we obtain
\begin{align}
\frac{d \bar{ \pi } }{dt}&= - \frac{ 2 \dot{R}}{R} \int R^{-2}|p|^2 f \, dp \nonumber \\
& \quad + R^{ - 3 } \iiint \frac{ h^{ 1 + \gamma } \sqrt{ s } }{ p^0 q^0 } ( f ( p' ) f ( q' ) - f ( p ) f ( q ) ) ( ( p^0 )^{ 2 } - 1 ) \, d \omega \, d q  \,dp \nonumber \\
& = - \frac{ 2 \dot{R}}{R} \int ( (p^0)^2-1) f \, dp + R^{-3} \iiint \frac{ h^{1+ \gamma }\sqrt{s}}{p^0 q^0} f(p)f(q) ( (p'^0)^2 - (p^0)^2 ) \, d\omega \, dq \, dp .
\end{align}
Note that
\begin{align}
(p'^0)^2 - (p^0)^2 &\leq (p^0 + q^0 -1)^2 - (p^0)^2 \nonumber \\
&=p^0(q^0-1) + q^0(q^0-1) + (p^0-1)(q^0-1),
\end{align}
where we used the energy conservation \eqref{conservation} with $ q'^0 \geq 1$. Hence, we obtain
\begin{align}
& R^{-3} \iiint \frac{ h^{1+ \gamma }\sqrt{s}}{p^0 q^0} f(p)f(q) ( (p'^0)^2 - (p^0)^2 ) \, d\omega \, dq \, dp \nonumber \\
&\leq R^{-3} \iiint \frac{ h^{1+ \gamma }\sqrt{s}}{p^0 q^0} f(p)f(q) ( p^0(q^0-1) + q^0(q^0-1) + (p^0-1)(q^0-1) ) \, d\omega \, dq \, dp \nonumber \\ 
&\leq C R^{-3} \left( m_{ 1 + \frac{ \gamma }{2}} d_{\frac{ \gamma }{2}} + m_{\frac{ \gamma }{2}} d_{ 1 + \frac{ \gamma }{2}} + ( d_{\frac{ \gamma }{2}} )^2   \right) \nonumber \\
&\leq C R^{-4} ,
\end{align}
where we used \eqref{est D_k}. We obtain the following differential inequality:
\begin{align}
\frac{d \bar{ \pi } }{dt} \leq - \frac{ 2 \dot{R}}{R} \bar{ \pi } + C R^{-4}.
\end{align}
Multiplying the above by $ R^2 $, we finally obtain
\begin{align}
\bar{ \pi } &\leq R^{-2} \left( R^2 ( t_0 ) \bar{ \pi } ( t_0 ) + C \int_{ t_0 }^t R^{-2} ( s ) \, ds \right) \nonumber \\
&\leq C R^{-2} , \label{est Pi}
\end{align}
provided that $ m_{ 2 + \frac{ \gamma }{ 2 } } ( t_0 ) $ and $ \bar{ \pi } ( t_0 ) $ are finite, equivalently $ m_{ 2 + \frac{ \gamma }{ 2 } } ( t_0 ) $ is finite, since $ \bar{ \pi } \leq m_2 $. Consequently, we obtain the following result:

\begin{prop} \label{prop FLRW}
Let $ f $ be a solution of the Boltzmann equation \eqref{BoltzmannFLRW} in an FLRW background with initial datum $ f_0 $ such that $ m_{ 2 + \frac{ \gamma }{ 2 } } ( t_0 ) $ is finite. Then, we have the following estimates:
\begin{align}
\rho & \leq C t^{ - 2 } , \\
\pi & \leq C t^{ - \frac{ 10 }{ 3 } } , \\
\tr S & \leq C t^{ - \frac{ 10 }{ 3 } } , \\
\frac{ \tr S }{ \rho } & \leq C t^{ - \frac43 } .
\end{align}
\end{prop}
\begin{proof}
The estimates \eqref{est M_k} shows that $ m_1 $ is bounded. Since $ ( \det g )^{ - \frac12 } = R^{ - 3 } $ and $ R \sim t^{ \frac23 } $, we obtain the estimate for $ \rho $. The estimate for $ \pi $ is given by $ \pi = R^{ - 3 } \bar{ \pi } $ with \eqref{est Pi}. The estimate for $ \tr S $ is the same as the one for $ \pi $, since $ \tr S \leq \pi $. For the last estimate, we notice that $ m_1 \geq m_0 $ and that $ m_0 $ is a conserved quantity. Hence, we have
\begin{align}
\rho = R^{ - 3 } m_1 \geq R^{ - 3 } m_0 = R^{ - 3 } m_0 ( t_0 ) .
\end{align}
Since $ \tr S \leq C R^{ - 3 } $ and $ R \sim t^{ \frac23 } $, we obtain the last result.
\end{proof}

\subsection{Global existence and isotropization in the Bianchi I case} \label{sec moment Bianchi}
In this part, we prove Theorem \ref{thm}. We obtain global existence and isotropization for the Einstein--Boltzmann system in the Bianchi I case. In Section \ref{sec basic_global}, we collect some basic estimates for the normalized shear variable $ F $ and the Hubble variable $ H $. Global existence will be obtained by a bootstrap argument. The bootstrap assumptions will be made in Section \ref{sec boot_global}. The assumptions will be improved in the following Sections \ref{sec H_global}--\ref{sec distribution_global}. The argument in Section \ref{sec moment FLRW} will be used in Section \ref{sec distribution_global}, and the proof of Theorem \ref{thm} will be given in Section \ref{sec proof}.

\subsubsection{Basic estimates for $ F $ and $ H $} \label{sec basic_global}
We recall that the shear parameter $ \sigma_{ a b } $ is given by
\begin{align}
k_{ a b } = H g_{ a b } + \sigma_{ a b } ,
\end{align}
with the Hubble variable defined by
\begin{align}
H = \frac13 \tr k .
\end{align}
We define the normalized shear variable $ F $ as
\begin{align}
F = \frac{ \sigma^{ a b } \sigma_{ a b } }{ H^2 } .
\end{align}
Then, the constraint equation \eqref{Einstein3} can be written as
\begin{align}
6 - F = \frac{ 2 \rho }{ H^2 } . \label{Einstein3'}
\end{align}
We now obtain the evolution equations for $ H $ and $ H^{ - 1 } $ as follows:
\begin{align}
\frac{ d H }{ d t } = - 3 H^2 + \frac12 \rho - \frac16 \tr S , \\
\frac{ d }{ d t } \left( \frac{ 1 }{ H } \right) = \frac32 + \frac14 F + \frac{ \tr S }{ 6 H^2 } .
\end{align}
Since we have
\begin{align}
\frac14 F + \frac{ \tr S }{ 6 H^2 } \leq \frac14 F + \frac{ \rho }{ 6 H^2 } \leq \frac32 ,
\end{align}
by \eqref{Einstein3'}, we obtain
\begin{align}
\frac32 \leq \frac{ d }{ d t } \left( \frac{ 1 }{ H } \right) \leq 3 .
\end{align}
The Einstein--Boltzmann system is invariant under time translations, i.e., it does not depend explicitly on $ t $. Hence, without loss of generality, we can choose the origin of the time coordinate as
\begin{align}
t_0 = \frac{ 2 }{ 3 H ( t_0 ) } ,
\end{align}
where $ H ( t_0 ) $ is a number given by the initial data. In the rest of the paper, we will consider initial data at $ t = t_0 > 0 $, so that the initial value of the Hubble variable will satisfy
\begin{align}
H ( t_0 ) = \frac{ 2 }{ 3 t_0 } .
\end{align}
Then, this implies that
\begin{align}
\frac{ 1 }{ 3 t - \frac32 t_0 } \leq H \leq \frac{ 2 }{ 3 t } , \label{basic H}
\end{align}
which shows that $ H $ decays at the rate of $ t^{ - 1 } $. More precisely, we can integrate the above equation for $ H^{ - 1 } $ to obtain
\begin{align}
\frac{ 1 }{ H } & = \frac{ 1 }{ H ( t_0 ) }  + \frac32 ( t - t_0 ) + \int_{ t_0 }^t \left( \frac14 F + \frac{ \tr S }{ 6 H^2 } \right) ( \tau ) \, d \tau \nonumber \\
& = \frac32 t \left( 1 + \frac{ 2 }{ 3 t } \int_{ t_0 }^t \left( \frac14 F + \frac{ \tr S }{ 6 H^2 } \right) ( \tau ) \, d \tau \right) , \label{basic 1/H}
\end{align}
which shows that $ H $ will behave asymptotically as $ ( 2 / 3 ) t^{ - 1 } $ if $ F $ and $ \tr S $ are small. We also need the differential equation for $ F $. By a direct calculation we can derive
\begin{align}
\frac{ d \sigma_{ a b } }{ d t } = 2 \sigma^c_a \sigma_{ c b } - H \sigma_{ a b } + S_{ a b } - \rho g_{ a b } + \frac23 \tr S g_{ a b } ,
\end{align}
so that
\begin{align}
\frac{ d ( \sigma_{ a b } \sigma^{ a b } ) }{ d t } = - 6 H \sigma_{ a b } \sigma^{ a b } + 2 S_{ a b } \sigma^{ a b} .
\end{align}
We finally obtain
\begin{align}
\frac{ d F }{ d t } = - 3 H \left( 1 - \frac16 F - \frac{ \tr S }{ 9 H^2 } \right) F - \frac{ 2 S_{ a b } \sigma^{ a b } }{ H^2 } . \label{basic F}
\end{align}

\subsubsection{Bootstrap assumptions} \label{sec boot_global}
Now, we make the bootstrap assumptions. We note that the normalized shear variable vanishes in the FLRW case, but is not necessarily zero in the Bianchi case. In this paper, we are only interested in the Bianchi case that is not FLRW, so we first assume that
\begin{align}
F ( t_0 ) > 0 .
\end{align}
Then, we assume that $ F $ is initially small and decays at the rate of $ t^{ - 11 / 6 } $ on a finite time interval. We also assume that $ \pi $ is initially small and decays at the rate of $ t^{ - 19 / 6 } $:
\begin{align}
F & < c_F \left( \frac{ t }{ t_0 } \right)^{ - \frac{ 11 }{ 6 } } , \label{boot F} \\
\pi & < c_f \left( \frac{ t }{ t_0 } \right)^{ - \frac{ 19 }{ 6 } } , \label{boot pi}
\end{align}
where $ c_F $ and $ c_f $ are small positive numbers satisfying
\begin{align}
2 F ( t_0 ) < c_F < 4 F ( t_0 ) , \qquad 2 \pi ( t_0 ) < c_f \leq c_F , \qquad m_{ 2 + \frac{ \gamma }{ 2 } } ( t_0 ) < c_f .
\end{align}
We notice from Proposition \ref{prop FLRW} that $ \pi $ decays at the rate of $ t^{ - 10 / 3 } $ in the FLRW case. Below, the decay in \eqref{boot pi} will be improved, but slightly slower than $ t^{ - 10 / 3 } $.

\subsubsection{Improvement of the Hubble variable} \label{sec H_global}
The Hubble variable satisfies \eqref{basic H}, but the lower bound can be improved by using the bootstrap assumptions \eqref{boot F}--\eqref{boot pi}. Recall that $ \tr S \leq \pi $. We obtain from \eqref{basic 1/H},
\begin{align}
\frac{ 1 }{ H } & \leq \frac32 t \left( 1 + \frac{ C }{ t } \int_{ t_0 }^t \left( c_F \tau^{ - \frac{ 11 }{ 6 } } + c_f \tau^{ - \frac{ 7 }{ 6 } } \right) \, d \tau \right) \nonumber \\
& \leq \frac32 t ( 1 + C t^{ - 1 } ( c_F + c_f ) ) .
\end{align}
Hence, we obtain
\begin{align}
H \geq \frac{ 2 }{ 3 t ( 1 + C ( c_F + c_f ) t^{ - 1 } ) } , \label{improve H}
\end{align}
where $ c_F $ and $ c_f $ are small numbers.

\subsubsection{Improvement of the normalized shear variable} \label{sec shear_global}
Now, we improve the assumption \eqref{boot F} on $ F $. We will show that there exists a small $ \eta > 0 $ such that
\begin{align}
F < c_F \left( \frac{ t }{ t_0 } \right)^{ - 2 + \eta } . \label{improve F}
\end{align}
From the equation \eqref{basic F}, we obtain
\begin{align}
\frac{ d F }{ d t } & \leq - 3 H \left( 1 - C c_F t^{ - \frac{ 11 }{ 6 } } - C c_f t^{ - \frac{ 7 }{ 6 } }  \right) F + C \frac{ | S_{ a b } \sigma^{ a b } | }{ H^2 } \nonumber \\
& \leq - 3 H ( 1 - C ( c_F + c_f ) ) F + C \frac{ | S_{ a b } \sigma^{ a b } | }{ H^2 } ,
\end{align}
where we used the assumptions \eqref{boot F}--\eqref{boot pi}. Notice that
\begin{align}
\frac{ | S_{ a b } \sigma^{ a b } | }{ H^2 } \leq \frac{ ( \sigma_{ a b } \sigma^{ a b } )^{ \frac12 } \tr S }{ H^2 } \leq F^{ \frac12 } \frac{ \pi }{ H } \leq C c_F^{ \frac12 } c_f t^{ - \frac{ 37 }{ 12 } } ,
\end{align}
by the assumptions \eqref{boot F}--\eqref{boot pi} with \eqref{basic H}. Since $ c_F $ and $ c_f $ are small numbers, we obtain from \eqref{improve H} that
\begin{align}
\frac{ d F }{ d t } \leq - \frac{ 2 ( 1 - C ( c_F + c_f ) ) }{ t ( 1 + C ( c_F + c_f ) t_0^{ - 1 } ) } F + C c_F^{ \frac12 } c_f t^{ - \frac{ 37 }{ 12 } } ,
\end{align}
and can choose $ \eta > 0 $ such that
\begin{align}
\frac{ d F }{ d t } \leq - ( 2 - \eta ) t^{ - 1 } F + C c_F^{ \frac12 } c_f t^{ - \frac{ 37 }{ 12 } } .
\end{align}
We multiply the above inequality by $ t^{ 2 - \eta } $ to obtain
\begin{align}
\frac{ d ( t^{ 2 - \eta } F ) }{ d t } \leq C c_F^{ \frac12 } c_f t^{ - \frac{ 13 }{ 12 } - \eta } .
\end{align}
This implies that
\begin{align}
t^{ 2 - \eta } F \leq t_0^{ 2 - \eta } F ( t_0 ) + C c_F^{ \frac12 } c_f ,
\end{align}
which leads to
\begin{align}
F \leq ( F ( t_0 ) + C c_F^{ \frac12 } c_f ) \left( \frac{ t }{ t_0 } \right)^{ - 2 + \eta } .
\end{align}
Since $ F ( t_0 ) < \frac12 c_F $, $ c_f \leq c_F $ and $ c_F $ is small, we obtain the desired improvement \eqref{improve F}.

\subsubsection{Optimal estimate of the normalized shear variable} \label{sec optimal_global}
Let us consider the equation \eqref{basic F} again. Since $ F $ and $ \tr S $ are non-negative, we can estimate
\begin{align}
\frac{ d F }{ d t } & = - 3 H \left( 1 - \frac16 F - \frac{ \tr S }{ 9 H^2 } \right) F - \frac{ 2 S_{ a b } \sigma^{ a b } }{ H^2 } \nonumber \\
& \geq - 3 H F - \frac{ 2 | S_{ a b } \sigma^{ a b } | }{ H^2 } \nonumber \\
& \geq - 2 t^{ - 1 } F - C c_F^{ \frac12 } c_f t^{ - \frac{ 37 }{ 12 } } ,
\end{align}
where we used \eqref{basic H} and the assumptions \eqref{boot F}--\eqref{boot pi}. Multiplying the above by $ t^2 $ we obtain
\begin{align}
\frac{ d ( t^2 F ) }{ d t } \geq - C c_F^{ \frac12 } c_f t^{ - \frac{ 13 }{ 12 } } ,
\end{align}
which leads to
\begin{align}
F &\geq ( F ( t_0 ) - C c_F^{ \frac12 } c_f ) \left( \frac{ t }{ t_0 } \right)^{ - 2 } .
\end{align}
We notice that $ c_F^{ \frac12 } c_f \leq C ( F ( t_0 ) )^{ \frac32 } $ and $ F ( t_0 ) $ is also small and strictly positive, we obtain
\begin{align}
F &\geq \frac12 F ( t_0 ) \left( \frac{ t }{ t_0 } \right)^{ - 2 } . \label{boot F1}
\end{align}
Now, we rewrite the equation \eqref{basic F} as follows:
\begin{align}
\frac{ d F }{ d t } & = - 3 H \left( 1 - \frac16 F - \frac{ \tr S }{ 9 H^2 } + \frac{ 2 S_{ a b } \sigma^{ a b } }{ 3 H^3 F } \right) F .
\end{align}
Recall that
\begin{align}
\frac16 F & \leq C c_F t^{ - \frac{ 11 }{ 6 } } , \\
\frac{ \tr S }{ 9 H^2 } & \leq C c_f t^{ - \frac76 } .
\end{align}
We can use \eqref{boot F1} to obtain
\begin{align}
\frac{ | S_{ a b } \sigma^{ a b } | }{ H^3 F } \leq \frac{ C c_F^{ \frac12 } c_f t^{ - \frac{ 1 }{ 12 } } }{ F ( t_0 ) } \leq C \sqrt{ F ( t_0 ) } t^{ - \frac{ 1 }{ 12 } } ,
\end{align}
since $ c_f \leq c_F $ and $ 2 F ( t_0 ) < c_F < 4 F ( t_0 ) $. Consequently, we obtain
\begin{align}
\frac{ d F }{ d t } & \leq - 3 H \left( 1 - C \left( c_F + c_f + \sqrt{ F ( t_0 ) } \right) t^{ - \frac{ 1 }{ 12 } } \right) F \nonumber \\
& \leq - 2 t^{ - 1 } \frac{ 1 }{ 1 + C ( c_F + c_f ) t^{ - 1 } } \left( 1 - C \left( c_F + c_f + \sqrt{ F ( t_0 ) } \right) t^{ - \frac{ 1 }{ 12 } } \right) F .
\end{align}
Now, by the Gr{\"o}nwall inequality, we obtain
\begin{align}
F & \leq F ( t_0 ) \exp \left( - 2 \int_{ t_0 }^t \tau^{ - 1 } \frac{ 1 }{ 1 + C ( c_F + c_f ) \tau^{ - 1 } } \left( 1 - C \left( c_F + c_f + \sqrt{ F ( t_0 ) } \right) \tau^{ - \frac{ 1 }{ 12 } } \right) d \tau \right) \nonumber \\
& \leq F ( t_0 ) \exp \left( - 2 \int_{ t_0 }^t \tau^{ - 1 } ( 1 - C ( c_F + c_f ) \tau^{ - 1 } ) \left( 1 - C \left( c_F + c_f + \sqrt{ F ( t_0 ) } \right) \tau^{ - \frac{ 1 }{ 12 } } \right) d \tau \right) \nonumber \\
& \leq F ( t_0 ) \exp \left( - 2 \int_{ t_0 }^t \tau^{ - 1 } \left( 1 - C ( c_F + c_f ) \tau^{ - 1 } - C \left( c_F + c_f + \sqrt{ F ( t_0 ) } \right) \tau^{ - \frac{ 1 }{ 12 } } \right) d \tau \right) \nonumber \\
& \leq F ( t_0 ) \left( \frac{ t }{ t_0 } \right)^{ - 2 } \exp \left( C \left( c_F + c_f + \sqrt{ F ( t_0 ) } \right) \right) ,
\end{align}
which leads to the optimal estimate:
\begin{align}
F < c_F \left( \frac{ t }{ t_0 } \right)^{ - 2 } , \label{optimal F}
\end{align}
since $ F ( t_0 ) < \frac12 c_F $, and $ c_F $, $ c_f $ and $ F ( t_0 ) $ are small.

\subsubsection{Estimate of the metric} \label{sec metric_global}
Let us write
\begin{align}
g_{ a b } = t^{ \frac43 } \bar{ g }_{ a b } , \qquad g^{ a b } = t^{ - \frac43 } \bar{ g }^{ a b } .
\end{align}
Then, the scaled metric $ \bar{ g }^{ a b } $ satisfies
\begin{align}
\frac{ d \bar{ g }^{ a b } }{ d t } & = 2 \left( \frac{ 2 }{ 3 t } - H \right) \bar{ g }^{ a b } - 2 t^{ \frac43 } \sigma^{ a b } ,
\end{align}
so that we have
\begin{align}
\bar{ g }^{ a b } ( t ) = \bar{ g }^{ a b } ( t_0 ) + \int_{ t_0 }^t 2 \left( \frac{ 2 }{ 3 \tau } - H ( \tau ) \right) \bar{ g }^{ a b } ( \tau ) - 2 \tau^{ \frac43 } \sigma^{ a b } ( \tau ) \, d \tau . \label{boot g}
\end{align}
Since the integrand can be estimated as
\begin{align}
0 \leq \frac{ 2 }{ 3 \tau } - H ( \tau ) \leq \frac{ 2 }{ 3 \tau } \left( 1 - \frac{ 1 }{ 1 + C ( c_F + c_f ) \tau^{ - 1 } } \right) \leq \frac{ C ( c_F + c_f ) }{ \tau^2 } ,
\end{align}
and
\begin{align}
| \tau^{ \frac43 } \sigma^{ a b } ( \tau ) | \leq \tau^{ \frac43 } ( \sigma_{ c d } \sigma^{ c d } )^{ \frac12 } \| g^{ - 1 } ( \tau ) \| \leq H F^{ \frac12 } \| \bar{ g }^{ - 1 } ( \tau ) \| \leq C \sqrt{ F ( t_0 ) } \tau^{ - 2 } \| \bar{ g }^{ - 1 } ( \tau ) \| , \label{est sigma}
\end{align}
we obtain by the Gr{\"o}nwall inequality,
\begin{align}
\| \bar{ g }^{ - 1 } ( t ) \| \leq \| \bar{ g }^{ - 1 } ( t_0 ) \| \exp \left( C ( c_F + c_f + \sqrt{ F ( t_0 ) } ) \int_{ t_0 }^t \tau^{ - 2 } d \tau \right) \leq C \| \bar{ g }^{ - 1 } ( t_0 ) \| . \label{boot g1}
\end{align}
Moreover, we can define a constant matrix $ \mathcal{ G }^{ a b } $ such that
\begin{align}
\mathcal{ G }^{ a b } = \bar{ g }^{ a b } ( t_0 ) + \int_{ t_0 }^\infty 2 \left( \frac{ 2 }{ 3 t } - H ( t ) \right) \bar{ g }^{ a b } ( t ) - 2 t^{ \frac43 } \sigma^{ a b } ( t ) \, d t .
\end{align}
By subtracting \eqref{boot g} from the above, we obtain the following estimate:
\begin{align}
| \mathcal{ G }^{ a b } - \bar{ g }^{ a b } ( t ) | & \leq C ( c_F + c_f + \sqrt{ F ( t_0 ) } ) t^{ - 1 } \nonumber \\
& \leq C c_F^{ \frac12 } t^{ - 1 } , \label{improve g}
\end{align}
since $ 2 F ( t_0 ) < c_F < 4 F ( t_0 ) $, $ c_f \leq c_F $ and $ c_F $ is small.

\subsubsection{Estimate of the determinant} \label{sec det_global}
The determinant can be estimated by using \eqref{ddgdt}. Since we have
\begin{align}
\det g ( t ) = \det g ( t_0 ) \exp \left( 6 \int_{ t_0 }^t H ( \tau ) \, d \tau \right) ,
\end{align}
we apply \eqref{basic H} to obtain
\begin{align}
\det g ( t ) \leq \det g ( t_0 ) \exp \int_{ t_0 }^t \frac{ 4 \, d \tau }{ \tau } = \det g ( t_0 ) \left( \frac{ t }{ t_0 } \right)^4 .
\end{align}
For the lower bound, we apply the improved estimate \eqref{improve H} to obtain
\begin{align}
\det g ( t ) & \geq \det g ( t_0 ) \exp \int_{ t_0 }^t \frac{ 4 }{ \tau } ( 1 - C ( c_F + c_f ) \tau^{ - 1 } ) \, d \tau \nonumber \\
& \geq \det g ( t_0 ) \exp \left( 4 \ln \left( \frac{ t }{ t_0 } \right) - C ( c_F + c_f ) \right) \nonumber \\
& \geq e^{ - C ( c_F + c_f ) } \det g ( t_0 ) \left( \frac{ t }{ t_0 } \right)^4 .
\end{align}
We conclude that the determinant satisfies
\begin{align}
e^{ - C ( c_F + c_f ) } \det g ( t_0 ) \left( \frac{ t }{ t_0 } \right)^4 \leq \det g ( t ) \leq \det g ( t_0 ) \left( \frac{ t }{ t_0 } \right)^4 . \label{improve dg}
\end{align}
Here, $ c_F $ and $ c_f $ are small positive numbers, so that the factor $ e^{ - C ( c_F + c_f ) } $ is slightly less than $ 1 $.

\subsubsection{Estimate of the distribution function} \label{sec distribution_global}
Finally, we improve the bootstrap assumption \eqref{boot pi} on $ \pi $.  We follow the argument of Section \ref{sec moment FLRW}, where we studied the FLRW case, to obtain the improvement in the Bianchi case. We will again use the quantities $ m_k $, $ d_k $, $ \pi $ and $ \bar{ \pi } $. We first recall that
\begin{align}
m_k \leq m_{ k + 1 } , \qquad d_k \leq d_{ k + 1 } .
\end{align}
We note that $ p^0 = \sqrt{ 1 + g^{ a b } p_a p_b } $ in the Bianchi case, so that we have
\begin{align}
\frac{ \partial p^0 }{ \partial t } = - \frac{ k^{ a b } p_a p_b }{ p^0 } \leq 0 ,
\end{align}
for small $ F $ by Lemma \ref{lem k positive}. This will be used repeatedly in what follows. \medskip

\noindent $ \bullet $ Let us first consider the quantity $ m_k $. As in Section \ref{sec moment FLRW}, we have for $ k = 1 $:
\begin{align}
\frac{ d m_1 }{ d t } = - \int f ( p ) \frac{k^{ab} p_a p_b}{p^0} \, dp \leq 0 ,
\end{align}
where we used Lemma \ref{lem k positive}, since $ F $ is small as in \eqref{optimal F}. Hence, we obtain
\begin{align}
m_1 ( t ) \leq m_1 ( t_0 ) . \label{est m_1}
\end{align}
Next, we consider the case $ k = \frac32 $. We apply Lemma \ref{lem k positive} again to obtain
\begin{align}
\frac{d m_{\frac{3}{2}} }{ d t } &= -\frac{3}{2} \int f ( p ) \frac{ k^{ab} p_a p_b }{ (p^0)^{\frac{1}{2}}  } \, dp + ( \det g )^{ - \frac12 } \iiint \frac{ h^{ 1 + \gamma } \sqrt{ s } }{ p^0 q^0 } ( f ( p' ) f ( q' ) - f ( p ) f ( q ) ) (p^0)^{\frac{3}{2}} d \omega \, d q  \,dp \nonumber \\
&\leq \frac{ (\det g)^{-\frac{1}{2}} }{ 2 } \iiint \frac{h^{1+ \gamma } \sqrt{s}}{p^0 q^0} f(p)f(q) ( (p'^0)^{\frac{3}{2}} + (q'^0)^{\frac{3}{2}} - (p^0)^{\frac{3}{2}} -(q^0)^{\frac{3}{2}}) \, d\omega \, dq \, dp .
\end{align}
By the same calculation as in \eqref{est M_3/2}, we obtain
\begin{align}
m_{\frac{3}{2}} ( t ) \leq m_{\frac{3}{2}} ( t_0 ) \exp \left( C \int^t_{t_0} (\det g)^{-\frac{1}{2}}(s) \, ds \right) \leq C m_{\frac{3}{2}} ( t_0 ) , \label{est m_3/2}
\end{align}
where we used the integrability of $ ( \det g )^{ - \frac12 } $ as observed in \eqref{improve dg}. Next, for $ k \geq \frac32 $, we can obtain
\begin{align}
m_k ( t ) \leq C m_k ( t_0 ) , \label{est m_k}
\end{align}
by applying Lemma \ref{lem k positive} and following the same calculation for the estimate \eqref{est M_k}. \medskip

\noindent $ \bullet $ Next, we consider the quantity $ d_j $. We obtain
\begin{align}
\frac{d d_j }{dt} & = \frac{ d m_{ j + 1 } }{ d t } - \frac{ d m_j }{ d t } \nonumber \\
&= - \int f ( p ) ( ( j + 1 ) ( p^0 )^{ j - 1 } - j (p^0)^{j-2} ) k^{ab} p_a p_b \, dp \nonumber \\
& \quad + ( \det g )^{ - \frac12 } \iiint \frac{ h^{ 1 + \gamma } \sqrt{ s } }{ p^0 q^0 } ( f ( p' ) f ( q' ) - f ( p ) f ( q ) ) ( ( p^0 )^{ j + 1 } - (p^0)^j ) \, d \omega \, d q  \,dp \nonumber \\
& = : I + J .
\end{align}
For $ I $, we note that
\begin{align}
& ( ( j + 1 ) ( p^0 )^{ j - 1 } - j ( p^0 )^{ j - 2 } ) k^{ab} p_a p_b \nonumber \\
& \geq H (1-\sqrt{F}) ( ( j + 1 ) ( p^0 )^{ j - 1 } - j ( p^0 )^{ j - 2 } ) g^{ab} p_a p_b \nonumber \\
& = H (1-\sqrt{F}) ( p^0 )^{ j - 2 } ( ( j + 1 ) p^0 - j ) ( ( p^0 )^2 - 1 ) \nonumber \\
&= H (1-\sqrt{F}) \Big( ( j + 1 ) ((p^0)^{ j + 1 } -(p^0)^j ) + ((p^0)^j -(p^0)^{j - 1 }) - j ((p^0)^{j- 1 } -(p^0)^{j- 2 }) \Big) .
\end{align}
Hence, we obtain
\begin{align}
I & \leq - H ( 1 - \sqrt{ F } ) \Big( ( j + 1 ) d_j + d_{ j - 1 } - j d_{ j - 2 } \Big) \nonumber \\
& \leq  - H ( 1 - \sqrt{ F } ) d_j ,
\end{align}
since $ d_j \geq d_{ j - 1 } \geq \cdots \geq 0 $. The estimate of $ J $ is the same as in Section \ref{sec moment FLRW}. We will obtain
\begin{align}
J \leq C ( \det g )^{ - \frac12 } m_{ j + \frac{ \gamma }{ 2 } } ( t_0 ) m_{ 1 + \frac{ \gamma }{ 2 } } ( t_0 ) .
\end{align}
We combine the estimates of $ I $ and $ J $ to conclude that
\begin{align}
\frac{d d_j }{dt} & \leq - H (1 - \sqrt{ F } ) d_j +  C  (\det g)^{-\frac{1}{2}} m_{ j + \frac{ \gamma }{ 2 } } ( t_0 ) m_{ 1 + \frac{ \gamma }{ 2 } } ( t_0 ) \nonumber \\
& \leq - \frac{ 2 ( 1 - C c_F^{ \frac12 } t^{ - 1 } ) d_j }{ 3 t ( 1 + C ( c_F + c_f ) t^{ - 1 } ) } + C m_{ j + \frac{ \gamma }{ 2 } } ( t_0 ) m_{ 1 + \frac{ \gamma }{ 2 } } ( t_0 ) t^{ - 2 } \nonumber \\
& \leq - \frac{ 2 ( 1 - C ( c_F + c_f + c_F^{ \frac12 } ) t^{ - 1 } ) d_j }{ 3 t } + C m_{ j + \frac{ \gamma }{ 2 } } ( t_0 ) m_{ 1 + \frac{ \gamma }{ 2 } } ( t_0 ) t^{ - 2 } ,
\end{align}
where we used \eqref{improve H} and \eqref{optimal F}. Since $ c_F $ and $ c_f $ are small numbers, we can choose a small $ \eta > 0 $ satisfying
\begin{align}
\frac{ d d_j }{ d t } \leq - \frac{ 2 ( 1 - \eta ) }{ 3 } t^{ - 1 } d_j + C m_{ j + \frac{ \gamma }{ 2 } } ( t_0 ) m_{ 1 + \frac{ \gamma }{ 2 } } ( t_0 ) t^{ - 2 } . \label{epsilon small}
\end{align}
Then, we obtain
\begin{align}
d_j ( t ) & \leq d_j ( t_0 ) \left( \frac{ t }{ t_0 } \right)^{ - \frac23 ( 1 - \eta ) } + C m_{ j + \frac{ \gamma }{ 2 } } ( t_0 ) m_{ 1 + \frac{ \gamma }{ 2 } } ( t_0 ) t^{ - \frac23 ( 1 - \eta ) } \nonumber \\
& \leq C \left( d_j ( t_0 ) + m_{ j + \frac{ \gamma }{ 2 } } ( t_0 ) m_{ 1 + \frac{ \gamma }{ 2 } } ( t_0 ) \right) t^{ - \frac23 ( 1 - \eta ) } , \nonumber \\
& \leq C m_{ j + 1 } ( t_0 ) \left( 1 + m_{ 1 + \frac{ \gamma }{ 2 } } ( t_0 ) \right) t^{ - \frac23 ( 1 - \eta ) } , \label{est d_k} 
\end{align}
which extends \eqref{est D_k} to the Bianchi case. Here, we need to assume that $ m_{ j + 1 } ( t_0 ) $ and $ m_{ 1 + \frac{ \gamma }{ 2 } } ( t_0 ) $ are finite. \medskip

\noindent $ \bullet $ Let us now consider the estimate of $ \bar{ \pi } $. We need to assume that $ m_{ 2 + \frac{ \gamma }{ 2 } } ( t_0 ) $ is finite. By a similar calculation as in Section \ref{sec moment FLRW}, we obtain
\begin{align}
\frac{d \bar{ \pi } }{dt} & = -2 \int k^{ab} p_a p_b f ( p ) \, dp \nonumber \\
& \quad + (\det g)^{-\frac{1}{2}} \iiint \frac{ h^{ 1 + \gamma } \sqrt{ s } }{ p^0 q^0 } ( f ( p' ) f ( q' ) - f ( p ) f ( q ) ) ( ( p^0 )^{ 2 } - 1 ) \, d \omega \, d q  \,dp \nonumber \\
&\leq - 2 H ( 1 - \sqrt{ F } ) \int f( p) ( ( p^0 )^2 - 1 ) \, dp \nonumber \\
& \quad + (\det g)^{-\frac{1}{2}} \iiint \frac{ h^{1+ \gamma }\sqrt{s}}{p^0 q^0} f(p)f(q) ( ( p'^0 )^2 - ( p^0 )^2 ) \, d\omega \, dq \, dp \nonumber \\
& \leq - 2 H ( 1 - \sqrt{ F } ) \bar{ \pi } + C ( \det g )^{ - \frac12 } \left( m_{ 1 + \frac{ \gamma }{ 2 } } d_{ \frac{ \gamma }{ 2 } } + m_{ \frac{ \gamma }{ 2 } } d_{ 1 + \frac{ \gamma }{ 2 } } + ( d_{ \frac{ \gamma }{ 2 } } )^2 \right) \nonumber \\
& \leq - \frac{ 4 ( 1 - \eta ) }{ 3 } t^{ - 1 } \bar{ \pi } + C t^{ - 2 } m_{ 1 + \frac{ \gamma }{ 2 } } d_{ 1 + \frac{ \gamma }{ 2 } } \nonumber \\
& \leq - \frac{ 4 ( 1 - \eta ) }{ 3 } t^{ - 1 } \bar{ \pi } + C m_{ 1 + \frac{ \gamma }{ 2 } } ( t_0 ) m_{ 2 + \frac{ \gamma }{ 2 } } ( t_0 ) \left( 1 + m_{ 1 + \frac{ \gamma }{ 2 } } ( t_0 ) \right) t^{ - 2 - \frac23 ( 1 - \eta ) } ,
\end{align}
where we used \eqref{est m_k} and \eqref{est d_k}, and the constant $ \eta > 0 $ is the one given in \eqref{epsilon small}. We finally obtain
\begin{align}
\bar{ \pi } ( t ) & \leq \bar{ \pi } ( t_0 ) \left( \frac{ t }{ t_0 } \right)^{ - \frac43 ( 1 - \eta ) } + C m_{ 1 + \frac{ \gamma }{ 2 } } ( t_0 ) m_{ 2 + \frac{ \gamma }{ 2 } } ( t_0 ) \left( 1 + m_{ 1 + \frac{ \gamma }{ 2 } } ( t_0 ) \right) t^{ - \frac43 ( 1 - \eta ) } \nonumber \\
& \leq \left( \bar{ \pi } ( t_0 ) + C ( m_{ 2 + \frac{ \gamma }{ 2 } } ( t_0 ) )^2 \right) \left( \frac{ t }{ t_0 } \right)^{ - \frac43 ( 1 - \eta ) } , \label{est pi}
\end{align}
which extends \eqref{est Pi} to the Bianchi case. Since $ \pi = ( \det g )^{ - \frac12 } \bar{ \pi } $, we apply \eqref{improve dg} to obtain
\begin{align}
\pi & \leq e^{ C ( c_F + c_f ) } ( \det g ( t_0 ) )^{ - \frac12 } \left( \bar{ \pi } ( t_0 ) + C ( m_{ 2 + \frac{ \gamma }{ 2 } } ( t_0 ) )^2 \right) \left( \frac{ t }{ t_0 } \right)^{ - 2 - \frac43 ( 1 - \eta ) } \nonumber \\
& \leq e^{ C ( c_F + c_f ) } \left( \pi ( t_0 ) + C ( m_{ 2 + \frac{ \gamma }{ 2 } } ( t_0 ) )^2 \right) \left( \frac{ t }{ t_0 } \right)^{ - 2 - \frac43 ( 1 - \eta ) } \nonumber \\
& \leq c_f \left( \frac{ t }{ t_0 } \right)^{ - 2 - \frac43 ( 1 - \eta ) } , \label{improve S}
\end{align}
since $ \pi ( t_0 ) < \frac12 c_f $, $ m_{ 2 + \frac{ \gamma }{ 2 } } ( t_0 ) < c_f $ and $ c_F $ and $ c_f $ are small numbers. This improves the bootstrap assumption \eqref{boot pi} on $ \pi $.

\subsubsection{Proof of the theorem} \label{sec proof}
We are now ready to prove Theorem \ref{thm}. Suppose that initial data $ g_0 $, $ k_0 $ and $ f_0 $ are given such that $ f_0 \geq 0 $ and $ f_0 , \partial_p f_0 \in L^1_r ( \bbr^3 ) $ with $ r > \gamma + 15 / 2 $. Then, local existence follows from Proposition \ref{prop EB}. Suppose further that the initial data are sufficiently small so that $ F ( t_0 ) $, $ \pi ( t_0 ) $ and $ m_r ( t_0 ) $ satisfy \eqref{thm small} for some small $ \varepsilon > 0 $. Let $ [ t_0 , T_{\max} ) $ be the maximal time interval of existence, and suppose $ T_{\max} < \infty $. Then, by the bootstrap arguments of this section we obtain the following estimates for $ F $ and $ \pi $:
\begin{align}
F & < \varepsilon \left( \frac{ t }{ t_0 } \right)^{ - 2 } , \\
\pi & < \varepsilon \left( \frac{ t }{ t_0 } \right)^{ - \frac{ 10 }{ 3 } + \delta } ,
\end{align}
for some small $ \delta > 0 $, on $ [ t_0 , T_{\max} ) $. Now, we obtain from the estimates \eqref{improve g}, \eqref{improve dg} and \eqref{est m_k},
\begin{align}
\limsup_{ t \to T_{\max} } \left( \| g^{ - 1 } ( t ) \| + \frac{ 1 }{ \det g^{ - 1 } ( t ) } + \| f ( t ) \|_{ g , r } \right) < \infty .
\end{align}
Moreover, since $ k_{ a b } = H g_{ a b } + \sigma_{ a b } $, we obtain from \eqref{basic H} and \eqref{est sigma},
\begin{align}
\limsup_{ t \to T_{\max} } \| k ( t ) \| < \infty ,
\end{align}
so that global existence follows from the continuation criterion in Proposition \ref{prop EB}. The other estimates in Theorem \ref{thm} follow from the estimates obtained in this section. The estimates \eqref{thm F} and \eqref{thm pi} are already obtained from the bootstrap argument. The estimate \eqref{thm H} is obtained from \eqref{basic H} and \eqref{improve H}. The estimate \eqref{thm g} for $ g^{ a b } $ is obtained from the scaling $ g^{ a b } = t^{ - \frac43 } \bar{ g }^{ a b } $ with the estimate \eqref{improve g}. The moment estimate \eqref{thm m} is obtained in \eqref{est m_k}. The estimate \eqref{thm rho} for $ \rho $ is obtained from $ \rho = ( \det g )^{ - \frac12 } m_1 $ with \eqref{thm g} and \eqref{thm m}. The estimate \eqref{thm S} for $ \tr S $ is clear, since $ \tr S \leq \pi $. The estimate \eqref{thm dust} is obtained from the fact that $ \rho = ( \det g )^{ - \frac12 } m_1 \geq ( \det g )^{ - \frac12 } m_0 $ and $ m_0 $ is a conserved quantity. This completes the proof of Theorem \ref{thm}.

\section*{Acknowledgements}
We also acknowledge financial support under the project PID2024-155175NB-I00 (Agencia Estatal de Investigaci{\'o}n and Ministerio de Ciencia, Innovaci{\'o}n y Universidades). This work was supported by the National Research Foundation of Korea (NRF) grant funded by the Korea government (MSIT) (No.\ RS-2024-00451692).

\bibliographystyle{abbrv}

\begin{thebibliography}{20}

\bibitem{AGS}
R.~O.~Acu{\~n}a-C{\'a}rdenas, C.~Gabarrete and O.~Sarbach.
\newblock{An introduction to the relativistic kinetic theory on curved spacetimes.}
\newblock{\em Gen. Relativity Gravitation} 54, 3, 23, 120 pp, 2022.

\bibitem{Akarsu}
O.~Akarsu, S.~Kumar, S.~Sharma and L.~Tedesco.
\newblock{Constraints on a Bianchi type I spacetime extension of the standard $\Lambda$CDM model.}
\newblock{\em Phys. Rev. D} 100, 023532, 2019.

\bibitem{Andreasson}
H.~Andr\'{e}asson.
\newblock{The Einstein-Vlasov System/Kinetic Theory.}
\newblock{\em Living Rev. Relativ.} 8, 2, 2005.

\bibitem{ark1}
L.~Arkeryd.
\newblock{On the Boltzmann equation. I. Existence.}
\newblock{\em Arch. Rational Mech. Anal.} 45, 1--16, 1972.

\bibitem{ark2}
L.~Arkeryd.
\newblock{On the Boltzmann equation. II. The full initial value problem.}
\newblock{\em Arch. Rational Mech. Anal.} 45, 17--34, 1972.

\bibitem{Bancel}
D.~Bancel.
\newblock{Probl\`{e}me de Cauchy pour l'\'{e}quation de Boltzmann en relativit\'{e} g\'{e}n{\'e}rale.}
\newblock{\em Ann. Inst. H. Poincar{\'{e}} Sect. A (N.S.)} 18, 263--284, 1973.
 
\bibitem{BC}
D.~Bancel and Y.~Choquet-Bruhat.
\newblock{Existence, uniqueness, and local stability for the Einstein-Maxwell-Boltzmann system.}
\newblock{\em Comm. Math. Phys.} 33, 83--96, 1973.

\bibitem{BU}
D.~Brizuela and S.~F.~Uria.
\newblock{Analytic solutions for the Bianchi I universe coupled to several barotropic perfect fluids.}
\newblock{\em Phys. Rev. D}, 110, 8, 084059, 2024.

\bibitem{CL}
C.~Cao and X.~Li.
\newblock{Global stability of vacuum for the relativistic Vlasov-Maxwell-Boltzmann system.}
\newblock{arXiv:2601.04018v4 [math.AP]}

\bibitem{CIP}
C.~Cercignani, R.~Illner and M.~Pulvirenti.
\newblock{\em The mathematical theory of dilute gases.}
\newblock{Applied Mathematical Sciences}, 106. Springer-Verlag, New York, 1994.

\bibitem{CK}
C.~Cercignani and G.~M.~Kremer.
\newblock{\em The relativistic Boltzmann equation: theory and applications.}
\newblock{Progress in Mathematical Physics}, 22. Birkh\"auser Verlag, Basel, 2002.
 
 
\bibitem{DV}
E.~Di Valentino, O.~Mena, S.~Pan, L.~Visinelli, W.~Yang, A.~Melchiorri, D.~F.~Mota, A.~G.~Riess and J.~Silk.
\newblock{In the realm of the Hubble tension--a review of solutions.}
\newblock {\em Class. Quant. Grav.} 38 153001, 2021.

\bibitem{DE}
M.~Dudy{\'n}ski and M.~L.~Ekiel-Je{\.z}ewska.
\newblock{The relativistic Boltzmann equation -- mathematical and physical aspects.}
\newblock {\em J. Tech. Phys.} 48, 39--47, 2007.

\bibitem{HU}
J.~M.~Heinzle and C.~Uggla.
\newblock{Dynamics of the spatially homogeneous Bianchi type I Einstein--Vlasov equations.}
\newblock {\em Class. Quant. Grav.} 23, 3463, 2006.

\bibitem{HJ}
R.~A.~Horn and C.~R.~Johnson.
\newblock{\em Matrix analysis.}
\newblock{Cambridge University Press}, Cambridge, 2013.

\bibitem{Jacobs}
K.~C.~Jacobs.
\newblock{Spatially homogeneous and Euclidean cosmological models with shear.}
\newblock{\em Astrophysical Journal} 153, 661, 1968.

\bibitem{JS22}
J.~W.~Jang and R.~M.~Strain.
\newblock{Asymptotic stability of the relativistic Boltzmann equation without angular cut-off.}
\newblock{\em Ann. PDE} 8, 2:Paper No. 20, 2022.

\bibitem{JSY21}
J.~W.~Jang, R.~M.~Strain and S.-B.~Yun.
\newblock{Propagation of uniform upper bounds for the spatially homogeneous relativistic Boltzmann equation.}
\newblock{\em Arch. Ration. Mech. Anal.} 241, 1:149--186, 2021.

\bibitem{Kasner}
E.~Kasner.
\newblock{Geometrical theorems on Einstein’s cosmological equations.}
\newblock{\em Am. J. Math.} 43, 217, 1921.

\bibitem{Lee2}
H.~Lee.
\newblock {Asymptotic behaviour of the relativistic Boltzmann equation in the Robertson-Walker spacetime.}
\newblock {\em J. Differential Equations} 255:4267--4288, 2013.


\bibitem{LL}
H.~Lee and J.~Lee.
\newblock{Small solutions of the Einstein-Boltzmann-scalar field system in a spatially flat FLRW spacetime.}
\newblock {\em J. Math. Phys.} 63, 031502, 2022.

\bibitem{LLN}
H.~Lee, J.~Lee and E.~Nungesser. 
\newblock{Small solutions of the Einstein-Boltzmann-scalar field system with Bianchi symmetry.}
\newblock {\em J. Math. Phys.} 64, 011507, 2023.

\bibitem{LN}
H.~Lee and E.~Nungesser.
\newblock {Future global existence and asymptotic behaviour of solutions to the Einstein-Boltzmann system with Bianchi I symmetry.}
\newblock {\em J. Differential Equations} 262, 11:5425--5467, 2017.

\bibitem{LN1}
H.~Lee and E.~Nungesser.
\newblock {Late-time behaviour of Israel particles in a FLRW spacetime with $\Lambda>0$.}
\newblock {\em J. Differential Equations} 263, 1: 841--862, 2017.

\bibitem{LN3}
H.~Lee and E.~Nungesser.
\newblock {Bianchi I solutions of the Einstein-Boltzmann system with a positive cosmological constant.}
\newblock {\em J. Math. Phys.} 58, 092501, 2017. 

\bibitem{LN4}
H.~Lee and E.~Nungesser.
\newblock {Late-time behaviour of the Einstein-Boltzmann system with a positive cosmological constant.}
\newblock {\em Class. Quant. Grav.} 35, 2: 025001, 2018. 

\bibitem{LN24}
H.~Lee and E.~Nungesser.
\newblock {Future global existence of homogeneous solutions to the Einstein-Boltzmann system with soft potentials.}
\newblock {\em J. Differential Equations} 409, 83--135, 2024.

\bibitem{LNST1}
H.~Lee, E.~Nungesser, J.~Stalker and P.~Tod.
\newblock{Well-posedness of anisotropic and homogeneous solutions to the Einstein-Boltzmann system with a conformal-gauge singularity.}
\newblock{\em J. Differential Equations} 411, 640--738, 2024.


\bibitem{LR13} H.~Lee and A.~D.~Rendall.
\newblock{The spatially homogeneous relativistic Boltzmann equation with a hard potential.}
\newblock{\em Comm. Partial Differential Equations} 38, no. 12, 2238--2262, 2013.

\bibitem{NDT}
N.~Noutchegueme, D.~Dongo and E. Takou.
\newblock{Global existence of solutions for the relativistic Boltzmann equation with arbitrarily large initial data on a Bianchi type I space-time.}
\newblock{\em Gen. Relativity Gravitation} 37: 2047--2062, 2005.
     
\bibitem{NT}     
N.~Noutchegueme and E. Takou.
\newblock{Global existence of solutions for the Einstein-Boltzmann system with cosmological constant in the Robertson-Walker space-time.}
\newblock{\em  Commun. Math. Sci.} 4,2:  291--314, 2006.
   
\bibitem{EN}
E.~Nungesser.
\newblock {Isotropization of non-diagonal Bianchi I spacetimes with collisionless matter at late times assuming small data.}
\newblock {\em Class. Quant. Grav.} 27, 235025, 2010.

\bibitem{Rendall}
A.~D.~Rendall.
\newblock{Global properties of locally spatially homogeneous cosmological models with matter.}
\newblock {\em Math. Proc. Camb. Phil. Soc.},118, 511, 1995.

\bibitem{Ring}
H.~Ringstr{\"{o}}m.
\newblock {\em {On the Topology and Future Stability of the Universe.}}
\newblock{Oxford Mathematical Monographs. Oxford University Press, Oxford, 2013.}

\bibitem{SU}
P.~Sandin and C.~Uggla.
\newblock {\em Bianchi type I models with two tilted fluids.}
\newblock {\em Class. Quant. Grav.} 25, 225013, 2008.

\bibitem{SZ}
O.~Sarbach and T.~Zannias.
\newblock{The geometry of the tangent bundle and the relativistic kinetic theory of gases.}
\newblock{\em Class. Quant. Grav.} 31, 085013, 2014.

\bibitem{Stewart}
J.~M.~Stewart.
\newblock{Non-equilibrium relativistic kinetic theory.}
\newblock{In: Non-Equilibrium Relativistic Kinetic Theory. Lecture Notes in Physics, 10. Springer, Berlin, Heidelberg, 1971.}

\bibitem{Strain2010}
R.~M.~Strain.
\newblock{Asymptotic stability of the relativistic Boltzmann equation for the soft potentials.}
\newblock{\em Comm. Math. Phys.} 300, no.2, 529--597, 2010.

\bibitem{SY14}
R.~M.~Strain and S.-B.~Yun.
\newblock{Spatially homogeneous Boltzmann equation for relativistic particles.}
\newblock{\em SIAM J. Math. Anal.} 46, no. 1, 917--938, 2014.

\bibitem{TT1}
E. Tchuengue Kamdem and E. Takou.
\newblock{The Inhomogeneous Boltzmann Equation in a Bianchi Type I Space-Time with Israel Particles.}
\newblock{\em Acta Applicandae Mathematicae} 197:2, 2025.

\bibitem{TT2}
E. Tchuengue Kamdem and E. Takou.
\newblock{The Inhomogeneous Boltzmann Equation in a Bianchi Type I Space-Time for Hard Potentials.}
\newblock{\em Acta Applicandae Mathematicae} 205:5, 2026.

\bibitem{Wald83}
R. M. Wald.
\newblock{Asymptotic behavior of homogeneous cosmological models in the presence of a positive cosmological constant. }
\newblock{\em Phys. Rev. D} (3), 28, no. 8, 2118-2120, 1983.


\end{thebibliography}

\end{document}